\documentclass[12pt,a4paper]{article}
\usepackage{etoolbox}
\usepackage[doublespacing]{setspace}
\usepackage{caption}
\usepackage{physics, afterpage, amsfonts, amsmath, amssymb, amsthm, bm, bbm, enumitem, float, graphicx, epstopdf, lipsum, longtable, lscape, mathrsfs, multirow, nccmath, pdflscape, rotating, tocloft, BOONDOX-cal}
\usepackage[margin=0.78in]{geometry}
\usepackage[round]{natbib}
\usepackage[table]{xcolor}
\usepackage{booktabs}
\usepackage{threeparttable}
\usepackage{xurl}
\usepackage{hyperref}
\hypersetup{
	colorlinks=true,       
	linkcolor=blue,        
	citecolor=blue,        
	filecolor=black,       
	urlcolor=black         
}

\author{}
\title{}

\providecommand{\eqqcolon}{\mathrel{=\!:}}

\renewcommand {\arraystretch}{1.20}

\begin{document}
\newcommand\blfootnote[1]{
\begingroup
\renewcommand\thefootnote{}\footnote{#1}
\addtocounter{footnote}{-1}
\endgroup
}

\newtheorem{corollary}{Corollary}
\newtheorem{definition}{Definition}
\newtheorem{lemma}{Lemma}
\newtheorem{proposition}{Proposition}
\newtheorem{remark}{Remark}
\newtheorem{theorem}{Theorem}
\newtheorem{assumption}{Assumption}
\newtheorem{example}{Example}
\numberwithin{corollary}{section}
\numberwithin{definition}{section}
\numberwithin{equation}{section}
\numberwithin{lemma}{section}
\numberwithin{proposition}{section}
\numberwithin{remark}{section}
\numberwithin{theorem}{section}

\def\be{\begin{equation}}
\def\ee{\end{equation}}
\def\bea{\begin{eqnarray}}
\def\eea{\end{eqnarray}}

\allowdisplaybreaks[4]

\begin{center}
{\large \textbf{AI--Generated Regressors in Two--Way Fixed Effects Panels:\\ Validation-Based Estimation and Inference}}
\blfootnote{
Gao acknowledges the Australian Research Council for its financial support under Grant Number: DP250100063. Yan acknowledges financial support by the NSFC (72673104, 72303142) and the Chenguang Program of Shanghai Education Development Foundation and Shanghai Municipal Education Commission.
	
$^a$Department of Econometrics and Business Statistics,  Monash University.
	
$^b$Center for Mathematics and Interdisciplinary Sciences, Fudan University.

$^c$Shanghai Institute for Mathematics and Interdisciplinary Sciences.
	
$^d$School of Statistics and Data Science, Shanghai University of Finance and Economics.}

\bigskip

{\sc Jiti Gao$^{a}$}  and {\sc Yufeng Mao$^{b,c}$} and {\sc Yayi Yan$^{d}$}

\bigskip

\end{center}

\begin{abstract}
Generative AI is increasingly used to construct regressors from unstructured data for two-way fixed effects panels, but nonclassical measurement error can bias estimates and invalidate inference. Addressing such error with validation data is nonstandard in this setting for both estimation and inference: the within transformation introduces cross-observation products across individuals and dates, while existing HAC inference robust to serial and cross-sectional dependence requires full-panel observations of the true regressor. We propose a validation design that measures the true regressor on randomly sampled rectangles of two individuals and two dates. Double-difference products over these rectangles not only recover the within-transformed moments without restricting measurement error, but also reconstruct the unobserved date-specific cross-sectional sums to enable HAC inference. The AI proxy enters as a control variate with a weight chosen to minimize the validation variance of the coefficient of interest. We establish asymptotic normality and consistent adjusted HAC inference even when the validated share vanishes, and derive inference on the control-variate weight to assess whether the AI proxy improves estimation precision. In an application to U.S. stock returns, positive next-month predictability from AI-measured news sentiment disappears after validation, so the evidence of under--reaction is no longer reliable, while the AI proxies reduce the estimated variance by {61\%} relative to validation alone.
	
\medskip
	
\medskip

	
\end{abstract}

\newpage

\section{Introduction}\label{Sec1}

Large language models (LLMs) and related AI tools have made it inexpensive to convert text, images, and other unstructured records into numerical variables. Such AI-generated variables are increasingly used as regressors in two-way fixed effects (TWFE) panel studies across asset pricing \citep{lopez2026can}, corporate finance \citep{li2026dissecting}, accounting \citep{bernard2026using}, macroeconomics \citep{jha2026generative}, labor economics \citep{hampole2025artificial}, and marketing \citep{zhang2022makes}, among others. For example, \citet{lopez2026can}, who predict stock returns with ChatGPT sentiment scores from news headlines, have accumulated more than 9,000 Google Scholar citations as of December 2026.

An AI-generated variable, however, is a proxy rather than a variable of interest, and its measurement error is nonclassical \citep{ludwig2026large,grieser2026llms}. Specifically, AI errors may have a nonzero mean, correlate with the outcome and covariates through look-ahead bias and training leakage \citep{HE2026104374}, and vary across LLMs and prompts \citep{duan2026inference}. Even small AI errors can induce substantial bias in regression estimates and invalidate conventional confidence intervals \citep{battaglia2025inference}. Individual and time fixed effects generally do not eliminate such errors, so substituting an AI proxy for the true regressor can yield inconsistent TWFE estimates and invalid inference. Moreover, existing panel measurement-error corrections rely on structural restrictions, such as independent errors, specific covariance structures, or higher-moment conditions \citep{griliches1986errors, wansbeek2001gmm, schennach2016recent, meijer2017consistent}, that are difficult to verify for black-box LLMs and fail under arbitrary nonclassical errors.

A standard remedy is validation data: measuring the true variable on a small subsample to debias proxy-based estimates without restricting the error, an idea rooted in auxiliary-data estimation \citep{lee1995estimation, chen2005measurement} and recently developed under prediction-powered inference \citep{angelopoulos2023prediction, angelopoulos2026ppi} and inference with AI-generated variables \citep{ludwig2026large, duan2026inference}. These validation-based methods, however, are developed for independent observations or independent clusters. By contrast, empirical panel data in economics and finance typically exhibit both serial and cross-sectional dependence, and ignoring these dependencies yields biased standard errors and invalid inference \citep{petersen2009estimating}. Moreover, recent independent cluster-based extensions \citep{duan2026inference, broska2026cluster} do not accommodate fixed effects, whereas applied panel studies routinely estimate TWFE regressions to control for unobserved individual heterogeneity and common time shocks \citep{gormley2014common}. For example, in 2019, 96\% of empirical studies published in the top three accounting journals include fixed effects and 84\% include both individual and time fixed effects \citep{breuer2024using}, a specification that is also standard in AI applications.

Extending validation-based methods to TWFE panels faces two fundamental obstacles. First, eliminating individual and time fixed effects relies on the two-way within transformation, which subtracts individual and date means and thus couples each observation to all others sharing the same individual or date. The sample second moment of the within-transformed regressor therefore depends on products across pairs of observations sharing an individual, a date, or neither. Consequently, the observation-level moment corrections commonly used in validation-based methods cannot be applied directly. Second, economic panels exhibit both serial and cross-sectional dependence, for which validation methods for independent observations or clusters do not accommodate. Inference robust to both forms of dependence applies a heteroskedasticity and autocorrelation consistent (HAC) estimator to date-specific cross-sectional sums of within-transformed regressor--residual products \citep{gao2024higher, gao2026robust}. Under sparse validation, however, these date-specific sums are unobserved, so existing panel HAC estimators cannot be applied directly, and recovering them without full-panel observations of the true regressor is challenging. To our knowledge, no existing method delivers consistent estimation and valid inference in this setting.

This paper proposes a new validation design to solve this problem. At each date, we independently draw $B$ rectangles, each consisting of two distinct individuals observed at the current date and at a randomly selected second date, and measure the true regressor on the four observations of each rectangle. Double differencing over a rectangle eliminates both fixed effects, and averaging products of double differences over all rectangles reproduces the full-panel within moment up to a known constant, an identity closely related to \citet{ishimaru2026twfe}. Uniform rectangle sampling therefore yields conditionally unbiased estimators of all TWFE moments involving the unobserved regressor, whatever the measurement error, while the remaining moments come from the observed panel. We then use the AI proxy to reduce validation noise. Every proxy moment can be computed on both the sampled rectangles and the full panel, and their difference has conditional mean zero. Subtracting $\gamma$ times this difference from the corresponding validation moment preserves conditional unbiasedness and lowers variance for a suitable $\gamma$, as in control-variate simulation \citep[Section 2.8]{hajivassiliou1996simulation}. Setting $\gamma=0$ uses validated data alone, and we estimate $\gamma$ to minimize the validation variance of the coefficient of interest.

We establish asymptotic theory as $N$ and $T$ diverge jointly, allowing $B$ to be fixed or diverging. Even when $B$ is fixed, so the validated share of the panel vanishes as $N$ grows, the estimator remains consistent and asymptotically normal. For any fixed $\gamma$, it converges at rate $\{(NT)^{-1}+(TB)^{-1}\}^{1/2}$ with an asymptotic variance equal to the infeasible full-panel TWFE variance plus a $\gamma$-dependent validation component. The estimated weight $\widehat{\gamma}$ converges in probability to the variance-minimizing weight $\gamma_*$, and plugging in $\widehat{\gamma}$ has no first-order effect despite reusing the validation sample. The resulting estimator of the coefficient of interest is asymptotically at least as efficient as the validation-only estimator with $\gamma=0$, and when AI proxy errors are purely additive in individual and time effects, $\gamma_*=1$ and the validation variance component vanishes, matching the efficiency of the infeasible full-panel TWFE estimator. We also derive the limiting distribution of $\widehat{\gamma}$ centered at the realized-panel optimal weight $\gamma_{NT}^{o}$, with a consistent standard error for $B\geq 4$, to test whether the AI proxy improves precision for the coefficient of interest.

For inference robust to serial and cross-sectional dependence, the same sampled rectangles reconstruct the unobserved date-specific cross-sectional sums without bias. Because the reconstruction error enters the centered kernel HAC sum with a different variance weight than it contributes to the estimator itself, direct kernel HAC estimation is distorted by validation noise. Subtracting this excess error variance and incorporating the validation variance component yields an adjusted HAC estimator consistent for the total asymptotic covariance matrix under both fixed and diverging $B$. We also extend the framework in two practical directions. First, we combine multiple AI proxies for a single regressor across different LLMs or prompts to further sharpen precision and mitigate $p$-hacking over model or prompt selection. Second, we develop a two-stage design that samples validation rectangles on a random subset of dates, further lowering validation costs when validating at every date is expensive.

Monte Carlo simulations show that treating an AI proxy as error-free leads to severe bias and confidence interval coverage failure, whereas our estimator exhibits negligible bias, substantially reduces variance relative to validation-only estimation, and achieves valid inference comparable to that of the infeasible full-panel TWFE estimator. Our empirical application revisits a long-standing question in asset pricing. While market efficiency implies that stock prices promptly reflect publicly available information \citep{fama1970efficient}, gradual information diffusion can lead to short-run underreaction to news \citep{hong1999unified}. Using nine LLM-based measures of news sentiment, conventional TWFE regressions suggest that favorable news predicts higher next-month returns even among large U.S. firms. This evidence of underreaction, however, loses statistical significance after validation. Nevertheless, using the average LLM measure as a control variate reduces the estimated variance by {57\%}, and optimally combining all nine measures increases the reduction to {61\%}.

In summary, this paper contributes to three strands of literature. First, it extends the literature on estimation and inference with AI-generated regressors, where existing studies either restrict the AI prediction error (\citealp{fong2021machine, battaglia2025inference}) or rely on validation data under independent observations or independent clusters \citep{angelopoulos2023prediction, angelopoulos2026ppi, zrnic2024cross, zrnic2024active, carlson2026unifying, ludwig2026large, duan2026inference, broska2026cluster}. We advance this validation framework to large TWFE panels with unrestricted two-way dependence, replacing observation- and cluster-level corrections with joint rectangle sampling and establishing joint panel--validation asymptotics even when the number of draws per date is fixed and the validated share vanishes. Moreover, whereas existing validation-based methods treat the control-variate (or power-tuning) weight solely as a nuisance parameter even in i.i.d.\ settings, we derive its limiting distribution and consistent standard errors, enabling formal tests of precision gains and comparisons across multiple AI proxies.

Second, it contributes to the panel HAC inference literature \citep{gao2024higher, gao2026robust}, which requires observing the regressors across the full panel to compute date-specific cross-sectional sums. We show how sparse rectangles reconstruct these date-specific sums without bias and how adjusting the HAC estimator for validation sampling noise yields consistent inference under fixed or diverging $B$.

Third, it advances the panel measurement-error literature \citep{griliches1986errors, wansbeek2001gmm, meijer2017consistent}, which typically imposes structural error restrictions. Our rectangle design delivers consistent TWFE estimation in large-$N$, large-$T$ panels under arbitrary nonclassical errors while leveraging the AI proxy for efficiency.

The remainder of the paper is organized as follows. Section~\ref{Sec2} introduces the TWFE model, the validation design, and the estimator. Section~\ref{Sec3} establishes the limiting distributions of the estimators, constructs the adjusted HAC covariance estimator, and develops inference on the control-variate weight. Section~\ref{Sec4} extends the framework to accommodate multiple AI proxies and randomly sampled validation dates. Sections~\ref{Sec5} and~\ref{Sec6} present the Monte Carlo simulations and the empirical application, respectively, and Section~\ref{Sec7} concludes. Technical proofs, empirical details, and additional simulation results are collected in Appendices~A--B.

For a vector $\mathbf{x}\in\mathbb{R}^n$, $|\mathbf{x}|_p$ denotes its $L_p$ norm. For a matrix $\mathbf{A}$, $|\mathbf{A}|_p$ denotes the induced $L_p$ norm and $|\mathbf{A}|_F$ the Frobenius norm. We write $\mathbf{I}_a$ for the $a\times a$ identity matrix. The symbols $\to_P$ and $\to_D$ denote convergence in probability and in distribution, respectively. Let $\mathcal{F}_{NT}$ be the $\sigma$-field generated by the full panel data. We write $\mathrm{E}^*$, $\mathrm{Var}^*$, and $\mathrm{Cov}^*$ for expectation, variance, and covariance with respect to validation sampling conditional on $\mathcal{F}_{NT}$.

\section{The setup and methodology}\label{Sec2}
In this section, we develop a validation-based estimator for TWFE panel models in which the regressor of interest is costly to measure and an AI-generated proxy is available.

\subsection{Model}\label{Sec2.1}
Consider the panel regression
\begin{equation}\label{eq2.1}
	y_{it}=\alpha_i+\lambda_t+\beta_0d_{it}+\mathbf{x}_{it}^{\top}\boldsymbol{\theta}_0+u_{it},\qquad i=1,\ldots,N,\quad t=1,\ldots,T,
\end{equation}
where $\alpha_i$ and $\lambda_t$ are individual and time fixed effects, $\mathbf{x}_{it}\in\mathbb{R}^{p}$ is a vector of observed regressors of fixed dimension, $u_{it}$ is the error term, and $\beta_0$ is the parameter of interest. The regressor $d_{it}$, which we call the true regressor, is costly to measure and is not available for the whole panel. Instead, we observe $y_{it}$, $\mathbf{x}_{it}$ and an AI-generated regressor $a_{it}$ that approximates $d_{it}$ for every $i$ and $t$.

Substituting $d_{it}-a_{it}=:e_{it}$ into \eqref{eq2.1} yields
\be
y_{it}=\alpha_i+\lambda_t+\beta_0a_{it}+\mathbf{x}_{it}^{\top}\boldsymbol{\theta}_0+(u_{it}+\beta_0e_{it}).
\nonumber
\ee

We impose no restriction on $e_{it}$: its mean, its dependence over time and across individuals, and its relation with $d_{it}$, $\mathbf{x}_{it}$ and $u_{it}$ can all be unrestricted, and its distribution may vary with the generative AI that produces $a_{it}$. Hence, $a_{it}$ is in general correlated with the composite error $u_{it}+\beta_0e_{it}$ even after the fixed effects and the regressors are controlled for, and the TWFE regression of $y_{it}$ on $a_{it}$ and $\mathbf{x}_{it}$ does not estimate $\beta_0$ consistently.

If $d_{it}$ were observed for all individuals and dates, $\boldsymbol{\Theta}_0:=(\beta_0,\boldsymbol{\theta}_0^{\top})^{\top}$ would usually be estimated by the TWFE estimator:
\begin{equation}\label{eq2.2}
	\widehat{\boldsymbol{\Theta}}_{NT}^{\mathrm{inf}}:=\mathbf{S}_{NT}^{-1}\mathbf{q}_{NT},
\end{equation}
where $\mathbf{S}_{NT}:=\frac{1}{NT}\sum_{i=1}^N\sum_{t=1}^T\widetilde{\mathbf{z}}_{it}\widetilde{\mathbf{z}}_{it}^{\top}$ and $\mathbf{q}_{NT}:=\frac{1}{NT}\sum_{i=1}^N\sum_{t=1}^T\widetilde{\mathbf{z}}_{it}\widetilde{y}_{it}$, with $\mathbf{z}_{it}:=(d_{it},\mathbf{x}_{it}^{\top})^{\top}$ and the symbol ``$\widetilde{u}_{it}$" denoting the two-way within transformation of $u_{it}$. 

Because $\widehat{\boldsymbol{\Theta}}_{NT}^{\mathrm{inf}}$ is infeasible, our aim is to estimate $\mathbf{S}_{NT}$ and $\mathbf{q}_{NT}$ by validating $d_{it}$ for a small number of observations while using $a_{it}$, which is available for the full panel, to improve estimation precision.

\subsection{Validation design and moment recovery}\label{Sec2.2}
The entries of $\mathbf{S}_{NT}$ and $\mathbf{q}_{NT}$ that are linear in $d_{it}$ could be estimated from validated observations, because $\sum_{i=1}^N\sum_{t=1}^T\widetilde{d}_{it}\widetilde{y}_{it}=\sum_{i=1}^N\sum_{t=1}^Td_{it}\widetilde{y}_{it}$ and $\widetilde{y}_{it}$ is observed, and likewise for $\widetilde{\mathbf{x}}_{it}$.\footnote{For example, at each date $t$, draw a simple random sample $\mathcal{I}_t$ of $m$ individuals without replacement and measure $d_{it}$ for $i\in\mathcal{I}_t$. Then, $\mathrm{E}^*\left[T^{-1}\sum_{t=1}^T m^{-1}\sum_{i\in\mathcal{I}_t}d_{it}\widetilde{y}_{it}\right]=(NT)^{-1}\sum_{t=1}^T\sum_{i=1}^N d_{it}\widetilde{y}_{it}$. The same argument applies with $\widetilde{\mathbf{x}}_{it}$ in place of $\widetilde{y}_{it}$.} The second moment of $\widetilde{d}_{it}$ cannot. To see why, expand it as
$$
\frac{1}{NT}\sum_{i=1}^N\sum_{t=1}^T\widetilde{d}_{it}^{\,2}
=\frac{1}{NT}\sum_{i=1}^N\sum_{t=1}^Td_{it}^2-\frac{1}{N}\sum_{i=1}^N\overline{d}_{i\cdot}^{\,2}-\frac{1}{T}\sum_{t=1}^T\overline{d}_{\cdot t}^{\,2}+\overline{d}^{\,2},
$$
where $\overline{d}_{i\cdot}$, $\overline{d}_{\cdot t}$ and $\overline{d}$ denote the individual, time and overall averages of $d_{it}$, respectively. Because the last three terms are averages of the products $d_{it}d_{is}$, $d_{it}d_{jt}$ and $d_{it}d_{js}$, unbiased estimation requires that pairs of observations sharing an individual, pairs sharing a date and pairs sharing neither be validated jointly. Two individuals observed at two dates provide all three types of pairs, and the four observations have the further advantage that the additive fixed effects cancel in their double difference.

This insight motivates the following validation design. At each date $t=1,\ldots,T$ and for $b=1,\ldots,B$, we draw a triple $R_{tb}:=(i_{tb},j_{tb},s_{tb})$ uniformly from
$$
\mathcal{R}_t:=\{(i,j,s):1\leq i,j\leq N,\ i\neq j,\ 1\leq s\leq T,\ s\neq t\},
$$
independently across $t$ and $b$ and independent of the panel, and we measure $d_{it}$ at the four individual--date pairs $(i_{tb},t)$, $(i_{tb},s_{tb})$, $(j_{tb},t)$ and $(j_{tb},s_{tb})$, which we call a rectangle. The number of rectangles per date, $B \geq 2$, may be either fixed or diverging with the sample size. Define $\Delta v_{ij,ts}:=v_{it}-v_{is}-v_{jt}+v_{js}$ and $\Delta v_{tb}:=\Delta v_{i_{tb}j_{tb},t\,s_{tb}}$, then the double differences yield
$$
\Delta y_{tb}=\beta_0\Delta d_{tb}
+\Delta\mathbf{x}_{tb}^{\top}\boldsymbol{\theta}_0+\Delta u_{tb},
$$
so both fixed effects disappear.  Moreover, the sampled double differences also provide unbiased estimates of the infeasible moments $\mathbf{S}_{NT}$ and $\mathbf{q}_{NT}$. 

To see how this design recovers these moments, define
\begin{eqnarray}
m_{NT}(\mathbf{v},\mathbf{w})&:=&\frac{1}{NT}\sum_{i=1}^N\sum_{t=1}^T\widetilde{\mathbf{v}}_{it}\widetilde{\mathbf{w}}_{it}^{\top},\nonumber\\
\widehat{m}_{\mathrm{val}}(\mathbf{v},\mathbf{w})&:=&\frac{c_{NT}}{TB}\sum_{t=1}^T\sum_{b=1}^B\Delta\mathbf{v}_{tb}\Delta\mathbf{w}_{tb}^{\top}\quad \text{and} \quad c_{NT}:=\frac{(N-1)(T-1)}{4NT} \label{eq2.3}
\end{eqnarray}
for any vectors $\mathbf{v}_{it}$ and $\mathbf{w}_{it}$. Here, the variables of interest are $y_{it}$, $d_{it}$, $a_{it}$ and $\mathbf{x}_{it}$.

Panels (a) and (b) of Figure \ref{fig:rectangle-sixpanels} below illustrate the construction of the double differences for the true regressor and the AI proxy, respectively. For each sampled rectangle, only the four shaded cells in panel (a) of Figure \ref{fig:rectangle-sixpanels} require validation, while the corresponding four cells in panel (b) provide the double difference of the AI proxy used below.

\begin{lemma}\label{L2.1}
Under the above validation design, the following identities hold for any $N,T\geq2$.
\begin{enumerate}[label=\textup{(\roman*)},leftmargin=*]
\item $\frac{1}{N\, T} \sum_{1\leq i<j\leq N}\sum_{1\leq s<t\leq T}\Delta\mathbf{v}_{ij,ts}\Delta\mathbf{w}_{ij,ts}^{\top}=\sum_{i=1}^N\sum_{t=1}^T\widetilde{\mathbf{v}}_{it}\widetilde{\mathbf{w}}_{it}^{\top}$.

\item For each $t=1,\ldots,T$ and $b=1,\ldots,B$,
$$
\mathrm{E}^*\{c_{NT}\Delta\mathbf{v}_{tb}\Delta\mathbf{w}_{tb}^{\top}\}=\frac{1}{2}\left\{\frac{1}{N}\sum_{i=1}^N\widetilde{\mathbf{v}}_{it}\widetilde{\mathbf{w}}_{it}^{\top}+\frac{1}{NT}\sum_{i=1}^N\sum_{s=1}^T\widetilde{\mathbf{v}}_{is}\widetilde{\mathbf{w}}_{is}^{\top}\right\}.
$$
Consequently, $\mathrm{E}^*\{\widehat{m}_{\mathrm{val}}(\mathbf{v},\mathbf{w})\}=\frac{1}{NT}\sum_{i=1}^N\sum_{s=1}^T\widetilde{\mathbf{v}}_{is}\widetilde{\mathbf{w}}_{is}^{\top} = m_{NT}(\mathbf{v},\mathbf{w})$.
\end{enumerate}
\end{lemma}

{\small
\begin{figure}[H]
\centering
\includegraphics[width=0.98\linewidth]
{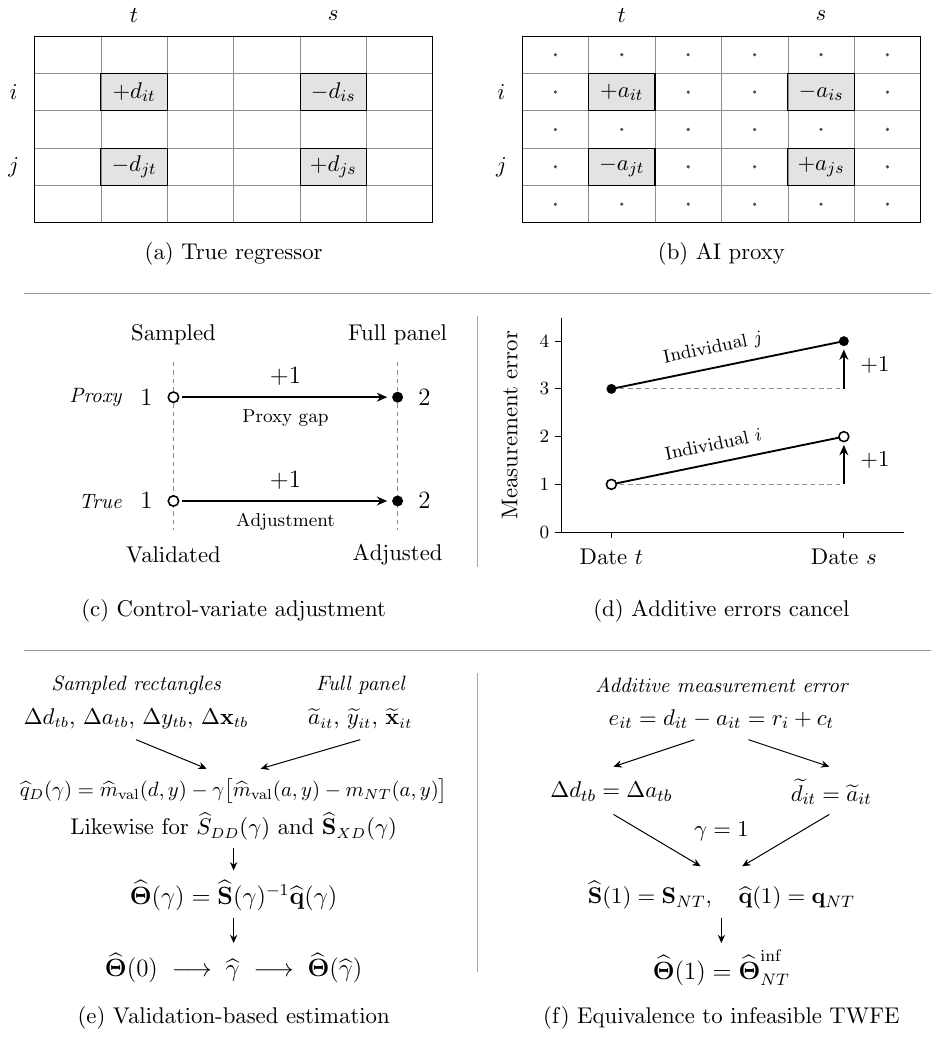}
\caption{Rectangle sampling and validation-based TWFE estimation}
\label{fig:rectangle-sixpanels}
\end{figure}
}

Lemma \ref{L2.1}(i) is the algebraic fact behind the design: summing products of double differences over all rectangles reproduces the within-transformed cross moment, so a uniformly drawn rectangle estimates it without bias. Lemma \ref{L2.1}(ii) refines this statement date by date. Averaging over dates gives the target moment $m_{NT}(\mathbf{v},\mathbf{w})$, and the date-specific part will be used in the HAC inference (cf., Section \ref{Sec3.2}). Both statements are properties of the design and involve no assumption on the AI proxy error $e_{it}$ or on the properties of the panel data.

\subsection{Estimation procedure}\label{Sec2.3}
Lemma \ref{L2.1} provides the conditionally unbiased estimators $\widehat{m}_{\mathrm{val}}(d,y)$, $\widehat{m}_{\mathrm{val}}(d,d)$ and $\widehat{m}_{\mathrm{val}}(\mathbf{x},d)$ of the blocks in $\mathbf{q}_{NT}$ and $\mathbf{S}_{NT}$ that involve $d_{it}$. Their sampling error is of order $(TB)^{-1/2}$, which is large when few rectangles are validated. The AI-generated regressor can reduce this error. To demonstrate this point, define
\begin{eqnarray}
	\widehat{q}_D(\gamma)&:=&\widehat{m}_{\mathrm{val}}(d,y)-\gamma\{\widehat{m}_{\mathrm{val}}(a,y)-m_{NT}(a,y)\},\nonumber\\
	\widehat{S}_{DD}(\gamma)&:=&\widehat{m}_{\mathrm{val}}(d,d)-\gamma\{\widehat{m}_{\mathrm{val}}(a,a)-m_{NT}(a,a)\},\nonumber\\
	\widehat{\mathbf{S}}_{XD}(\gamma)&:=&\widehat{m}_{\mathrm{val}}(\mathbf{x},d)-\gamma\{\widehat{m}_{\mathrm{val}}(\mathbf{x},a)-m_{NT}(\mathbf{x},a)\},\label{eq2.4}
\end{eqnarray}
for a weight $\gamma\in\mathbb{R}$. Each term in braces has conditional mean zero by Lemma \ref{L2.1} and is computed from the same rectangles as the validation moment that it accompanies. When $a_{it}$ is informative about $d_{it}$, the two sampling errors are correlated, and the subtraction offsets part of the validation noise while preserving conditional unbiasedness. 

{Panel (c) of Figure \ref{fig:rectangle-sixpanels} illustrates the control-variate adjustment in the first line of \eqref{eq2.4}. In this example, the cross-moment between the AI proxy and the outcome is 1 when estimated from the sampled rectangles and 2 when computed from the full panel. With $\gamma=1$, this discrepancy is added to the corresponding validation estimate, raising it from 1 to 2.}

The remaining blocks, $\mathbf{q}_X:=m_{NT}(\mathbf{x},y)$ and $\mathbf{S}_{XX}:=m_{NT}(\mathbf{x},\mathbf{x})$, are computed from the observed panel. Combining the blocks gives
\begin{equation}\label{eq2.5}
\widehat{\mathbf{q}}(\gamma):=\begin{pmatrix}\widehat{q}_D(\gamma)\\\mathbf{q}_X\end{pmatrix}\quad \text{and} \quad \widehat{\mathbf{S}}(\gamma):=\begin{pmatrix}\widehat{S}_{DD}(\gamma)&\widehat{\mathbf{S}}_{XD}(\gamma)^{\top}\\\widehat{\mathbf{S}}_{XD}(\gamma)&\mathbf{S}_{XX}\end{pmatrix},
\end{equation}
which satisfy $\mathrm{E}^*\widehat{\mathbf{q}}(\gamma)=\mathbf{q}_{NT}$ and $\mathrm{E}^*\widehat{\mathbf{S}}(\gamma)=\mathbf{S}_{NT}$ for each given $\gamma$. This also motivates the proposal of the following estimator:
\begin{equation}\label{eq2.6}
\widehat{\boldsymbol{\Theta}}(\gamma):=\widehat{\mathbf{S}}(\gamma)^{-1}\widehat{\mathbf{q}}(\gamma).
\end{equation}

When  $\gamma=0$, the estimator uses the validated rectangles but ignores $a_{it}$. {An interesting special case arises when the measurement error has an additive structure. As illustrated in panel (d) of Figure \ref{fig:rectangle-sixpanels} above, the measurement error changes by the same amount for both individuals between any two dates and hence disappears upon double differencing, i.e. $\Delta a_{tb}=\Delta d_{tb}$ and $\widetilde{a}_{it}=\widetilde{d}_{it}$. Consequently, as shown in panel (f) of Figure \ref{fig:rectangle-sixpanels}, setting $\gamma=1$ yields $\widehat{\mathbf{S}}(1)=\mathbf{S}_{NT}$ and $\widehat{\mathbf{q}}(1)=\mathbf{q}_{NT}$, so that $\widehat{\boldsymbol{\Theta}}(1)=\widehat{\boldsymbol{\Theta}}_{NT}^{\mathrm{inf}}$ holds exactly in finite samples.} 

We choose $\gamma$ to minimize the asymptotic variance of $\widehat{\beta}(\gamma)$. Define $\boldsymbol{\Theta}:=(\beta,\boldsymbol{\theta}^{\top})^{\top}$ and
$$
\mathbf{f}_{tb}(\boldsymbol{\Theta}):=c_{NT}\begin{pmatrix}
\Delta d_{tb}(\Delta y_{tb}-\beta\Delta d_{tb}-\Delta\mathbf{x}_{tb}^{\top}\boldsymbol{\theta})\\
-\beta\Delta\mathbf{x}_{tb}\Delta d_{tb}
\end{pmatrix}.
$$

Let $\mathbf{h}_{tb}(\boldsymbol{\Theta})$ be the same expression with $\Delta d_{tb}$ being replaced by $\Delta a_{tb}$. By \eqref{eq2.4} and \eqref{eq2.5}, the part of the estimating equation (i.e., $\widehat{\mathbf{q}}(\gamma)-\widehat{\mathbf{S}}(\gamma)\boldsymbol{\Theta}$) computed from validated observations is 
$$
(TB)^{-1}\sum_{t=1}^{T} \sum_{b=1}^{B}\{\mathbf{f}_{tb}(\boldsymbol{\Theta})
-\gamma\mathbf{h}_{tb}(\boldsymbol{\Theta})\}.
$$
Hence, $\gamma$ affects the validation sampling variance of the estimating equation only through this average. Moreover, since $\widehat{\beta}(\gamma)-\beta_0 = \mathbf{e}_1^\top\widehat{\mathbf{S}}(\gamma)^{-1} \left\{\widehat{\mathbf{q}}(\gamma)-\widehat{\mathbf{S}}(\gamma)\boldsymbol{\Theta}_0\right\}$ with $\mathbf{e}_1=(1,0,\ldots,0)^{\top}$, the first row of $\mathbf{S}_{NT}^{-1}$ approximately determines how errors in these equations affect $\widehat{\beta}(\gamma)$.

Using the preliminary estimates $\widetilde{\boldsymbol{\Theta}} =\widehat{\boldsymbol{\Theta}}(0)$ and $\widetilde{\mathbf{v}}
=\widehat{\mathbf{S}}(0)^{-1}\mathbf{e}_1$, define $\widehat{f}_{tb}=\widetilde{\mathbf{v}}^{\top}
\mathbf{f}_{tb}(\widetilde{\boldsymbol{\Theta}})$ and $\widehat{h}_{tb}=\widetilde{\mathbf{v}}^{\top}\mathbf{h}_{tb}(\widetilde{\boldsymbol{\Theta}})$, so the variation of $\widehat{f}_{tb}-\gamma\widehat{h}_{tb}$ measures the validation-sampling variation relevant to $\widehat{\beta}(\gamma)$. We choose $\gamma$ to minimize the estimated validation variance, which is proportional to
$$
\sum_{t=1}^{T}\sum_{b=1}^{B}\left\{(\widehat{f}_{tb}-\overline{\widehat{f}}_t)-\gamma(\widehat{h}_{tb}-\overline{\widehat{h}}_t)\right\}^{2},
$$
where $\overline{\widehat{f}}_t=B^{-1}\sum_{b=1}^{B} \widehat{f}_{tb}$ and $\overline{\widehat{h}}_t=B^{-1}\sum_{b=1}^{B} \widehat{h}_{tb}$. Minimizing this quadratic function gives
\begin{equation}\label{eq2.7}
\widehat{\gamma}= \frac{\sum_{t=1}^{T}\sum_{b=1}^{B}(\widehat{f}_{tb}-\overline{\widehat{f}}_t)(\widehat{h}_{tb}-\overline{\widehat{h}}_t)}{\sum_{t=1}^{T}\sum_{b=1}^{B}(\widehat{h}_{tb}-\overline{\widehat{h}}_t)^2}.
\end{equation}

Substituting this weight into \eqref{eq2.6} gives the validation-based TWFE estimator:
$$
\widehat{\boldsymbol{\Theta}} = \widehat{\boldsymbol{\Theta}}(\widehat{\gamma}).
$$
{Panel (e) of Figure \ref{fig:rectangle-sixpanels} above also summarizes the estimation procedure. We first obtain the preliminary estimator $\widehat{\boldsymbol{\Theta}}(0)$ using the validation sample, then estimate the control-variate weight $\widehat{\gamma}$ by \eqref{eq2.7}, and finally compute $\widehat{\boldsymbol{\Theta}}(\widehat\gamma)$.}

\section{Asymptotic theory}\label{Sec3}
In this section, we derive the asymptotic distribution of the proposed estimator and develop procedures for inference. Section \ref{Sec3.1} establishes the limiting distributions with fixed and estimated control-variate weights and characterizes the variance reduction attainable with the optimal weight. Section \ref{Sec3.2} constructs an adjusted HAC covariance estimator that accounts for both panel data variation and validation sampling variation. Section \ref{Sec3.3} derives the limiting distribution of the estimated weight and uses it to construct a confidence interval practically.

\subsection{Limiting distributions}\label{Sec3.1}
Let $\boldsymbol{\varphi}_{tb}:=(\mathbf{f}_{tb}(\boldsymbol{\Theta}_0)^{\top},\mathbf{h}_{tb}(\boldsymbol{\Theta}_0)^{\top})^{\top}$, and write $\boldsymbol{\varphi}_{ij,ts}$ for the value of $\boldsymbol{\varphi}_{tb}$ on the rectangle $(i,j,s)\in\mathcal{R}_t$. Conditional on the panel, $\boldsymbol{\varphi}_{t1}$ is uniformly distributed over the $N(N-1)(T-1)$ values $\{\boldsymbol{\varphi}_{ij,ts}:(i,j,s)\in\mathcal{R}_t\}$, so that
{\small
$$
\mathrm{Var}^*(\boldsymbol{\varphi}_{t1})=\frac{1}{|\mathcal{R}_t|}\sum_{(i,j,s)\in\mathcal{R}_t}\boldsymbol{\varphi}_{ij,ts}\boldsymbol{\varphi}_{ij,ts}^{\top}-\frac{1}{|\mathcal{R}_t|^2}\left(\sum_{(i,j,s)\in\mathcal{R}_t}\boldsymbol{\varphi}_{ij,ts} \right)\left(\sum_{(i,j,s)\in\mathcal{R}_t}\boldsymbol{\varphi}_{ij,ts}\right)^{\top}.
$$}

To facilitate our asymptotic analyses, we make the following assumptions.

\medskip

\begin{assumption}\label{Ass1}
As $N,T\to\infty$,
\begin{enumerate}[label=\textup{(\roman*)},leftmargin=*]
\item $\mathbf{S}_{NT}\to_P\mathbf{S} \succ0$ and $\mathbf{Z}_{NT}:=\frac{1}{\sqrt{NT}} \sum_{i=1}^N\sum_{t=1}^T\widetilde{\mathbf{z}}_{it}\widetilde{u}_{it}\to_D\mathcal{N}(\mathbf{0},\boldsymbol{\Omega})$ with $\mathbf{z}_{it}=(d_{it},\mathbf{x}_{it}^{\top})^{\top}$;

\item $\frac{1}{NT} \sum_{i=1}^N\sum_{t=1}^T|\widetilde{\mathbf{w}}_{it}|_2^{4+2\delta}=O_P(1)$ for some $\delta>0$, where $\mathbf{w}_{it}:=(d_{it},a_{it},\mathbf{x}_{it}^{\top},u_{it})^{\top}$;

\item $T^{-1}\sum_{t=1}^T\mathrm{Var}^*(\boldsymbol{\varphi}_{t1})\to_P\boldsymbol{\Phi}$, where $\boldsymbol{\Phi}$ is a nonrandom matrix.
\end{enumerate}
\end{assumption}

\medskip

Assumption \ref{Ass1}(i) ensures that the infeasible TWFE estimator satisfies 
\be
\sqrt{NT}(\widehat{\boldsymbol{\Theta}}_{NT}^{\mathrm{inf}}-\boldsymbol{\Theta}_0)\to_D\mathcal{N}(\mathbf{0},\mathbf{S}^{-1}\boldsymbol{\Omega}\mathbf{S}^{-1}).
\nonumber
\ee

It holds when the regressors are strictly exogenous and the error terms are weakly dependent over time and across individuals. Primitive conditions based on panel physical dependence measure can be found in \cite{gao2024higher,gao2026robust}. As shown therein, this framework covers a wide range of empirically relevant data generating processes (DGPs), including high-dimensional linear processes with serial autocorrelation, cross--sectional heteroskedasticity, and weak cross--sectional or network--type of dependence; and nonlinear and conditionally heteroskedastic processes, such as high--dimensional GARCH models. Notably, since the error terms are of weak temporal and cross-sectional dependence, {the within-transformed regressors} require only weak temporal dependence to ensure $\mathbf{S}_{NT}\to_P\mathbf{S}$ and need not be weakly cross-sectionally dependent.

Assumption \ref{Ass1}(ii) is a mild moment condition. The matrix $\mathrm{Var}^*(\boldsymbol{\varphi}_{t1})$ in Assumption \ref{Ass1}(iii) is a finite-population variance in the sense of survey sampling \citep{sarndal2003model}. Each component of $\boldsymbol{\varphi}_{t1}$ is quadratic in the rectangle differences. Thus, the entries of $T^{-1}\sum_{t=1}^T\mathrm{Var}^*(\boldsymbol{\varphi}_{t1})$ can be expressed in terms of time averages of products involving up to four coordinates of the {within-transformed pairwise differences $\widetilde{\mathbf{w}}_{it}-\widetilde{\mathbf{w}}_{jt}$}. Under suitable moment conditions and weak temporal dependence, these products satisfy a law of large numbers over time without imposing any restriction on the cross-sectional dependence.

An important feature of Assumption \ref{Ass1} is that it allows a broad class of nonstationary regressors of the form:
$$
(d_{it},a_{it},\mathbf{x}_{it}^{\top})^{\top}=\boldsymbol{\mu}_i+\boldsymbol{\nu}_t+\boldsymbol{\xi}_{it},
$$
where $\boldsymbol{\mu}_i$ and $\boldsymbol{\nu}_t$ are arbitrary individual and time effects requiring neither stationarity, nor independence conditions. Specifically, $\boldsymbol{\nu}_t$ may contain either a random walk component or deterministic trend associated with structural breaks, or a mixture of both, as well as time-varying shifts in AI proxy bias. Note that the within--transformation and the rectangle--based double differences eliminate $\boldsymbol{\mu}_i$ and $\boldsymbol{\nu}_t$ identically in finite samples. Consequently, all estimation and inferential procedures proposed in Sections~\ref{Sec2}--\ref{Sec4} are invariant to $\boldsymbol{\mu}_i$ and $\boldsymbol{\nu}_t$, and it suffices to verify our assumptions with $\boldsymbol{\xi}_{it}$ in place of $\mathbf{w}_{it}$.
	
Let $r=p+1$ and partition $\boldsymbol{\Phi}$ into the $r\times r$ blocks $\boldsymbol{\Psi}_{ff}$, $\boldsymbol{\Psi}_{fh}$, $\boldsymbol{\Psi}_{fh}^{\top}$ and $\boldsymbol{\Psi}_{hh}$ conformably with $\boldsymbol{\varphi}_{tb}$, and define
\begin{equation}\label{eq3.1}
	\boldsymbol{\Psi}(\gamma):=\boldsymbol{\Psi}_{ff}-\gamma(\boldsymbol{\Psi}_{fh}+\boldsymbol{\Psi}_{fh}^{\top})+\gamma^2\boldsymbol{\Psi}_{hh},
\end{equation}
which is the limit of $T^{-1}\sum_{t=1}^T\mathrm{Var}^*\{\mathbf{f}_{t1}(\boldsymbol{\Theta}_0)-\gamma\mathbf{h}_{t1}(\boldsymbol{\Theta}_0)\}$. The first theorem gives the limiting distribution of the estimator \eqref{eq2.6} with a fixed weight.

\medskip

\renewcommand{\thetheorem}{\arabic{theorem}}
\begin{theorem}\label{Thm1}
Under Assumption~\ref{Ass1}, if $\lambda_{NB}:=B/(N+B)\to\lambda\in[0,1]$, then for any fixed $\gamma\in\mathbb{R}$
$$ \frac{\widehat{\boldsymbol{\Theta}}(\gamma)-\boldsymbol{\Theta}_0}{\{(NT)^{-1}+(TB)^{-1}\}^{1/2}}\to_D\mathcal{N}(\mathbf{0},\boldsymbol{\Sigma}_{\gamma}), $$
where $\boldsymbol{\Sigma}_{\gamma}:=\mathbf{S}^{-1}\{\lambda\boldsymbol{\Omega}+(1-\lambda)\boldsymbol{\Psi}(\gamma)\}\mathbf{S}^{-1}$.
\end{theorem}

\medskip

Theorem \ref{Thm1} shows that the covariance matrix of $\widehat{\boldsymbol{\Theta}}(\gamma)$ is approximately $(NT)^{-1}\mathbf{S}^{-1}\boldsymbol{\Omega}\mathbf{S}^{-1}+(TB)^{-1}\mathbf{S}^{-1}\boldsymbol{\Psi}(\gamma)\mathbf{S}^{-1}$. The first term is the variance of the infeasible estimator, while the second term is the price of measuring $d_{it}$ on a small validation sample only. If $B/N\to0$, as in the case when $B$ is fixed, then the rate is $(TB)^{-1/2}$ and the limiting distribution is driven by the validation error alone. Such a loss is to be expected when $e_{it}$ is unrestricted, since the validation sample is then the only source of information on the relation between $d_{it}$ and $a_{it}$. What the AI-generated regressor can change is the estimation efficiency, as the next result shows.

\medskip

\begin{proposition}\label{P3.1}
Under the conditions of Theorem \ref{Thm1}, let $\mathbf{v}:=\mathbf{S}^{-1}\mathbf{e}_1$, $\sigma_{ff}:=\mathbf{v}^{\top}\boldsymbol{\Psi}_{ff}\mathbf{v}>0$, $\sigma_{fh}:=\mathbf{v}^{\top}\boldsymbol{\Psi}_{fh}\mathbf{v}$ and $\sigma_{hh}:=\mathbf{v}^{\top}\boldsymbol{\Psi}_{hh}\mathbf{v}>0$. Then the asymptotic variance of $\widehat{\beta}(\gamma)$ is
$$
\mathbf{e}_1^{\top}\boldsymbol{\Sigma}_{\gamma}\mathbf{e}_1=\lambda\mathbf{v}^{\top}\boldsymbol{\Omega}\mathbf{v}+(1-\lambda)(\sigma_{ff}-2\gamma\sigma_{fh}+\gamma^2\sigma_{hh}).
$$
The weight $\gamma_*:=\sigma_{fh}/\sigma_{hh}$ minimizes the validation variance and satisfies
$$
\mathbf{e}_1^{\top}\boldsymbol{\Sigma}_{\gamma_*}\mathbf{e}_1=\lambda\mathbf{v}^{\top}\boldsymbol{\Omega}\mathbf{v}+(1-\lambda)\sigma_{ff}\left(1-\frac{\sigma_{fh}^2}{\sigma_{ff}\sigma_{hh}}\right).
$$
\end{proposition}

\medskip

Proposition \ref{P3.1} states that the optimal weight multiplies the validation component $(1-\lambda)\sigma_{ff}$ of the validation-only estimator (i.e., $\gamma=0$) by $1-\sigma_{fh}^2/(\sigma_{ff}\sigma_{hh})$. The gain is therefore governed by the squared correlation between $\mathbf{v}^{\top}\mathbf{f}_{tb}(\boldsymbol{\Theta}_0)$ and $\mathbf{v}^{\top}\mathbf{h}_{tb}(\boldsymbol{\Theta}_0)$. In addition, if $e_{it}$ is additive in individual and time effects, the two variables coincide, so $\gamma_*=1$ and the validation component vanishes.

We next turn to the proposed estimator $\widehat{\boldsymbol{\Theta}}=\widehat{\boldsymbol{\Theta}}(\widehat{\gamma})$.

\medskip

\begin{theorem}\label{Thm2}
Let Assumption \ref{Ass1} hold, and suppose that $\lambda_{NB}\to\lambda\in[0,1]$ and $\sigma_{hh}>0$. Then
\begin{enumerate}[label=\textup{(\roman*)},leftmargin=*]
\item $\widehat{\gamma}\to_P\gamma_*$;
\item $\frac{\widehat{\boldsymbol{\Theta}}-\boldsymbol{\Theta}_0}{\{(NT)^{-1}+(TB)^{-1}\}^{1/2}}\to_D\mathcal{N}(\mathbf{0},\boldsymbol{\Sigma}_{\gamma_*})$.
\end{enumerate}
\end{theorem}

\medskip

Theorem \ref{Thm2} establishes the first-order asymptotic equivalence of $\widehat{\boldsymbol{\Theta}}$ and the estimator evaluated at the unknown optimal weight $\gamma_*$. By Lemma  \ref{L3}(i), the estimating function at $\boldsymbol{\Theta}_0$ is affine in $\gamma$ and satisfies
$$
\widehat{\mathbf{q}}(\gamma)-\widehat{\mathbf{S}}(\gamma)\boldsymbol{\Theta}_0=\widehat{\mathbf{q}}(\gamma_*)-\widehat{\mathbf{S}}(\gamma_*)\boldsymbol{\Theta}_0-(\gamma-\gamma_*)\frac{1}{TB}\sum_{t=1}^T\sum_{b=1}^B\{\mathbf{h}_{tb}(\boldsymbol{\Theta}_0)-\mathrm{E}^*\mathbf{h}_{tb}(\boldsymbol{\Theta}_0)\}.
$$
Under the validation design, the average of the centered terms in the above is $O_P((TB)^{-1/2})$. Since $\widehat{\gamma}-\gamma_*=o_P(1)$, substituting $\widehat{\gamma}$ for $\gamma_*$ changes the estimating function by $o_P((TB)^{-1/2})$, which is negligible under the normalization in the theorem.

\subsection{Adjusted HAC covariance matrix}\label{Sec3.2}
We now estimate the covariance matrix of $\widehat{\boldsymbol{\Theta}}$, which is subject to two sources of randomness. For $\boldsymbol{\Omega}$, if $d_{it}$ were fully observed, the panel HAC covariance estimator would be
$$
\frac{1}{T}\sum_{t=1}^{T}\sum_{v=1}^{T}
\mathbf{s}_t(\widehat{\boldsymbol{\Theta}}_{NT}^{\mathrm{inf}})
\mathbf{s}_v(\widehat{\boldsymbol{\Theta}}_{NT}^{\mathrm{inf}})^{\top}
K\left(\frac{t-v}{\ell}\right),
$$
where $\mathbf{s}_t(\boldsymbol{\Theta}) := N^{-1/2}\sum_{i=1}^{N}\widetilde{\mathbf{z}}_{it}
(\widetilde{y}_{it}-\widetilde{\mathbf{z}}_{it}^{\top}\boldsymbol{\Theta})$, $K(\cdot)$ is the kernel function and $\ell$ is the bandwidth. Under suitable conditions, this HAC covariance estimator is robust to cross-sectional and serial correlations \citep{gao2024higher,gao2026robust}. However, with sparse validation, $\mathbf{s}_t(\boldsymbol{\Theta})$ is not available. We next show how to reconstruct $\mathbf{s}_t(\boldsymbol{\Theta})$ and how to adjust the HAC estimator to account for the additional validation noise.

For fixed $(\boldsymbol{\Theta},\gamma)$, \eqref{eq2.4} and \eqref{eq2.5} give the decomposition
\begin{equation}\label{eq3.2}
\sqrt{N}\{\widehat{\mathbf{q}}(\gamma)
-\widehat{\mathbf{S}}(\gamma)\boldsymbol{\Theta}\}
=\frac{1}{T}\sum_{t=1}^{T}\mathbf{b}_t(\boldsymbol{\Theta},\gamma)
+\frac{1}{TB}\sum_{t=1}^{T}\sum_{b=1}^{B}\mathbf{r}_{tb}(\boldsymbol{\Theta},\gamma),
\end{equation}
where $\mathbf{r}_{tb}(\boldsymbol{\Theta},\gamma):=\sqrt{N}\{\mathbf{f}_{tb}(\boldsymbol{\Theta})-\gamma\mathbf{h}_{tb}(\boldsymbol{\Theta})\}$ and
$$
\mathbf{b}_t(\boldsymbol{\Theta},\gamma):=\frac{1}{\sqrt{N}}\sum_{i=1}^{N}\begin{pmatrix}
\gamma\widetilde{a}_{it}
(\widetilde{y}_{it}-\beta\widetilde{a}_{it}-\widetilde{\mathbf{x}}_{it}^{\top}\boldsymbol{\theta})\\
\widetilde{\mathbf{x}}_{it}
(\widetilde{y}_{it}-\widetilde{\mathbf{x}}_{it}^{\top}\boldsymbol{\theta}
-\gamma\beta\widetilde{a}_{it})
\end{pmatrix}.
$$

The first term of \eqref{eq3.2} is computed from the entire panel and the second from the validation draws. Let $\overline{\mathbf{r}}_t(\boldsymbol{\Theta},\gamma)=B^{-1}\sum_{b=1}^{B}\mathbf{r}_{tb}(\boldsymbol{\Theta},\gamma)$ and $\overline{\mathbf{r}}(\boldsymbol{\Theta},\gamma)=T^{-1}\sum_{t=1}^{T}\overline{\mathbf{r}}_t(\boldsymbol{\Theta},\gamma)$. Lemma~\ref{L2.1}(ii) implies $\mathrm{E}^*(2\overline{\mathbf{r}}_t(\boldsymbol{\Theta},\gamma)-\overline{\mathbf{r}}(\boldsymbol{\Theta},\gamma)) =\mathbf{s}_t(\boldsymbol{\Theta})-\mathbf{b}_t(\boldsymbol{\Theta},\gamma)$.
Hence, $\mathbf{s}_t(\boldsymbol{\Theta})$ is recovered in conditional expectation by
\begin{equation}\label{eq3.3}
\mathbf{g}_t(\boldsymbol{\Theta},\gamma):=\mathbf{b}_t(\boldsymbol{\Theta},\gamma)+2\overline{\mathbf{r}}_t(\boldsymbol{\Theta},\gamma)-\overline{\mathbf{r}}(\boldsymbol{\Theta},\gamma)
\quad\text{and} \quad
\mathrm{E}^*\mathbf{g}_t(\boldsymbol{\Theta},\gamma)=\mathbf{s}_t(\boldsymbol{\Theta}).
\end{equation}
Accordingly, the reconstruction error in \eqref{eq3.3} and its time average satisfy
$$
\mathbf{g}_t(\boldsymbol{\Theta},\gamma)-\mathbf{s}_t(\boldsymbol{\Theta})=2\boldsymbol{\varepsilon}_t(\boldsymbol{\Theta},\gamma)-\overline{\boldsymbol{\varepsilon}}(\boldsymbol{\Theta},\gamma)
\quad \text{and} \quad
\frac{1}{T}\sum_{t=1}^T\{\mathbf{g}_t(\boldsymbol{\Theta},\gamma)-\mathbf{s}_t(\boldsymbol{\Theta})\}=\overline{\boldsymbol{\varepsilon}}(\boldsymbol{\Theta},\gamma),
$$
where $\boldsymbol{\varepsilon}_t(\boldsymbol{\Theta},\gamma):=\overline{\mathbf{r}}_t(\boldsymbol{\Theta},\gamma)-\mathrm{E}^*\overline{\mathbf{r}}_t(\boldsymbol{\Theta},\gamma)$ and $\overline{\boldsymbol{\varepsilon}}(\boldsymbol{\Theta},\gamma):=T^{-1}\sum_{t=1}^T\boldsymbol{\varepsilon}_t(\boldsymbol{\Theta},\gamma)$. 

The validation error thus contributes $2(\boldsymbol{\varepsilon}_t-\overline{\boldsymbol{\varepsilon}})$ to the centered reconstructed $\mathbf{s}_t(\boldsymbol{\Theta})$. Conditional on the panel, the errors $\boldsymbol{\varepsilon}_t$ are independent across dates with mean zero, and the covariance matrix of $\boldsymbol{\varepsilon}_t$ is estimated without bias by
$$
\widehat{\mathbf{V}}_t(\boldsymbol{\Theta},\gamma):=\frac{1}{B(B-1)}\sum_{b=1}^B(\mathbf{r}_{tb}(\boldsymbol{\Theta},\gamma)-\overline{\mathbf{r}}_t(\boldsymbol{\Theta},\gamma))(\mathbf{r}_{tb}(\boldsymbol{\Theta},\gamma)-\overline{\mathbf{r}}_t(\boldsymbol{\Theta},\gamma))^{\top}.
$$
Accordingly, we construct the adjusted HAC covariance estimator as
\begin{equation}\label{eq3.4}
\widehat{\mathbf{W}}:=
\underbrace{
\frac{1}{T}\sum_{t=1}^{T}\sum_{s=1}^{T}K\left(\frac{t-s}{\ell}\right)
\widehat{\mathbf{g}}_t\widehat{\mathbf{g}}_s^{\top}
-\frac{4}{T}\sum_{t=1}^{T}\omega_t\widehat{\mathbf{V}}_t
}_{\text{panel long-run covariance}}
+\underbrace{
\frac{1}{T}\sum_{t=1}^{T}\widehat{\mathbf{V}}_t
}_{\text{validation sampling component}},
\end{equation}
where $\widehat{\mathbf{g}}_t:= \mathbf{g}_t(\widehat{\boldsymbol{\Theta}},\widehat{\gamma})$, $\widehat{\mathbf{V}}_t:=\widehat{\mathbf{V}}_t(\widehat{\boldsymbol{\Theta}},\widehat{\gamma})$, and the finite-sample weight $\omega_t$\footnote{The weight $\omega_t$ accounts for the finite-sample effect of time demeaning on the validation-noise contribution to the kernel sum. Under the stated kernel conditions, $\omega_t=1+O(\ell/T)$ uniformly in $t$.} is given by
$$
\omega_t:=1-2T^{-1}\sum_{s=1}^TK((t-s)/\ell)+T^{-2}\sum_{s=1}^T\sum_{s'=1}^TK((s-s')/\ell).
$$

To ensure a positive semidefinite estimate while retaining the validation
component, we set
$$
\widehat{\mathbf{W}}_{+}
:=\Pi_{+}(\widehat{\mathbf{W}}-\overline{\widehat{\mathbf{V}}})+\overline{\widehat{\mathbf{V}}},
$$
where $\Pi_{+}$ replaces negative eigenvalues by zero and $\overline{\widehat{\mathbf{V}}}:=\frac{1}{T}\sum_{t=1}^{T}\widehat{\mathbf{V}}_t$. To study $\widehat{\mathbf{W}}_{+}$, we impose the following conditions.

\medskip
\begin{assumption}\label{Ass2}
	\item
	\begin{enumerate}[label=\textup{(\roman*)},leftmargin=*]
		\item The kernel $K:\mathbb{R}\to[-1,1]$ is symmetric and continuous at zero with $K(0)=1$ and $\sup_{\ell\geq1}\ell^{-1}\sum_{j=-\infty}^{\infty}|K(j/\ell)|<\infty$, and the bandwidth satisfies $\ell\to\infty$ and $\ell^2/T\to0$;
		\item $T^{-1}\sum_{t=1}^T\sum_{s=1}^TK((t-s)/\ell) \, \mathbf{s}_t \, \mathbf{s}_s^{\top}\to_P\boldsymbol{\Omega}$ and $T^{-1}\sum_{t=1}^T|\mathbf{s}_t|_2^4=O_P(1)$, where $\mathbf{s}_t :=\mathbf{s}_t(\boldsymbol{\Theta}_0)$;
		\item $(NT)^{-1}\sum_{i=1}^N\sum_{t=1}^T|\widetilde{\mathbf{w}}_{it}|_2^{8}=O_P(1)$.
	\end{enumerate}
\end{assumption}

\medskip

Assumption \ref{Ass2}(i) covers the widely used kernel functions, such as the Bartlett, Parzen and quadratic spectral kernels. Assumption \ref{Ass2}(ii) requires the infeasible panel HAC estimator based on $\{\mathbf{s}_t\}_{t=1}^T$ to converge to $\boldsymbol{\Omega}$ and the sample fourth moment of $\mathbf{s}_t$ to be bounded in probability. Both conditions hold under the same panel physical dependence framework and broad class of DGPs discussed after Assumption \ref{Ass1}(i), allowing for unknown serial and cross-sectional dependence \citep{gao2024higher,gao2026robust}. Assumption \ref{Ass2}(iii) provides the eighth moments needed to control products of the reconstructed moment vectors. Under these conditions, the adjusted HAC estimator consistently estimates both sources of variation in Theorem \ref{Thm2}, as stated below.

\medskip

\begin{theorem}\label{Thm3}
Let Assumptions \ref{Ass1} and \ref{Ass2} hold, and suppose that $\lambda_{NB}\to\lambda\in[0,1]$ and $\sigma_{hh}>0$. Then 
$$
\lambda_{NB}\widehat{\mathbf{W}}_{+}\to_P\lambda\boldsymbol{\Omega}+(1-\lambda)\boldsymbol{\Psi}(\gamma_*).
$$
\end{theorem}

\medskip

The normalization $\lambda_{NB}$ accounts for a validation variance of order $N/B$ on the $\sqrt{NT}$ scale. For fixed or diverging $B$, the resulting standard error for $\widehat{\beta}(\widehat{\gamma})$ is
$$ 
\widehat{\mathrm{se}}\{\widehat{\beta}(\widehat{\gamma})\}=\left\{\frac{1}{NT}\mathbf{e}_1^{\top}\widehat{\mathbf{S}}(\widehat{\gamma})^{-1}\widehat{\mathbf{W}}_{+}\widehat{\mathbf{S}}(\widehat{\gamma})^{-1}\mathbf{e}_1\right\}^{1/2}.
$$

\subsection{Inference on the control-variate weight}\label{Sec3.3}
We now consider inference on the control-variate weight that minimizes the validation variance. Testing whether this weight differs from zero (or from the prediction-powered benchmark $\gamma=1$) allows practitioners to assess whether, and how strongly, the AI proxy improves estimation precision.

Let $\mathbf{v}_{NT}:=\mathbf{S}_{NT}^{-1}\mathbf{e}_1$, $f_{tb}^{0}:=\mathbf{v}_{NT}^{\top}\mathbf{f}_{tb}(\boldsymbol{\Theta}_0)$ and $h_{tb}^{0}:=\mathbf{v}_{NT}^{\top}\mathbf{h}_{tb}(\boldsymbol{\Theta}_0)$. The weight that uniquely minimizes $T^{-1}\sum_{t=1}^T\mathrm{Var}^*(f_{t1}^{0}- \gamma h_{t1}^{0})$ is
\begin{equation}\label{eq3.5}
	\gamma_{NT}^{o}:=\frac{T^{-1}\sum_{t=1}^T\mathrm{Cov}^*(h_{t1}^{0},f_{t1}^{0})}{H_{NT}},
\end{equation}
where $H_{NT}:=\frac{1}{T}\sum_{t=1}^T\mathrm{Var}^*(h_{t1}^{0})>0$. Here $\gamma_{NT}^{o}$ is the optimal control-variate weight for the realized panel, and $\gamma_{NT}^{o}\to_P\gamma_*$ under Assumption~\ref{Ass1}. Centering inference at $\gamma_{NT}^{o}$ directly evaluates the variance-reduction benefit of the AI proxy on the panel at hand.

Under the moment conditions in Assumption~\ref{Ass3} below, linearizing the first-order condition defining $\widehat{\gamma}$ in \eqref{eq2.7} yields (see Lemma~\ref{L5}(iv))
\begin{equation}\label{eq3.6}
\widehat{H}(\widehat{\gamma}-\gamma_{NT}^{o})=\frac{\mathbf{c}_{\Theta,NT}^{\top}\mathbf{Z}_{NT}}{\sqrt{NT}}+\frac{W_{NTB}}{\sqrt{TB}}+O_P\big((NT)^{-1}+(TB)^{-1}\big),
\end{equation}
where $\widehat{H}= \{T(B-1)\}^{-1}\sum_{t=1}^{T}\sum_{b=1}^{B}(\widehat{h}_{tb}-\overline{\widehat{h}}_{t})^2$. Intuitively, the first term captures full-panel variation, while the second term collects all validation sampling errors. Conditional on the panel, $W_{NTB}$ has mean zero and variance $\tau_{NTB}^2:=\mathrm{Var}^*(W_{NTB})$. Explicit expressions for $\mathbf{c}_{\Theta,NT}$, $W_{NTB}$ and $\tau_{NTB}^2$ are given in Appendix \ref{AP.A1.weight} for the sake of presentation.

To proceed, we require the following conditions to hold.
\medskip
\begin{assumption}\label{Ass3}
As $N,T\to\infty$,
\begin{enumerate}[label=\textup{(\roman*)},leftmargin=*]
\item $(NT)^{-1}\sum_{i=1}^N\sum_{t=1}^T|\widetilde{\mathbf{w}}_{it}|_2^{8+4\delta}=O_P(1)$ for some $\delta>0$;
\item $\mathbf{c}_{\Theta,NT}\to_P\mathbf{c}_{\Theta}$ and $\tau_{NTB}^2\to_P\tau_0^2$, where $\mathbf{c}_{\Theta}\in\mathbb{R}^r$ and $\tau_0^2\in[0,\infty)$ are nonrandom.
\end{enumerate}
\end{assumption}

\medskip

Assumption~\ref{Ass3}(i) strengthens the moment condition to control products of four rectangle differences arising in the estimation of $\widehat{\gamma}$. Assumption \ref{Ass3}(ii) is the analogue of Assumption~\ref{Ass1}(iii) for $\widehat{\gamma}$. Both $\mathbf{c}_{\Theta,NT}$ and $\tau_{NTB}^2$ can be expressed in terms of time averages of products of the {within-transformed pairwise differences $\widetilde{\mathbf{w}}_{it}-\widetilde{\mathbf{w}}_{jt}$}, with $\tau_{NTB}^2$ involving up to eight coordinates; under the moment bound in Assumption~\ref{Ass3}(i) and weak temporal dependence, these averages converge in probability by a law of large numbers over time, again without restricting cross-sectional dependence.

To estimate the asymptotic variance of $\widehat{\gamma}$, we estimate the panel and validation variance components in \eqref{eq3.6} separately:
\begin{equation}\label{eq3.7}
	\widehat{\sigma}_\gamma^2:=\frac{\lambda_{NB}\,\widehat{\mathbf{c}}_{\Theta}^{\top}\widehat{\boldsymbol{\Omega}}_{\mathrm{pan}}\widehat{\mathbf{c}}_{\Theta}+(1-\lambda_{NB})\widehat{\tau}_{NTB}^2}{\widehat{H}^2},
\end{equation}
where explicit formulas for $\widehat{\mathbf{c}}_{\Theta}$ and $\widehat{\tau}_{NTB}^2$ are collected in Appendix \ref{AP.A1.weight}, and $\widehat{\boldsymbol{\Omega}}_{\mathrm{pan}}:=\Pi_{+}(\widehat{\mathbf{W}}-\overline{\widehat{\mathbf{V}}})$ is the panel long-run covariance component. 

We then summarize the asymptotic properties of $\widehat{\gamma}$ in the following theorem.

\medskip

\begin{theorem}\label{Thm4}

\begin{enumerate}[label=\textup{(\roman*)},leftmargin=*]
\item Let Assumptions \ref{Ass1} and \ref{Ass3} hold, and $\lambda_{NB}\to\lambda\in[0,1]$ and $\sigma_{hh}>0$. Then $\displaystyle\frac{\widehat{\gamma}-\gamma_{NT}^{o}}{\{(NT)^{-1}+(TB)^{-1}\}^{1/2}}\to_D\mathcal{N}(0,\sigma_\gamma^2)$, where $\sigma_\gamma^2:=\frac{\{\lambda\mathbf{c}_{\Theta}^{\top}\boldsymbol{\Omega}\mathbf{c}_{\Theta}+(1-\lambda)\tau_0^2\}}{\sigma_{hh}^2}$.
\item If Assumptions \ref{Ass1}--\ref{Ass3} all hold, and $B\geq4$, then $\widehat{\sigma}_\gamma^2\to_P\sigma_\gamma^2$.
\end{enumerate}
\end{theorem}

\section{Extensions}\label{Sec4}

In this section, we extend our framework in two directions. Section \ref{Sec4.1} combines multiple AI proxies for a single regressor generated by different LLMs or prompts to improve efficiency and mitigate $p$-hacking. Section \ref{Sec4.2} considers a two-stage validation design in which rectangles are drawn on a random subset of dates to further reduce validation costs.

\subsection{Combining multiple AI proxies}\label{Sec4.1}
In empirical applications, researchers often have access to different LLMs or prompting strategies that produce a fixed number $M$ of AI proxies $\mathbf{a}_{it}:=(a_{1it},\ldots,a_{Mit})^{\top}\in\mathbb{R}^M$ of $d_{it}$. Combining a prespecified set of proxies can improve the precision of $\widehat{\beta}$ and limits discretion over which LLM or prompt to report.

For a weight $\boldsymbol{\gamma}:=(\gamma_1,\ldots,\gamma_M)^{\top}\in\mathbb{R}^M$, we replace the scalar control-variate adjustment in \eqref{eq2.4} with a linear combination over $k=1,...,M$, e.g.,
$$
\widehat{S}_{DD}(\boldsymbol{\gamma}):=\widehat{m}_{\mathrm{val}}(d,d)-\sum_{k=1}^M\gamma_k\{\widehat{m}_{\mathrm{val}}(a_k,a_k)-m_{NT}(a_k,a_k)\}.
$$
The estimators $\widehat{q}_D(\boldsymbol{\gamma})$ and $\widehat{\mathbf{S}}_{XD}(\boldsymbol{\gamma})$ are obtained analogously, and we form $\widehat{\mathbf{q}}(\boldsymbol{\gamma})$ and $\widehat{\mathbf{S}}(\boldsymbol{\gamma})$ as in \eqref{eq2.5}. As in \eqref{eq2.6}, for a fixed $\boldsymbol{\gamma}$, the estimator is
$$
\widehat{\boldsymbol{\Theta}}(\boldsymbol{\gamma}):=\widehat{\mathbf{S}}(\boldsymbol{\gamma})^{-1}\widehat{\mathbf{q}}(\boldsymbol{\gamma}).
$$

The choice of weights follows the same principle as in Section \ref{Sec2.3}. Let $\mathbf h_{k,tb}(\boldsymbol\Theta)$ denote $\mathbf h_{tb}(\boldsymbol\Theta)$ in Section~\ref{Sec2.3} evaluated at $a_{kit}$, and define $\mathbf H_{tb}(\boldsymbol\Theta):=\left(\mathbf h_{1,tb}(\boldsymbol\Theta),\ldots,\mathbf h_{M,tb}(\boldsymbol\Theta)\right)$. With $\widehat{\mathbf h}_{tb}:=\mathbf H_{tb}(\widetilde{\boldsymbol\Theta})^{\top}\widetilde{\mathbf v}$, minimizing $\sum_{t=1}^T\sum_{b=1}^B\{(\widehat f_{tb}-\overline{\widehat f}_t)-\boldsymbol\gamma^{\top}(\widehat{\mathbf h}_{tb}-\overline{\widehat{\mathbf h}}_t)\}^2$ gives 
$$
\widehat{\boldsymbol\gamma}:=\widehat{\mathbf H}^{-1}\widehat{\mathbf c},
$$
where
$$
\widehat{\mathbf H}:=\frac{1}{T(B-1)}\sum_{t=1}^T\sum_{b=1}^B(\widehat{\mathbf h}_{tb}-\overline{\widehat{\mathbf h}}_t)(\widehat{\mathbf h}_{tb}-\overline{\widehat{\mathbf h}}_t)^{\top}
$$
and
$$
\widehat{\mathbf c}:=\frac{1}{T(B-1)}\sum_{t=1}^T\sum_{b=1}^B(\widehat{\mathbf h}_{tb}-\overline{\widehat{\mathbf h}}_t)(\widehat f_{tb}-\overline{\widehat f}_t).
$$
Substituting $\widehat{\boldsymbol{\gamma}}$ for $\boldsymbol{\gamma}$ yields the validation-based TWFE estimator $\widehat{\boldsymbol{\Theta}}(\widehat{\boldsymbol{\gamma}})$.

To state the asymptotic results, we adapt Assumptions~\ref{Ass1} and \ref{Ass2} to $\mathbf w_{it}:=(d_{it},\mathbf a_{it}^{\top},\mathbf x_{it}^{\top},u_{it})^{\top}$ and $\boldsymbol\varphi_{tb}:=(\mathbf f_{tb}(\boldsymbol\Theta_0)^{\top},\mathbf h_{1,tb}(\boldsymbol\Theta_0)^{\top},\ldots,\mathbf h_{M,tb}(\boldsymbol\Theta_0)^{\top})^{\top}$. With $\mathbf A_{\boldsymbol\gamma}:=(\mathbf I_r,-\boldsymbol\gamma^{\top}\otimes\mathbf I_r)$, we have $\boldsymbol\Psi(\boldsymbol\gamma):=\mathbf A_{\boldsymbol\gamma}\boldsymbol\Phi\mathbf A_{\boldsymbol\gamma}^{\top}$, the limit of $T^{-1}\sum_{t=1}^T\mathrm{Var}^*\{\mathbf{f}_{t1}(\boldsymbol{\Theta}_0)-\mathbf{H}_{t1}(\boldsymbol{\Theta}_0)\boldsymbol{\gamma}\}$. Similarly, the probability limits of $\widehat{\mathbf H}$ and $\widehat{\mathbf c}$ can be defined as
$$
\begin{pmatrix}\sigma_{ff}&\mathbf c^{\top}\\ \mathbf c&\mathbf H\end{pmatrix}:=(\mathbf I_{M+1}\otimes\mathbf v^{\top})\boldsymbol\Phi(\mathbf I_{M+1}\otimes\mathbf v).
$$

The adjusted HAC estimator $\widehat{\mathbf W}_+$ in Section~\ref{Sec3.2} applies directly with $\mathbf r_{tb}(\boldsymbol\Theta,\boldsymbol\gamma):=\sqrt N\{\mathbf f_{tb}(\boldsymbol\Theta)-\mathbf H_{tb}(\boldsymbol\Theta)\boldsymbol\gamma\}$ and
$$
\mathbf b_t(\boldsymbol\Theta,\boldsymbol\gamma):=\frac{1}{\sqrt N}\sum_{i=1}^N\begin{pmatrix}\sum_{k=1}^M\gamma_k\widetilde a_{kit}(\widetilde y_{it}-\beta\widetilde a_{kit}-\widetilde{\mathbf x}_{it}^{\top}\boldsymbol\theta)\\ \widetilde{\mathbf x}_{it}\left(\widetilde y_{it}-\widetilde{\mathbf x}_{it}^{\top}\boldsymbol\theta-\beta\sum_{k=1}^M\gamma_k\widetilde a_{kit}\right)\end{pmatrix}.
$$

\medskip

\begin{proposition}\label{P4.1}
Let Assumption~\ref{Ass1} hold with the above definitions, and suppose that $\mathbf H$ is nonsingular and $\lambda_{NB}\to\lambda\in[0,1]$.
\begin{enumerate}[label=\textup{(\roman*)},leftmargin=*]
\item For every fixed $\boldsymbol\gamma\in\mathbb R^M$, 
$$
\{(NT)^{-1}+(TB)^{-1}\}^{-1/2}\{\widehat{\boldsymbol\Theta}(\boldsymbol\gamma)-\boldsymbol\Theta_0\}\to_D\mathcal N(\mathbf 0,\boldsymbol\Sigma_{\boldsymbol\gamma}).
$$
		
Moreover, $\boldsymbol\gamma_*:=\mathbf H^{-1}\mathbf c$ uniquely minimizes the projected validation variance
$$
\mathbf{v}^{\top}\boldsymbol{\Psi}(\boldsymbol{\gamma})\mathbf{v} =\sigma_{ff}-\mathbf{c}^{\top}\mathbf{H}^{-1}\mathbf{c}+(\boldsymbol{\gamma}-\boldsymbol{\gamma}_*)^{\top}\mathbf{H}(\boldsymbol{\gamma}-\boldsymbol{\gamma}_*).
$$
		
\item $\widehat{\boldsymbol\gamma}\to_P\boldsymbol\gamma_*$ and 
$$
\{(NT)^{-1}+(TB)^{-1}\}^{-1/2}\{\widehat{\boldsymbol\Theta}(\widehat{\boldsymbol\gamma})-\boldsymbol\Theta_0\}\to_D\mathcal N(\mathbf 0,\boldsymbol\Sigma_{\boldsymbol\gamma_*}),
$$
where $\boldsymbol\Sigma_{\boldsymbol\gamma}:=\mathbf S^{-1}\{\lambda\boldsymbol\Omega+(1-\lambda)\boldsymbol\Psi(\boldsymbol\gamma)\}\mathbf S^{-1}$.
		
\item If Assumption~\ref{Ass2} also holds, then $\lambda_{NB}\widehat{\mathbf W}_+\to_P\lambda\boldsymbol\Omega+(1-\lambda)\boldsymbol\Psi(\boldsymbol\gamma_*)$.
\end{enumerate}
\end{proposition}

\medskip

Proposition \ref{P4.1} implies that the minimum validation variance component of $\widehat\beta$ is $(1-\lambda)(\sigma_{ff}-\mathbf c^{\top}\mathbf H^{-1}\mathbf c)$, which strictly improves upon $\boldsymbol\gamma=\mathbf 0$ whenever $\lambda<1$ and $\mathbf c\ne\mathbf 0$. Here, $\lambda<1$ implies that validation sampling error contributes to the asymptotic variance, while $\mathbf c\ne\mathbf 0$ ensures that at least one proxy is informative for variance reduction.

As in Section~\ref{Sec3.3}, inference on $\widehat{\boldsymbol\gamma}$ is centered at the realized-panel optimum
$$
\boldsymbol\gamma_{NT}^{o}:=\mathbf H_{NT}^{-1}\frac{1}{T}\sum_{t=1}^T\mathrm{Cov}^*(\mathbf h_{t1}^{0},f_{t1}^{0}),
$$
where $\mathbf{H}_{NT}:=\frac{1}{T}\sum_{t=1}^T\mathrm{Var}^*(\mathbf h_{t1}^{0})$ and $\mathbf h_{tb}^{0}:=\mathbf H_{tb}(\boldsymbol\Theta_0)^{\top}\mathbf v_{NT}$. For a selection vector $\mathbf l\in\mathbb R^M$, the limiting variance of $\mathbf l^{\top}\widehat{\boldsymbol\gamma}$ is determined by the direction $\mathbf H^{-1}\mathbf l$. Explicit expressions for the corresponding panel coefficient $\mathbf c_{\Theta,NT}$ and validation variance $\tau_{NTB}^2$, together with their sample counterparts $\widehat{\mathbf c}_\Theta$ and $\widehat\tau_{NTB}^2$, are collected in Appendix~\ref{AP.A1.weight}.

\medskip

\begin{corollary}\label{C4.1}
	Let the conditions of Proposition \ref{P4.1} hold. Moreover, suppose that Assumption~\ref{Ass3} holds for the enlarged $\mathbf w_{it}$ and the $\mathbf l$-specific $\mathbf c_{\Theta,NT}$ and $\tau_{NTB}^2$. Then
	$$ \frac{\mathbf l^{\top}(\widehat{\boldsymbol\gamma}-\boldsymbol\gamma_{NT}^{o})}{\{(NT)^{-1}+(TB)^{-1}\}^{1/2}}\to_D\mathcal N\big(0,\lambda\mathbf c_\Theta^{\top}\boldsymbol\Omega\mathbf c_\Theta+(1-\lambda)\tau_0^2\big). $$
	If, in addition, Assumption~\ref{Ass2} also holds and $B\geq4$, then 
	$$
	\lambda_{NB}\widehat{\mathbf c}_\Theta^{\top}\widehat{\boldsymbol\Omega}_{\mathrm{pan}}\widehat{\mathbf c}_\Theta+(1-\lambda_{NB})\widehat\tau_{NTB}^2\to_P\lambda\mathbf c_\Theta^{\top}\boldsymbol\Omega\mathbf c_\Theta+(1-\lambda)\tau_0^2.
	$$
\end{corollary}

\subsection{Sampling validation dates}\label{Sec4.2}
When validating at every date is costly, one may first select a random subset of dates (see \citealp{zrnic2024active} for related sampling designs with independent observations). Draw independent indicators $I_t\sim\mathrm{Bernoulli}(\pi)$ for $t=1,\ldots,T$, independently of the panel and of the rectangle draws, where $\pi\in(0,1]$ is a fixed, user-chosen validation probability specifying the expected proportion of validated dates. Whenever $I_t=1$, draw $B$ rectangles $R_{tb}=(i_{tb},j_{tb},s_{tb})$ uniformly from $\mathcal{R}_t$ as in Section~\ref{Sec2.2}, reducing the expected number of validated rectangles from $TB$ to $\pi TB$.

Replacing $\widehat{m}_{\mathrm{val}}(\mathbf{v},\mathbf{w})$ in \eqref{eq2.4} with the inverse-probability weighted moment:
$$ \widehat{m}_{\mathrm{val}}^\pi(\mathbf{v},\mathbf{w}):=\frac{c_{NT}}{TB}\sum_{t=1}^T\frac{I_t}{\pi}\sum_{b=1}^B\Delta\mathbf{v}_{tb}\Delta\mathbf{w}_{tb}^{\top} $$
yields $\widehat{\mathbf{q}}^\pi(\gamma)$, $\widehat{\mathbf{S}}^\pi(\gamma)$ and $\widehat{\boldsymbol{\Theta}}^\pi(\gamma):=\widehat{\mathbf{S}}^\pi(\gamma)^{-1}\widehat{\mathbf{q}}^\pi(\gamma)$. For HAC covariance estimation, replacing $\overline{\mathbf{r}}_t(\boldsymbol{\Theta},\gamma)$ with $\overline{\mathbf{r}}_t^\pi(\boldsymbol{\Theta},\gamma):=(I_t/\pi)\overline{\mathbf{r}}_t(\boldsymbol{\Theta},\gamma)$ (set to $\mathbf{0}$ when $I_t=0$) in \eqref{eq3.3} yields $\mathbf{g}_t^\pi(\boldsymbol{\Theta},\gamma)$. We suppress the arguments $(\boldsymbol{\Theta},\gamma)$ below. Since $I_t$ is independent of the rectangle draws,  $\mathrm{E}^*\overline{\mathbf{r}}_t^\pi=\mathrm{E}^*\overline{\mathbf{r}}_t=\mathrm{E}^*\mathbf{r}_{t1}$ and thus the validation error at date $t$ satisfies
$$
\boldsymbol{\varepsilon}_t^\pi:=\overline{\mathbf{r}}_t^\pi-\mathrm{E}^*\mathbf{r}_{t1}=\underbrace{\frac{I_t}{\pi}\left(\overline{\mathbf{r}}_t-\mathrm{E}^*\mathbf{r}_{t1}\right)}_{\text{rectangle sampling error}}+\underbrace{\left(\frac{I_t}{\pi}-1\right)\mathrm{E}^*\mathbf{r}_{t1}}_{\text{date selection error}}.
$$

Conditional on the panel and $I_t$, the first term has mean zero and the second is fixed. Hence, the two terms are uncorrelated conditional on the panel. By Lemma~\ref{L8}(i), the conditional covariance matrix of $\boldsymbol{\varepsilon}_t^\pi$ and its unbiased estimator are given by
\begin{equation}
\mathbf{V}_t^\pi:=\frac{1}{\pi B}\mathrm{Var}^*(\mathbf{r}_{t1})+\frac{1-\pi}{\pi}(\mathrm{E}^*\mathbf{r}_{t1})(\mathrm{E}^*\mathbf{r}_{t1})^{\top}
\quad \text{and} \quad
\widehat{\mathbf{V}}_t^\pi:=\frac{I_t}{\pi}\left\{\widehat{\mathbf{V}}_t+\frac{1-\pi}{\pi}\overline{\mathbf{r}}_t\overline{\mathbf{r}}_t^{\top}\right\},\label{eq4.1}
\end{equation}
where $\widehat{\mathbf{V}}_t$ is defined in Section~\ref{Sec3.2} and $\widehat{\mathbf{V}}_t^\pi:=\mathbf{0}$ when $I_t=0$. For a given panel and fixed $\pi$, the first term is proportional to $1/B$. The variance due to date selection is independent of $B$ and remains nonzero as $B\to\infty$ if $\pi<1$ and $\mathrm{E}^*\mathbf{r}_{t1}\ne\mathbf{0}$.

Let $\widehat{\mathbf{W}}_+^\pi$ be the adjusted HAC estimator from Section~\ref{Sec3.2} constructed with $\mathbf{g}_t^\pi$ and $\widehat{\mathbf{V}}_t^\pi$ at $(\widehat{\boldsymbol{\Theta}}^\pi(\gamma),\gamma)$. Because date selection can alter the convergence rate, we introduce a deterministic normalizing sequence $\lambda_{NT}^\pi\in(0,1]$ such that, at $(\boldsymbol{\Theta}_0,\gamma)$,
\begin{equation}\label{eq4.2}
\frac{\lambda_{NT}^\pi}{T}\sum_{t=1}^T\mathbf{V}_t^\pi\to_P\boldsymbol{\Psi}_\pi(\gamma)
\qquad\text{and}\qquad
\frac{(\lambda_{NT}^\pi)^2}{T}\sum_{t=1}^T\mathrm{E}^*\left\{|\boldsymbol{\varepsilon}_t^\pi|_2^4+|\widehat{\mathbf{V}}_t^\pi|_F^2\right\}=O_P(1),
\end{equation}
for a nonrandom matrix $\boldsymbol{\Psi}_\pi(\gamma)$.

\medskip

\begin{proposition}\label{P4.2}
Let Assumption~\ref{Ass1}\textup{(i)}--\textup{(ii)}, Assumption~\ref{Ass2} and \eqref{eq4.2} hold. If $NT\lambda_{NT}^\pi\to\infty$ and $\lambda_{NT}^\pi\to\lambda_\pi\in[0,1]$, then for any fixed $\gamma\in\mathbb{R}$,
$$
\sqrt{NT\lambda_{NT}^\pi}\{\widehat{\boldsymbol{\Theta}}^\pi(\gamma)-\boldsymbol{\Theta}_0\}
\to_D\mathcal{N}\big(\mathbf{0},\mathbf{S}^{-1}\{\lambda_\pi\boldsymbol{\Omega}+\boldsymbol{\Psi}_\pi(\gamma)\}\mathbf{S}^{-1}\big)
$$
and $\lambda_{NT}^\pi\widehat{\mathbf{W}}_+^\pi \to_P \lambda_\pi\boldsymbol{\Omega}+\boldsymbol{\Psi}_\pi(\gamma)$.

\end{proposition}

\medskip

Because $\lambda_{NT}^\pi$ cancels upon studentization, the standard error formula in Section~\ref{Sec3.2} evaluated with $\widehat{\mathbf{S}}^\pi(\gamma)$ and $\widehat{\mathbf{W}}_+^\pi$ remains valid. When $\pi=1$, the date-selection term in \eqref{eq4.1} vanishes and $\lambda_{NT}^\pi=\lambda_{NB}\to\lambda$ recovers $\boldsymbol{\Psi}_\pi(\gamma)=(1-\lambda)\boldsymbol{\Psi}(\gamma)$. In practice, $\gamma$ can be fixed at a benchmark such as $\gamma=1$ or estimated by minimizing the projected validation variance $\widetilde{\mathbf{v}}^{\pi\top}(T^{-1}\sum_{t=1}^T\widehat{\mathbf{V}}_t^\pi(\widetilde{\boldsymbol{\Theta}}^\pi,\gamma))\widetilde{\mathbf{v}}^\pi$ with $\widetilde{\boldsymbol{\Theta}}^\pi:=\widehat{\boldsymbol{\Theta}}^\pi(0)$ and $\widetilde{\mathbf{v}}^\pi:=\widehat{\mathbf{S}}^\pi(0)^{-1}\mathbf{e}_1$.

\section{Monte Carlo simulations}\label{Sec5} 

In this section, we study the finite-sample performance of the proposed methods via extensive Monte Carlo simulations. 

\subsection{Simulation setup} \label{Sec5.1}

The data-generating process is
\begin{equation}\label{eq:sim-model}
  y_{it} = \alpha_i + \lambda_t + \beta_0 d_{it} + \mathbf{x}_{it}^{\top}\boldsymbol{\theta}_0 + u_{it},
  \qquad i = 1, \ldots, N, \quad t = 1, \ldots, T,
\end{equation}
where $\beta_0 = 1$ and $\boldsymbol{\theta}_0 = (0.5, 0.7, 1.2, 1.5)^{\top}$. Here $d_{it}$ is the true regressor and $\mathbf{x}_{it} = (x_{1,it}, \ldots, x_{4,it})^{\top}$ is the vector of observed covariates generated as
$$
  x_{k,it} = \phi_k\, d_{it} + (1 - \phi_k^2)^{1/2}\, \xi_{k,it}, \qquad k = 1, \ldots, 4,
$$
where $(\phi_1, \ldots, \phi_4) = (0.6, 0.4, 0.2, 0)$. The processes $d_{it}$ and $\xi_{1,it}, \ldots, \xi_{4,it}$ are mutually independent, mean-zero stationary Gaussian panel AR(1) processes with autoregressive coefficient $0.5$ and cross-sectional covariance matrix $\boldsymbol{\Psi}_N = (0.5^{|i-j|})_{1 \le i,j \le N}$ at each date. Thus $d_{it}$ and each component of $\mathbf{x}_{it}$ have unit variance, with $\mathrm{Corr}(x_{k,it}, d_{it}) = \phi_k$. The individual and time fixed effects are given by $\alpha_i = T^{-1}\sum_{t=1}^{T}(x_{1,it} + x_{2,it})$ and $\lambda_t = N^{-1}\sum_{i=1}^{N}(x_{3,it} + x_{4,it})$, so both correlate with the regressors.

Stacking the error terms as $\mathbf{u}_t = (u_{1t}, \ldots, u_{Nt})^{\top}$, we generate
\begin{equation}\label{eq:sim-errors}
  \mathbf{u}_t = \rho\,\mathbf{u}_{t-1} + \boldsymbol{\epsilon}_t,
  \qquad
  \boldsymbol{\epsilon}_t \overset{\mathrm{iid}}{\sim} \mathcal{N}(\mathbf{0}, \boldsymbol{\Omega}_N),
\end{equation}
where $\boldsymbol{\Omega}_N = (\delta^{|i-j|})_{1 \le i,j \le N}$ and $\mathbf{u}_1 \sim \mathcal{N}\bigl(\mathbf{0}, \boldsymbol{\Omega}_N/(1-\rho^2)\bigr)$, independently of $d_{it}$ and $\xi_{1,it}, \ldots, \xi_{4,it}$. We set $\rho=\delta \in \{0.2, 0.5\}$, and refer to $\rho = \delta = 0.2$ and $\rho = \delta = 0.5$ as low and moderate error dependence, respectively. The AI proxy for $d_{it}$ is generated as
\begin{equation}\label{eq:sim-proxy}
  a_{it} = d_{it} + \kappa\,(0.6\,u_{it} + 0.4\,\eta_{it}),
  \qquad
  \kappa \in \{0.25, 0.5\},
\end{equation}
where $\eta_{it}$ has the same distribution as $d_{it}$ and is independent of $(d_{it}, \xi_{1,it}, \ldots, \xi_{4,it}, u_{it})$. Because the measurement error $e_{it} = d_{it} - a_{it}$ is nonclassical, exhibits serial and cross-sectional dependence, and correlates with $u_{it}$, conventional TWFE estimation using $a_{it}$ is inconsistent. We refer to $\kappa = 0.25$ and $\kappa = 0.5$ as the high- and low-accuracy AI proxies, respectively.

We consider all combinations of $N, T \in \{50, 100, 200\}$, $\rho=\delta \in \{0.2, 0.5\}$, $\kappa \in \{0.25, 0.5\}$, and $B \in \{5, 10\}$ with $R = 4000$ replications each. In every replication and at each date $t$, we draw $10$ rectangles independently and uniformly from $\mathcal{R}_t$ (as in Section~\ref{Sec2.2}) and use the first $B$ draws for the design with $B$ rectangles per date, so the validation samples are nested in $B$.

We compare four estimators of $\beta_0$: (i)~the proposed validation-based TWFE estimator $\widehat{\beta}(\widehat{\gamma})$ with the estimated control-variate weight; (ii)~the validation-only estimator $\widehat{\beta}(0)$; (iii)~the conventional TWFE estimator, which uses $a_{it}$ in place of $d_{it}$; and (iv)~the infeasible full-data TWFE estimator, which observes $d_{it}$ for every individual and date. Estimators~(i) and~(ii) are computed as in Section~\ref{Sec2.3} with standard errors from the adjusted HAC covariance estimator of Section~\ref{Sec3.2}. For estimators~(iii) and~(iv), their standard errors use the panel HAC covariance estimator of \cite{gao2024higher}. All HAC covariance estimators employ the Bartlett kernel with bandwidth $\ell = 1.75\, T^{1/3}$. For each estimator of $\beta_0$, we evaluate the empirical coverage of the nominal 95\% confidence interval together with Monte Carlo bias, standard deviation (SD), and RMSE across the $R$ replications:
$$
\mathrm{Bias}(\widehat{\beta}) = \overline{\widehat{\beta}} - \beta_0,
\quad
\mathrm{SD}(\widehat{\beta})= \biggl\{\frac{1}{R}\sum_{r=1}^{R}
\bigl(\widehat{\beta}^{(r)} - \overline{\widehat{\beta}}\bigr)^{2}\biggr\}^{1/2},
\quad
\mathrm{RMSE}(\widehat{\beta}) = \biggl\{\frac{1}{R}\sum_{r=1}^{R}
\bigl(\widehat{\beta}^{(r)} - \beta_0\bigr)^{2}\biggr\}^{1/2},
$$
where $\widehat{\beta}^{(r)}$ denotes the estimate in replication $r$ and $\overline{\widehat{\beta}} = R^{-1}\sum_{r=1}^{R}\widehat{\beta}^{(r)}$. For the control-variate weight, the realized-panel optimal target $\gamma_{NT}^{o}$ of Section~\ref{Sec3.3} varies across replications; denoting its exact value computed from the full panel in replication $r$ by $\gamma_{NT}^{o,(r)}$, we evaluate both the 95\% interval coverage rate and
\begin{equation}\label{eq:sim-rmse-gamma}
  \mathrm{RMSE}(\widehat{\gamma})
  = \biggl\{\frac{1}{R}\sum_{r=1}^{R}
      \bigl(\widehat{\gamma}^{(r)} - \gamma_{NT}^{o,(r)}\bigr)^{2}\biggr\}^{1/2}
\end{equation}
against $\gamma_{NT}^{o,(r)}$, directly matching the centering in Theorem~\ref{Thm4}.

\subsection{Simulation results} \label{Sec5.2}

Tables~\ref{Tab4.rmse.low} and~\ref{Tab4.rmse.moderate} report the bias, SD, and RMSE (all multiplied by 100) of the four estimators of $\beta_0$ under low and moderate error dependence, respectively. For a given validation sample, using the AI proxy as a control variate reduces RMSE by 48--81\% relative to validation alone across all 72 designs. The gain is larger with the more accurate proxy ($\kappa=0.25$) and with fewer rectangles per date ($B=5$). Even with the noisier proxy ($\kappa=0.5$), $\widehat{\beta}(\widehat{\gamma})$ based on five rectangles per date achieves a lower RMSE than $\widehat{\beta}(0)$ based on ten across every panel size and dependence level, cutting validation costs in half while improving precision.

By contrast, substituting the AI proxy directly for $d_{it}$ in the TWFE regression induces severe bias that persists as the sample size grows, reflecting the correlation between the proxy error in \eqref{eq:sim-proxy} and $u_{it}$. Even at $N=T=200$, the Monte Carlo bias of the direct estimator ranges from $0.211$ to $0.335$. Both validation-based estimators are nearly unbiased, consistent with Lemma~\ref{L2.1} and Theorems~\ref{Thm1}--\ref{Thm2}. In every design, variance reduction accounts for more than 90\% of the decline in mean squared error relative to validation alone. By Theorems~\ref{Thm1} and~\ref{Thm2}, the full-panel and validation components of variance are of orders $(NT)^{-1}$ and $(TB)^{-1}$, respectively. Because the control variate reduces only the validation component, the relative RMSE gain is largest when that component dominates. Consistent with these rates, increasing $N$ from $50$ to $200$ reduces the SD of the infeasible estimator by roughly 50\% but changes that of $\widehat{\beta}(0)$ by less than 9\%, whereas increasing $T$ from $50$ to $200$ reduces both SDs by roughly 50\%.

{\small

\begin{table}[!htbp]
\centering
\caption{Bias ($\times 100$), standard deviation ($\times 100$) and RMSE ($\times 100$) of the estimators of $\beta_0$: low dependence ($\rho=\delta=0.2$)}\label{Tab4.rmse.low}
\scriptsize
\setlength{\tabcolsep}{2pt}
\begin{tabular}{ccc ccc ccc ccc ccc ccc ccc}
\toprule
\multicolumn{3}{c}{Design} & \multicolumn{6}{c}{No proxy} & \multicolumn{6}{c}{$\kappa=0.25$} & \multicolumn{6}{c}{$\kappa=0.5$} \\
\cmidrule(lr){1-3}\cmidrule(lr){4-9}\cmidrule(lr){10-15}\cmidrule(lr){16-21}
 & & & \multicolumn{3}{c}{$\widehat{\beta}(0)$} & \multicolumn{3}{c}{Infeasible} & \multicolumn{3}{c}{$\widehat{\beta}(\widehat{\gamma})$} & \multicolumn{3}{c}{Conventional} & \multicolumn{3}{c}{$\widehat{\beta}(\widehat{\gamma})$} & \multicolumn{3}{c}{Conventional} \\
\cmidrule(lr){4-6}\cmidrule(lr){7-9}\cmidrule(lr){10-12}\cmidrule(lr){13-15}\cmidrule(lr){16-18}\cmidrule(lr){19-21}
$N$ & $T$ & $B$ & Bias & SD & RMSE & Bias & SD & RMSE & Bias & SD & RMSE & Bias & SD & RMSE & Bias & SD & RMSE & Bias & SD & RMSE \\
\midrule
50 & 50 & 5 & 4.13 & 17.45 & 17.93 & \multirow{2}{*}{0.07} & \multirow{2}{*}{3.48} & \multirow{2}{*}{3.48} & 0.29 & 4.59 & 4.60 & \multirow{2}{*}{22.23} & \multirow{2}{*}{2.92} & \multirow{2}{*}{22.42} & 0.65 & 6.30 & 6.33 & \multirow{2}{*}{27.69} & \multirow{2}{*}{2.34} & \multirow{2}{*}{27.79} \\
50 & 50 & 10 & 2.38 & 11.70 & 11.94 &  &  &  & 0.20 & 4.08 & 4.08 &  &  &  & 0.41 & 5.06 & 5.08 &  &  &  \\
\addlinespace
50 & 100 & 5 & 1.73 & 11.37 & 11.50 & \multirow{2}{*}{$-0.03$} & \multirow{2}{*}{2.44} & \multirow{2}{*}{2.44} & 0.04 & 3.14 & 3.14 & \multirow{2}{*}{21.80} & \multirow{2}{*}{2.03} & \multirow{2}{*}{21.89} & 0.19 & 4.26 & 4.26 & \multirow{2}{*}{27.19} & \multirow{2}{*}{1.63} & \multirow{2}{*}{27.24} \\
50 & 100 & 10 & 0.80 & 7.94 & 7.98 &  &  &  & $-0.01$ & 2.83 & 2.83 &  &  &  & 0.05 & 3.48 & 3.48 &  &  &  \\
\addlinespace
50 & 200 & 5 & 0.95 & 7.80 & 7.86 & \multirow{2}{*}{0.00} & \multirow{2}{*}{1.73} & \multirow{2}{*}{1.73} & 0.04 & 2.25 & 2.25 & \multirow{2}{*}{21.63} & \multirow{2}{*}{1.47} & \multirow{2}{*}{21.68} & 0.12 & 3.03 & 3.04 & \multirow{2}{*}{26.95} & \multirow{2}{*}{1.18} & \multirow{2}{*}{26.98} \\
50 & 200 & 10 & 0.58 & 5.72 & 5.75 &  &  &  & 0.02 & 2.02 & 2.02 &  &  &  & 0.07 & 2.49 & 2.49 &  &  &  \\
\addlinespace
100 & 50 & 5 & 4.31 & 17.61 & 18.13 & \multirow{2}{*}{0.04} & \multirow{2}{*}{2.42} & \multirow{2}{*}{2.42} & 0.20 & 3.80 & 3.80 & \multirow{2}{*}{21.85} & \multirow{2}{*}{2.02} & \multirow{2}{*}{21.95} & 0.52 & 5.72 & 5.75 & \multirow{2}{*}{27.22} & \multirow{2}{*}{1.62} & \multirow{2}{*}{27.27} \\
100 & 50 & 10 & 2.11 & 11.65 & 11.84 &  &  &  & 0.11 & 3.14 & 3.14 &  &  &  & 0.26 & 4.30 & 4.31 &  &  &  \\
\addlinespace
100 & 100 & 5 & 2.04 & 11.42 & 11.60 & \multirow{2}{*}{0.06} & \multirow{2}{*}{1.71} & \multirow{2}{*}{1.71} & 0.18 & 2.61 & 2.62 & \multirow{2}{*}{21.53} & \multirow{2}{*}{1.45} & \multirow{2}{*}{21.58} & 0.39 & 3.90 & 3.92 & \multirow{2}{*}{26.80} & \multirow{2}{*}{1.17} & \multirow{2}{*}{26.82} \\
100 & 100 & 10 & 1.00 & 7.99 & 8.05 &  &  &  & 0.11 & 2.19 & 2.20 &  &  &  & 0.21 & 3.00 & 3.01 &  &  &  \\
\addlinespace
100 & 200 & 5 & 0.86 & 7.62 & 7.67 & \multirow{2}{*}{0.01} & \multirow{2}{*}{1.21} & \multirow{2}{*}{1.21} & 0.05 & 1.86 & 1.86 & \multirow{2}{*}{21.30} & \multirow{2}{*}{1.02} & \multirow{2}{*}{21.32} & 0.12 & 2.76 & 2.77 & \multirow{2}{*}{26.52} & \multirow{2}{*}{0.82} & \multirow{2}{*}{26.54} \\
100 & 200 & 10 & 0.47 & 5.43 & 5.45 &  &  &  & 0.04 & 1.58 & 1.58 &  &  &  & 0.08 & 2.14 & 2.14 &  &  &  \\
\addlinespace
200 & 50 & 5 & 4.13 & 17.31 & 17.79 & \multirow{2}{*}{0.02} & \multirow{2}{*}{1.76} & \multirow{2}{*}{1.76} & 0.28 & 3.33 & 3.34 & \multirow{2}{*}{21.64} & \multirow{2}{*}{1.48} & \multirow{2}{*}{21.69} & 0.65 & 5.36 & 5.40 & \multirow{2}{*}{26.96} & \multirow{2}{*}{1.20} & \multirow{2}{*}{26.99} \\
200 & 50 & 10 & 2.15 & 11.33 & 11.54 &  &  &  & 0.14 & 2.72 & 2.73 &  &  &  & 0.34 & 4.03 & 4.05 &  &  &  \\
\addlinespace
200 & 100 & 5 & 2.06 & 11.41 & 11.59 & \multirow{2}{*}{$-0.04$} & \multirow{2}{*}{1.20} & \multirow{2}{*}{1.20} & 0.03 & 2.37 & 2.37 & \multirow{2}{*}{21.27} & \multirow{2}{*}{1.01} & \multirow{2}{*}{21.30} & 0.17 & 3.77 & 3.78 & \multirow{2}{*}{26.51} & \multirow{2}{*}{0.82} & \multirow{2}{*}{26.52} \\
200 & 100 & 10 & 1.03 & 7.80 & 7.87 &  &  &  & 0.03 & 1.83 & 1.83 &  &  &  & 0.11 & 2.69 & 2.70 &  &  &  \\
\addlinespace
200 & 200 & 5 & 0.96 & 7.54 & 7.60 & \multirow{2}{*}{$-0.01$} & \multirow{2}{*}{0.84} & \multirow{2}{*}{0.84} & 0.08 & 1.64 & 1.64 & \multirow{2}{*}{21.11} & \multirow{2}{*}{0.71} & \multirow{2}{*}{21.12} & 0.19 & 2.60 & 2.61 & \multirow{2}{*}{26.29} & \multirow{2}{*}{0.58} & \multirow{2}{*}{26.29} \\
200 & 200 & 10 & 0.47 & 5.24 & 5.27 &  &  &  & 0.04 & 1.29 & 1.29 &  &  &  & 0.11 & 1.91 & 1.91 &  &  &  \\
\bottomrule
\end{tabular}
\end{table}

\begin{table}[!htbp]
\centering
\caption{Bias ($\times 100$), standard deviation ($\times 100$) and RMSE ($\times 100$) of the estimators of $\beta_0$: moderate dependence ($\rho=\delta=0.5$)}\label{Tab4.rmse.moderate}
\scriptsize
\setlength{\tabcolsep}{2pt}
\begin{tabular}{ccc ccc ccc ccc ccc ccc ccc}
\toprule
\multicolumn{3}{c}{Design} & \multicolumn{6}{c}{No proxy} & \multicolumn{6}{c}{$\kappa=0.25$} & \multicolumn{6}{c}{$\kappa=0.5$} \\
\cmidrule(lr){1-3}\cmidrule(lr){4-9}\cmidrule(lr){10-15}\cmidrule(lr){16-21}
 & & & \multicolumn{3}{c}{$\widehat{\beta}(0)$} & \multicolumn{3}{c}{Infeasible} & \multicolumn{3}{c}{$\widehat{\beta}(\widehat{\gamma})$} & \multicolumn{3}{c}{Conventional} & \multicolumn{3}{c}{$\widehat{\beta}(\widehat{\gamma})$} & \multicolumn{3}{c}{Conventional} \\
\cmidrule(lr){4-6}\cmidrule(lr){7-9}\cmidrule(lr){10-12}\cmidrule(lr){13-15}\cmidrule(lr){16-18}\cmidrule(lr){19-21}
$N$ & $T$ & $B$ & Bias & SD & RMSE & Bias & SD & RMSE & Bias & SD & RMSE & Bias & SD & RMSE & Bias & SD & RMSE & Bias & SD & RMSE \\
\midrule
50 & 50 & 5 & 3.80 & 19.34 & 19.71 & \multirow{2}{*}{$-0.10$} & \multirow{2}{*}{5.11} & \multirow{2}{*}{5.11} & 0.10 & 6.18 & 6.18 & \multirow{2}{*}{26.70} & \multirow{2}{*}{4.14} & \multirow{2}{*}{27.02} & 0.42 & 7.98 & 7.99 & \multirow{2}{*}{33.39} & \multirow{2}{*}{3.06} & \multirow{2}{*}{33.53} \\
50 & 50 & 10 & 1.66 & 13.07 & 13.18 &  &  &  & 0.04 & 5.64 & 5.64 &  &  &  & 0.23 & 6.61 & 6.62 &  &  &  \\
\addlinespace
50 & 100 & 5 & 2.10 & 12.70 & 12.87 & \multirow{2}{*}{0.05} & \multirow{2}{*}{3.60} & \multirow{2}{*}{3.60} & 0.18 & 4.35 & 4.35 & \multirow{2}{*}{26.85} & \multirow{2}{*}{2.86} & \multirow{2}{*}{27.00} & 0.38 & 5.58 & 5.60 & \multirow{2}{*}{33.50} & \multirow{2}{*}{2.11} & \multirow{2}{*}{33.57} \\
50 & 100 & 10 & 1.04 & 9.14 & 9.20 &  &  &  & 0.11 & 4.00 & 4.01 &  &  &  & 0.21 & 4.71 & 4.71 &  &  &  \\
\addlinespace
50 & 200 & 5 & 0.91 & 8.67 & 8.72 & \multirow{2}{*}{$-0.01$} & \multirow{2}{*}{2.55} & \multirow{2}{*}{2.55} & 0.06 & 3.06 & 3.06 & \multirow{2}{*}{26.79} & \multirow{2}{*}{2.06} & \multirow{2}{*}{26.87} & 0.13 & 3.87 & 3.87 & \multirow{2}{*}{33.47} & \multirow{2}{*}{1.53} & \multirow{2}{*}{33.50} \\
50 & 200 & 10 & 0.43 & 6.27 & 6.29 &  &  &  & 0.02 & 2.82 & 2.82 &  &  &  & 0.06 & 3.27 & 3.27 &  &  &  \\
\addlinespace
100 & 50 & 5 & 4.73 & 18.41 & 19.01 & \multirow{2}{*}{0.09} & \multirow{2}{*}{3.66} & \multirow{2}{*}{3.66} & 0.32 & 5.02 & 5.03 & \multirow{2}{*}{26.85} & \multirow{2}{*}{2.93} & \multirow{2}{*}{27.01} & 0.72 & 7.04 & 7.07 & \multirow{2}{*}{33.48} & \multirow{2}{*}{2.17} & \multirow{2}{*}{33.55} \\
100 & 50 & 10 & 2.36 & 12.56 & 12.78 &  &  &  & 0.16 & 4.43 & 4.43 &  &  &  & 0.32 & 5.59 & 5.60 &  &  &  \\
\addlinespace
100 & 100 & 5 & 2.22 & 12.42 & 12.62 & \multirow{2}{*}{$-0.06$} & \multirow{2}{*}{2.54} & \multirow{2}{*}{2.54} & 0.08 & 3.54 & 3.54 & \multirow{2}{*}{26.75} & \multirow{2}{*}{2.08} & \multirow{2}{*}{26.84} & 0.29 & 4.95 & 4.96 & \multirow{2}{*}{33.46} & \multirow{2}{*}{1.56} & \multirow{2}{*}{33.49} \\
100 & 100 & 10 & 1.13 & 8.68 & 8.76 &  &  &  & 0.00 & 3.08 & 3.08 &  &  &  & 0.11 & 3.91 & 3.91 &  &  &  \\
\addlinespace
100 & 200 & 5 & 0.96 & 8.61 & 8.66 & \multirow{2}{*}{$-0.03$} & \multirow{2}{*}{1.82} & \multirow{2}{*}{1.82} & $-0.05$ & 2.50 & 2.50 & \multirow{2}{*}{26.77} & \multirow{2}{*}{1.46} & \multirow{2}{*}{26.81} & $-0.01$ & 3.46 & 3.46 & \multirow{2}{*}{33.45} & \multirow{2}{*}{1.07} & \multirow{2}{*}{33.47} \\
100 & 200 & 10 & 0.51 & 6.10 & 6.12 &  &  &  & $-0.04$ & 2.17 & 2.17 &  &  &  & $-0.02$ & 2.74 & 2.74 &  &  &  \\
\addlinespace
200 & 50 & 5 & 4.21 & 18.28 & 18.76 & \multirow{2}{*}{0.04} & \multirow{2}{*}{2.60} & \multirow{2}{*}{2.60} & 0.36 & 4.34 & 4.35 & \multirow{2}{*}{26.83} & \multirow{2}{*}{2.10} & \multirow{2}{*}{26.91} & 0.78 & 6.63 & 6.67 & \multirow{2}{*}{33.48} & \multirow{2}{*}{1.54} & \multirow{2}{*}{33.52} \\
200 & 50 & 10 & 1.74 & 12.28 & 12.41 &  &  &  & 0.21 & 3.57 & 3.58 &  &  &  & 0.40 & 4.98 & 4.99 &  &  &  \\
\addlinespace
200 & 100 & 5 & 2.37 & 12.18 & 12.41 & \multirow{2}{*}{0.01} & \multirow{2}{*}{1.80} & \multirow{2}{*}{1.80} & 0.16 & 3.04 & 3.04 & \multirow{2}{*}{26.78} & \multirow{2}{*}{1.46} & \multirow{2}{*}{26.82} & 0.39 & 4.59 & 4.60 & \multirow{2}{*}{33.45} & \multirow{2}{*}{1.09} & \multirow{2}{*}{33.47} \\
200 & 100 & 10 & 1.38 & 8.42 & 8.53 &  &  &  & 0.10 & 2.48 & 2.48 &  &  &  & 0.24 & 3.44 & 3.45 &  &  &  \\
\addlinespace
200 & 200 & 5 & 0.92 & 8.33 & 8.38 & \multirow{2}{*}{0.01} & \multirow{2}{*}{1.32} & \multirow{2}{*}{1.32} & 0.04 & 2.16 & 2.16 & \multirow{2}{*}{26.79} & \multirow{2}{*}{1.07} & \multirow{2}{*}{26.81} & 0.11 & 3.22 & 3.23 & \multirow{2}{*}{33.46} & \multirow{2}{*}{0.79} & \multirow{2}{*}{33.47} \\
200 & 200 & 10 & 0.39 & 5.84 & 5.86 &  &  &  & 0.04 & 1.78 & 1.78 &  &  &  & 0.07 & 2.44 & 2.44 &  &  &  \\
\bottomrule
\end{tabular}
\end{table}

}

{\small

\begin{table}[!htbp]
\centering
\caption{Coverage (\%) of the 95\% confidence intervals for $\beta_0$}\label{Tab4.cover}
\scriptsize
\setlength{\tabcolsep}{3pt}
\begin{tabular}{ccc cc cc cc @{\hspace{8pt}} cc cc cc}
\toprule
\multicolumn{3}{c}{Design} & \multicolumn{6}{c}{\begin{tabular}[b]{@{}c@{}}Low dependence\\($\rho=\delta=0.2$)\end{tabular}} & \multicolumn{6}{c}{\begin{tabular}[b]{@{}c@{}}Moderate dependence\\($\rho=\delta=0.5$)\end{tabular}} \\
\cmidrule(lr){1-3}\cmidrule(lr){4-9}\cmidrule(lr){10-15}
 & & & \multicolumn{2}{c}{No proxy} & \multicolumn{2}{c}{$\kappa=0.25$} & \multicolumn{2}{c}{$\kappa=0.5$} & \multicolumn{2}{c}{No proxy} & \multicolumn{2}{c}{$\kappa=0.25$} & \multicolumn{2}{c}{$\kappa=0.5$} \\
\cmidrule(lr){4-5}\cmidrule(lr){6-7}\cmidrule(lr){8-9}\cmidrule(lr){10-11}\cmidrule(lr){12-13}\cmidrule(lr){14-15}
$N$ & $T$ & $B$ & $\widehat{\beta}(0)$ & Infeasible & $\widehat{\beta}(\widehat{\gamma})$ & Conventional & $\widehat{\beta}(\widehat{\gamma})$ & Conventional & $\widehat{\beta}(0)$ & Infeasible & $\widehat{\beta}(\widehat{\gamma})$ & Conventional & $\widehat{\beta}(\widehat{\gamma})$ & Conventional \\
\midrule
50 & 50 & 5 & 98.7 & \multirow{2}{*}{89.0} & 93.4 & \multirow{2}{*}{0.0} & 96.4 & \multirow{2}{*}{0.0} & 98.5 & \multirow{2}{*}{87.8} & 91.4 & \multirow{2}{*}{0.0} & 95.5 & \multirow{2}{*}{0.0} \\
50 & 50 & 10 & 98.3 &  & 90.5 &  & 94.7 &  & 98.1 &  & 88.7 &  & 92.8 &  \\
\addlinespace
50 & 100 & 5 & 98.7 & \multirow{2}{*}{91.0} & 94.0 & \multirow{2}{*}{0.0} & 96.5 & \multirow{2}{*}{0.0} & 98.1 & \multirow{2}{*}{90.7} & 91.6 & \multirow{2}{*}{0.0} & 95.1 & \multirow{2}{*}{0.0} \\
50 & 100 & 10 & 98.2 &  & 91.4 &  & 95.5 &  & 97.6 &  & 89.4 &  & 92.8 &  \\
\addlinespace
50 & 200 & 5 & 98.3 & \multirow{2}{*}{93.0} & 93.3 & \multirow{2}{*}{0.0} & 96.1 & \multirow{2}{*}{0.0} & 98.2 & \multirow{2}{*}{92.6} & 92.5 & \multirow{2}{*}{0.0} & 96.0 & \multirow{2}{*}{0.0} \\
50 & 200 & 10 & 97.6 &  & 92.0 &  & 94.8 &  & 97.7 &  & 91.6 &  & 93.2 &  \\
\addlinespace
100 & 50 & 5 & 98.7 & \multirow{2}{*}{89.1} & 95.5 & \multirow{2}{*}{0.0} & 97.5 & \multirow{2}{*}{0.0} & 98.4 & \multirow{2}{*}{87.5} & 93.2 & \multirow{2}{*}{0.0} & 96.6 & \multirow{2}{*}{0.0} \\
100 & 50 & 10 & 98.6 &  & 93.8 &  & 96.8 &  & 98.2 &  & 90.5 &  & 95.2 &  \\
\addlinespace
100 & 100 & 5 & 98.4 & \multirow{2}{*}{90.6} & 95.4 & \multirow{2}{*}{0.0} & 97.2 & \multirow{2}{*}{0.0} & 98.3 & \multirow{2}{*}{91.0} & 93.2 & \multirow{2}{*}{0.0} & 96.1 & \multirow{2}{*}{0.0} \\
100 & 100 & 10 & 98.3 &  & 93.6 &  & 96.6 &  & 97.9 &  & 91.0 &  & 94.7 &  \\
\addlinespace
100 & 200 & 5 & 98.1 & \multirow{2}{*}{92.6} & 95.4 & \multirow{2}{*}{0.0} & 97.1 & \multirow{2}{*}{0.0} & 98.1 & \multirow{2}{*}{92.6} & 94.2 & \multirow{2}{*}{0.0} & 96.6 & \multirow{2}{*}{0.0} \\
100 & 200 & 10 & 97.6 &  & 93.4 &  & 95.6 &  & 97.2 &  & 91.7 &  & 95.2 &  \\
\addlinespace
200 & 50 & 5 & 98.6 & \multirow{2}{*}{88.2} & 96.6 & \multirow{2}{*}{0.0} & 97.9 & \multirow{2}{*}{0.0} & 98.7 & \multirow{2}{*}{87.5} & 95.4 & \multirow{2}{*}{0.0} & 97.3 & \multirow{2}{*}{0.0} \\
200 & 50 & 10 & 98.5 &  & 94.9 &  & 97.1 &  & 98.2 &  & 93.7 &  & 96.6 &  \\
\addlinespace
200 & 100 & 5 & 98.5 & \multirow{2}{*}{91.1} & 96.7 & \multirow{2}{*}{0.0} & 97.5 & \multirow{2}{*}{0.0} & 98.8 & \multirow{2}{*}{90.7} & 94.8 & \multirow{2}{*}{0.0} & 96.9 & \multirow{2}{*}{0.0} \\
200 & 100 & 10 & 98.2 &  & 96.2 &  & 98.0 &  & 98.2 &  & 93.5 &  & 96.0 &  \\
\addlinespace
200 & 200 & 5 & 98.4 & \multirow{2}{*}{93.4} & 96.4 & \multirow{2}{*}{0.0} & 97.6 & \multirow{2}{*}{0.0} & 98.2 & \multirow{2}{*}{92.3} & 95.5 & \multirow{2}{*}{0.0} & 97.1 & \multirow{2}{*}{0.0} \\
200 & 200 & 10 & 98.2 &  & 95.6 &  & 97.2 &  & 98.0 &  & 93.4 &  & 96.1 &  \\
\bottomrule
\end{tabular}
\end{table}

\begin{table}[!htbp]
\centering
\caption{RMSE ($\times 100$) of $\widehat{\gamma}$ and coverage ($\%$) of 95\% confidence intervals for $\gamma_{NT}^{o}$}\label{Tab4.weight}
\scriptsize
\setlength{\tabcolsep}{3pt}
\begin{tabular}{@{}ccc cc cc @{\hspace{8pt}} cc cc@{}}
\toprule
\multicolumn{3}{c}{Design} & \multicolumn{4}{c}{\begin{tabular}[b]{@{}c@{}}Low dependence\\($\rho=\delta=0.2$)\end{tabular}} & \multicolumn{4}{c}{\begin{tabular}[b]{@{}c@{}}Moderate dependence\\($\rho=\delta=0.5$)\end{tabular}} \\
\cmidrule(lr){1-3}\cmidrule(lr){4-7}\cmidrule(lr){8-11}
 & & & \multicolumn{2}{c}{$\kappa=0.25$} & \multicolumn{2}{c}{$\kappa=0.5$} & \multicolumn{2}{c}{$\kappa=0.25$} & \multicolumn{2}{c}{$\kappa=0.5$} \\
\cmidrule(lr){4-5}\cmidrule(lr){6-7}\cmidrule(lr){8-9}\cmidrule(lr){10-11}
$N$ & $T$ & $B$ & RMSE & Coverage & RMSE & Coverage & RMSE & Coverage & RMSE & Coverage \\
\midrule
50 & 50 & 5 & 2.02 & 94.5 & 3.49 & 96.1 & 2.26 & 94.4 & 3.99 & 96.5 \\
50 & 50 & 10 & 1.39 & 94.9 & 2.34 & 95.6 & 1.58 & 94.5 & 2.73 & 96.3 \\
\addlinespace
50 & 100 & 5 & 1.43 & 93.8 & 2.38 & 95.8 & 1.54 & 95.2 & 2.65 & 96.3 \\
50 & 100 & 10 & 0.99 & 94.7 & 1.63 & 95.7 & 1.10 & 95.1 & 1.90 & 95.6 \\
\addlinespace
50 & 200 & 5 & 1.03 & 94.3 & 1.71 & 94.7 & 1.12 & 95.4 & 1.91 & 96.0 \\
50 & 200 & 10 & 0.70 & 94.7 & 1.14 & 95.2 & 0.79 & 94.8 & 1.33 & 95.3 \\
\addlinespace
100 & 50 & 5 & 1.94 & 94.9 & 3.34 & 96.5 & 2.19 & 95.3 & 3.88 & 96.4 \\
100 & 50 & 10 & 1.35 & 94.7 & 2.25 & 96.2 & 1.53 & 94.7 & 2.67 & 95.9 \\
\addlinespace
100 & 100 & 5 & 1.40 & 94.1 & 2.37 & 95.2 & 1.51 & 95.3 & 2.62 & 96.3 \\
100 & 100 & 10 & 0.98 & 94.3 & 1.61 & 95.2 & 1.06 & 94.9 & 1.82 & 96.4 \\
\addlinespace
100 & 200 & 5 & 0.99 & 95.1 & 1.65 & 95.4 & 1.08 & 95.2 & 1.89 & 95.5 \\
100 & 200 & 10 & 0.68 & 94.5 & 1.12 & 95.1 & 0.77 & 94.9 & 1.30 & 95.1 \\
\addlinespace
200 & 50 & 5 & 2.03 & 94.1 & 3.48 & 95.8 & 2.18 & 95.3 & 3.86 & 96.3 \\
200 & 50 & 10 & 1.37 & 94.6 & 2.29 & 95.9 & 1.50 & 95.1 & 2.64 & 96.2 \\
\addlinespace
200 & 100 & 5 & 1.40 & 95.3 & 2.38 & 95.7 & 1.53 & 95.0 & 2.66 & 95.6 \\
200 & 100 & 10 & 0.94 & 95.0 & 1.57 & 95.3 & 1.04 & 95.4 & 1.81 & 95.8 \\
\addlinespace
200 & 200 & 5 & 0.98 & 94.9 & 1.65 & 95.4 & 1.06 & 95.3 & 1.84 & 95.4 \\
200 & 200 & 10 & 0.67 & 95.4 & 1.12 & 95.1 & 0.73 & 95.3 & 1.28 & 95.2 \\
\bottomrule
\end{tabular}
\end{table}

}

Table~\ref{Tab4.cover} reports the empirical coverage of the nominal 95\% confidence intervals for $\beta_0$. Even when $d_{it}$ is fully observed, kernel HAC intervals for the infeasible TWFE estimator tend to undercover in short panels \citep[see also][]{gao2024higher}, with coverage improving toward 95\% as $T$ grows. By contrast, validation-only intervals based on $\widehat{\beta}(0)$ slightly overcover throughout, because when validation noise dominates, truncating negative eigenvalues via $\Pi_+$ in $\widehat{\mathbf{W}}_+$ introduces a mild upward finite-sample bias in the estimated standard errors. Empirical coverage of the conventional TWFE estimator is 0.0\% in every design due to its severe bias. Consistent with Theorem~\ref{Thm3}, the adjusted HAC intervals for $\widehat{\beta}(\widehat{\gamma})$ perform well. Because $\widehat{\beta}(\widehat{\gamma})$ combines both panel and validation variance, its coverage lies between the validation-only and full-panel regimes, remaining close to the nominal 95\% level.

Table~\ref{Tab4.weight} evaluates $\widehat{\gamma}$ against the realized-panel optimum $\gamma_{NT}^{o}$. Its RMSE is smaller for the more accurate proxy and varies little with $N$. Increasing $T$ from $50$ to $200$ reduces the RMSE by roughly 50\%, and doubling $B$ reduces it by 28--34\% (close to $1-2^{-1/2}\approx 29.3\%$), matching the $(TB)^{-1/2}$ rate in Theorem~\ref{Thm4}(i) when $B/N$ is small. Coverage of the nominal 95\% intervals for $\gamma_{NT}^{o}$ ranges from 93.8\% to 96.5\%, confirming the variance estimator in \eqref{eq3.7} and Theorem~\ref{Thm4}(ii).

Appendix~\ref{AP.B4} reports additional simulation results for the two extensions in Section~\ref{Sec4}. For multiple AI proxies, the combined estimator $\widehat{\beta}(\widehat{\boldsymbol{\gamma}})$ is nearly unbiased, achieves accurate confidence interval coverage, and matches or outperforms the infeasible best single-proxy estimator. Under random date sampling, the proxy-based estimator $\widehat{\beta}^{\pi}(1)$ remains nearly unbiased with coverage close to 95\% for $\pi<1$, avoiding the small-sample instability of validation-only estimation when few dates are sampled. Moreover, for a given expected validation budget $\pi TB$, spreading rectangles across more dates (larger $\pi$, smaller $B$) consistently achieves a lower RMSE, in line with the date-selection variance in \eqref{eq4.1}. Accordingly, in the empirical application below, we validate at every date ($\pi=1$) with a small number of rectangles per date ($B=5$).

\section{An empirical application}\label{Sec6}
In this section, we illustrate the validation-based estimator of Section~\ref{Sec2} by revisiting a long-standing question in empirical asset pricing, namely, whether the tone of firm-specific news predicts subsequent stock returns \citep{chan2003stock,tetlock2008more}. \citet{lopez2026can} examine this issue using LLMs and document a positive and statistically significant relation between LLM-generated news sentiment and subsequent stock returns. However, if measurement errors in LLM-generated sentiment are correlated with subsequent returns, these sentiment measures may predict returns even when news sentiment itself has no predictive power.  To address this concern, we re--examine the predictive content of news sentiment for next-month stock returns among large U.S. firms, using manually labeled news headlines to account for nonclassical measurement error in LLM-generated sentiment measures.

\subsection{Data and sentiment measures}\label{Sec6.1}

We collect news headlines from the publicly available dataset of \citet{aenlle2020daily}, and stock returns and firm characteristics from \citet{jensen2023replication}. We retain firms that have at least one headline, together with current- and next-month returns, in every month from February 2012 to May 2020. To keep manual validation manageable, we focus on large firms whose average log market equity over this period exceeds the median of the balanced panel, and following \citet{duan2026inference}, we draw up to five headlines at random within each stock--month. The resulting estimation sample is a balanced panel of $N=70$ firms observed over $T=100$ months, comprising 34,137 headlines. Of these 70 firms, 63 belonged to the S\&P 500 index at the end of 2011, and they span 28 of the 49 Fama--French industries, providing broad sectoral coverage and a representative cross-section of large U.S. equities.

Let $\mathcal{H}_{it}$ denote the set of drawn headlines for firm $i$ in month $t$, with each headline's sentiment toward firm $i$ coded $+1$ (positive), $0$ (neutral), or $-1$ (negative). The true news sentiment $d_{it}$ is defined as the average of the human reference labels across the headlines in $\mathcal{H}_{it}$. Because obtaining human labels for all 34,137 headlines is costly, $d_{it}$ is observed only on a validation sample. To construct full-panel AI proxies for $d_{it}$, we label every drawn headline using $M=9$ model--prompt pairs formed by crossing three OpenAI models (GPT-6 Luna, GPT-6 Sol, and GPT-6.1 Terra) with the three prompt templates of \citet[Appendix B.1]{duan2026inference}: a baseline JSON prompt, a fill-in-the-blank prompt, and a JSON prompt with professional-investor framing. Full details of the models, prompt templates, and API settings are reported in Appendix~\ref{AP.B1}. For each pair $m=1,\ldots,M$, the stock--month sentiment measure is $a_{it}^{(m)}:=|\mathcal{H}_{it}|^{-1}\sum_{h\in\mathcal{H}_{it}}\widetilde{s}_h^{(m)}$, where $\widetilde{s}_h^{(m)}\in\{-1,0,1\}$ is the label assigned by pair $m$ to headline $h$. We also form the equal-weighted average $\bar{a}_{it}:=M^{-1}\sum_{m=1}^{M}a_{it}^{(m)}$. Each LLM measure $a_{it}^{(m)}$, or their average $\bar{a}_{it}$, serves as the AI-generated proxy in \eqref{eq2.4}.

To obtain human reference labels, we draw a validation sample following the rectangle design of Section~\ref{Sec2.2} at every month. At each month $t$, rectangles $R_{tb}=(i_{tb},j_{tb},s_{tb})$ are drawn uniformly, independently across $b$ and $t$, and with replacement using a fixed random seed, requiring reference sentiment for the four stock--months $(i_{tb},t)$, $(i_{tb},s_{tb})$, $(j_{tb},t)$, and $(j_{tb},s_{tb})$. Our pre-specified main design uses $B=5$ rectangles per month (500 rectangles in total), and for sensitivity analysis in Appendix~\ref{AP.B3}, we extend the nested draws up to $B=10$ rectangles per month. For every headline in this largest validation sample, one of the authors manually assigned a reference label ($+1$ for positive tone, $-1$ for negative tone, and $0$ for neutral content) from the perspective of an investor in the firm concerned. Labeling was conducted blind to all LLM labels and stock returns: the annotator saw only the firm name, ticker, date, and headline text, judging each headline solely by its content rather than subsequent events.

\begin{figure}[!htbp]
\centering
\caption{Distribution of the LLM sentiment labels across model--prompt pairs}\label{Fig5.1}
\includegraphics[width=1\linewidth]{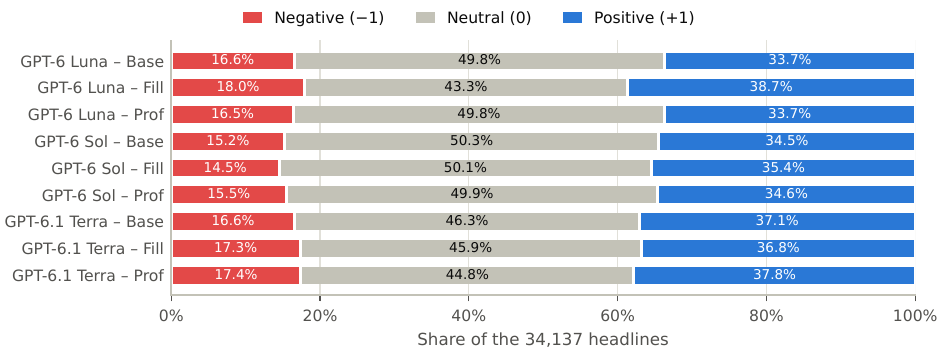}
\end{figure}

Figure~\ref{Fig5.1} and Table~\ref{Tab5.4} summarize the headline-level LLM classifications and their discrepancies relative to the human reference labels. As Figure~\ref{Fig5.1} illustrates, sentiment distributions vary noticeably across models and prompts, with neutral labels forming the largest category across all nine pairs and positive labels consistently outnumbering negative ones. Table~\ref{Tab5.4} evaluates headline-level measurement errors on the 15,011 validated headlines, sorted by classification accuracy (the agreement rate with the human reference labels). Across the nine model--prompt pairs, classification accuracy ranges from 72.5\% (GPT-6 Luna -- Fill-in) to 80.5\% (GPT-6 Sol -- Baseline), so no pair closely matches the human labels. Moreover, all nine measures tend to assign more positive sentiment than the human reference labels, with a bias (the mean of the LLM label minus the reference label) ranging from 0.042 to 0.081 relative to a mean reference label of 0.127. Whether these discrepancies materially affect inference on return predictability is the central question of our empirical analysis.

\begin{table}[!h]
\centering
\caption{Error metrics of the LLM labels against the reference labels}\label{Tab5.4}
\footnotesize
\begin{tabular}{llcc}
\toprule
Model & Prompt & Accuracy & Bias \\
\midrule
GPT-6 Sol & Baseline & 0.805 & 0.064 \\
GPT-6 Sol & Professional & 0.805 & 0.064 \\
GPT-6 Sol & Fill-in & 0.800 & 0.081 \\
GPT-6 Luna & Professional & 0.785 & 0.045 \\
GPT-6 Luna & Baseline & 0.778 & 0.042 \\
GPT-6.1 Terra & Baseline & 0.770 & 0.078 \\
GPT-6.1 Terra & Fill-in & 0.768 & 0.071 \\
GPT-6.1 Terra & Professional & 0.761 & 0.079 \\
GPT-6 Luna & Fill-in & 0.725 & 0.076 \\
\bottomrule
\end{tabular}
\end{table}

\subsection{Empirical design}\label{Sec6.2}

In order to examine whether news sentiment predicts next-month stock returns, we consider the following TWFE regression:
{\small
\begin{equation}\label{eq5.1}
y_{i,t+1}=\alpha_i+\lambda_t+\beta_0 d_{it}+\mathbf{x}_{it}^{\top}\boldsymbol{\theta}_0+u_{it},
\end{equation}
where $y_{i,t+1}$} is the return of stock $i$ in month $t+1$ in percentage points, and $d_{it}$ is the human reference news sentiment of stock $i$ in month $t$. Following standard asset-pricing specifications \citep[e.g.,][]{cohen2020lazy}, the observed firm characteristics $\mathbf{x}_{it}$ include log market equity at the end of month $t$, book-to-market equity, momentum, and short-term reversal.\footnote{Because log market equity and book-to-market equity drift within firms over the sample period, and neither the firm nor the time fixed effects absorb those firm-specific trends, we remove each firm's trend from these two characteristics: for $v_{it}$ denoting either one, we use $v_{it}-c_i^{\ast}\,t$, where $c_i^{\ast}=(T-1)^{-1}\sum_{t=2}^{T}(v_{it}-v_{i,t-1})=(T-1)^{-1} (v_{iT}-v_{i1})$ is its average monthly change. Note that the de--trend technique doesn't eliminate the nonstationarity of $x_t$ involved, but reduces the degree of nonstationarity from $x_t = \mu_x\, t + x_{t-1} - \mu_x \, (t-1) + v_t$ to $x_t^{\ast} = x_{t-1}^{\ast} + v_t$ with $x_t^{\ast} = x_t - \mu_x^{\ast} \, t$ and $\mu_x^{\ast} = (T-1)^{-1} \sum_{t=1}^T (x_t - x_{t-1})$. Note also that we repeat the analysis using the non--detrended data, and the results are quantitatively close to each other.} The target parameter $\beta_0$, defined with respect to the human reference labels, represents the difference in next-month return (in percentage points) between a stock--month whose headlines are uniformly positive and one whose headlines are neutral, holding firm characteristics and fixed effects constant.  Its sign is an empirical question: a positive $\beta_0$ is consistent with underreaction and post-news drift \citep{hong1999unified}, a negative $\beta_0$ is consistent with sentiment-driven overpricing and reversal \citep{delong1990noise}, and $\beta_0=0$ with news being fully priced within the month \citep{fama1970efficient}.

To assess the consequences of measurement error in LLM-generated sentiment, we compare four estimators of $\beta_0$ in \eqref{eq5.1}: (i) the conventional TWFE estimator $\widehat{\beta}$, which substitutes an LLM measure $a_{it}^{(m)}$ (or $\bar{a}_{it}$, the average LLM measure) for $d_{it}$ on the full panel and treats it as error-free; (ii) the validation-only estimator $\widehat{\beta}(0)$ from \eqref{eq2.6} with $\gamma=0$; (iii) the validation-based estimator $\widehat{\beta}(\widehat{\gamma})$ of \eqref{eq2.6}, which combines the human reference labels with a single LLM measure $a_{it}^{(m)}$ (or $\bar{a}_{it}$); and (iv) the multi-proxy estimator $\widehat{\beta}(\widehat{\boldsymbol\gamma})$ of Section~\ref{Sec4.1}, which uses all nine LLM measures as control variates with the estimated weights $\widehat{\boldsymbol\gamma}=\widehat{\mathbf H}^{-1}\widehat{\mathbf c}$ (combined LLM measures); it has no usual TWFE counterpart because its weights are estimated from the validation sample. All validation-based estimates use the pre-specified main design $B=5$.

For statistical inference, standard errors for $\widehat{\beta}(0)$, $\widehat{\beta}(\widehat{\gamma})$, and $\widehat{\beta}(\widehat{\boldsymbol\gamma})$ are constructed from the adjusted HAC covariance estimator $\widehat{\mathbf W}_+$ of Section~\ref{Sec3.2} (with $\mathbf r_{tb}$ and $\mathbf b_t$ defined as in Section~\ref{Sec4.1} for $\widehat{\beta}(\widehat{\boldsymbol\gamma})$), using the Bartlett kernel with bandwidth $\ell=6$.\footnote{We also evaluate bandwidths $\ell=5,\ldots,8$ as a robustness check; the resulting standard errors and inferential conclusions are virtually unchanged, indicating that our findings are insensitive to the choice of bandwidth.} Standard errors for the scalar weight $\widehat{\gamma}$ follow \eqref{eq3.7}, and those for linear combinations $\mathbf l^{\top}\widehat{\boldsymbol\gamma}$ of the nine weights follow Corollary~\ref{C4.1}. For the usual TWFE estimator, our baseline reports standard errors clustered by firm and month \citep{cameron2011robust}, the monthly counterpart of the two-way clustering in \citet{lopez2026can}; Table~\ref{TabB.altse} also compares inference under classical (iid), firm-clustered, month-clustered, and panel HAC \citep{gao2024higher} standard errors.

\subsection{News sentiment and return predictability}\label{Sec6.3}

Table~\ref{Tab5.2} reports the main estimation results. The left panel presents the conventional TWFE estimates obtained by treating each LLM measure as error-free. All nine coefficients are positive, ranging from {0.448} (GPT-6.1 Terra -- Baseline) to {0.670} (GPT-6 Sol -- Baseline). With two-way clustered standard errors, {eight} of the nine coefficients are significant at the 5\% level and {two} at the 1\% level, while the remaining {one (GPT-6.1 Terra -- Baseline)} is significant at the 10\% level. Using the average LLM measure yields a coefficient of {0.610} with a standard error of {0.242 ($t=2.52$)}. Overall, these conventional estimates suggest that a stock with positive headlines earns roughly 0.4 to 0.7 percentage points more in the following month than one with neutral headlines.

\begin{table}[!h]
\centering
\caption{Conventional and validation-based TWFE estimates}\label{Tab5.2}
\scriptsize
\setlength{\tabcolsep}{3.5pt}
\begin{tabular}{llccccccccc}
\toprule
 & & \multicolumn{3}{c}{Conventional TWFE} & \multicolumn{6}{c}{Validation-based, $B=5$} \\
\cmidrule(lr){3-5}\cmidrule(lr){6-11}
Model & Prompt & $\widehat{\beta}$ & SE & 95\% CI & $\widehat{\beta}(\widehat{\gamma})$ & SE & 95\% CI & $\widehat{\gamma}$ & SE & 95\% CI \\
\midrule
GPT-6 Luna & Baseline & $0.515^{**}$ & 0.241 & $[0.043,\,0.987]$ & $-0.252$ & 0.816 & $[-1.852,\,1.348]$ & $0.541^{***}$ & 0.037 & $[0.469,\,0.614]$ \\
 & Fill-in & $0.555^{**}$ & 0.228 & $[0.109,\,1.001]$ & $-0.396$ & 0.908 & $[-2.175,\,1.383]$ & $0.550^{***}$ & 0.031 & $[0.488,\,0.611]$ \\
 & Professional & $0.615^{***}$ & 0.219 & $[0.185,\,1.044]$ & $-0.095$ & 0.765 & $[-1.594,\,1.405]$ & $0.576^{***}$ & 0.038 & $[0.501,\,0.650]$ \\
\addlinespace 
GPT-6 Sol & Baseline & $0.670^{***}$ & 0.212 & $[0.254,\,1.085]$ & $0.132$ & 0.712 & $[-1.264,\,1.527]$ & $0.614^{***}$ & 0.036 & $[0.544,\,0.684]$ \\
 & Fill-in & $0.562^{**}$ & 0.221 & $[0.128,\,0.996]$ & $0.207$ & 0.680 & $[-1.125,\,1.538]$ & $0.647^{***}$ & 0.039 & $[0.570,\,0.724]$ \\
 & Professional & $0.559^{**}$ & 0.227 & $[0.115,\,1.003]$ & $0.251$ & 0.779 & $[-1.276,\,1.778]$ & $0.589^{***}$ & 0.048 & $[0.495,\,0.683]$ \\
\addlinespace 
GPT-6.1 Terra & Baseline & $0.448^{*}$ & 0.236 & $[-0.014,\,0.911]$ & $-0.190$ & 0.742 & $[-1.644,\,1.265]$ & $0.562^{***}$ & 0.038 & $[0.486,\,0.637]$ \\
 & Fill-in & $0.536^{**}$ & 0.212 & $[0.121,\,0.952]$ & $0.034$ & 0.725 & $[-1.386,\,1.454]$ & $0.555^{***}$ & 0.038 & $[0.481,\,0.629]$ \\
 & Professional & $0.515^{**}$ & 0.262 & $[0.002,\,1.029]$ & $-0.310$ & 0.792 & $[-1.861,\,1.242]$ & $0.532^{***}$ & 0.034 & $[0.465,\,0.599]$ \\
\midrule
\multicolumn{2}{l}{Average LLM measure} & $0.610^{**}$ & 0.242 & $[0.135,\,1.084]$ & $0.040$ & 0.717 & $[-1.366,\,1.446]$ & $0.624^{***}$ & 0.038 & $[0.549,\,0.700]$ \\
\multicolumn{2}{l}{Combined LLM measures} &  &  &  & $0.062$ & 0.677 & $[-1.265,\,1.388]$ & $0.637^{***}$ & 0.038 & $[0.561,\,0.712]$ \\
\midrule
\multicolumn{2}{l}{Validation-only $\widehat{\beta}(0)$} &  &  &  & $-1.311$ & 1.090 & $[-3.446,\,0.825]$ & 0 &  &  \\
\bottomrule
\end{tabular}
\par\smallskip
\begin{minipage}{\linewidth}\footnotesize
Note: $^{*}p<0.10$, $^{**}p<0.05$, and $^{***}p<0.01$ denote statistical significance at the 10\%, 5\%, and 1\% levels, respectively.
\end{minipage}
\end{table}

The right panel of Table~\ref{Tab5.2} reports the validation-based estimates. Using the human reference labels alone gives {$\widehat{\beta}(0)=-1.311$ (SE 1.090)}, which is insignificant at the 10\% level. Incorporating the average LLM measure gives {$\widehat{\beta}(\widehat{\gamma})=0.040$ (SE 0.717)}, also insignificant at the 10\% level. Combining all nine LLM measures with estimated weights gives {$\widehat{\beta}(\widehat{\boldsymbol\gamma})=0.062$ (SE 0.677)}, likewise insignificant, so the finding does not depend on which LLM measure is reported. Across the nine individual LLM measures, $\widehat{\beta}(\widehat{\gamma})$ ranges from {$-0.396$ to $0.251$}, and none is significant at the 10\% level.

Moreover, in sharp contrast to the uniformly positive conventional TWFE estimates {(0.448 to 0.670)}, the validation-based point estimates are much smaller in magnitude, centered near zero, and mixed in sign (five negative and four positive). Thus, once measurement error in the LLM proxies is corrected using the reference labels and validation sampling uncertainty is accounted for, the point estimates shrink sharply toward zero and the statistically significant positive predictive relation disappears. Importantly, this loss of significance is not merely an artefact of wider validation standard errors: given their small magnitudes {($-0.396$ to $0.251$, $0.040$ for the average measure and $0.062$ for the combined measure)}, none of the validation-based estimates would be statistically significant at the 10\% level even under a full-panel standard error of roughly $0.30$ (the scale of the full-panel HAC uncertainty without validation error in Table~\ref{TabB.altse}).

To examine whether robust panel HAC inference alone overturns the conventional TWFE findings, Table~\ref{TabB.altse} evaluates the conventional TWFE estimator under five standard-error specifications. Allowing serial and cross-sectional dependence via panel HAC widens uncertainty: for the average LLM measure, the standard error rises from {0.242} under two-way clustering {($t=2.52$) to 0.293 ($t=2.08$)}, and the number of single measures significant at the 5\% level falls from {eight to four (and at 1\% from two to one)}. Yet panel HAC alone does not overturn the predictive finding: the average measure remains significant at 5\%, and {all nine single measures remain significant at 10\%}. By contrast, validation moves the average-measure point estimate from {$0.610$ to $0.040$} and eliminates statistical significance across all nine proxies, showing that measurement-error correction drives the change in inference.

\begin{table}[!htbp]
\centering
\caption{Conventional TWFE estimates under alternative standard errors}\label{TabB.altse}
\footnotesize
\setlength{\tabcolsep}{6pt}
\begin{tabular}{lccccc}
\toprule
 & \multicolumn{2}{c}{Average measure} & \multicolumn{3}{c}{Significant of 9} \\
\cmidrule(lr){2-3}\cmidrule(lr){4-6}
Standard error & SE & $t$ & 10\% & 5\% & 1\% \\
\midrule
Classical (iid) & 0.242 & 2.52 & 9 & 9 & 2 \\
Clustered by firm & 0.245 & 2.49 & 9 & 8 & 2 \\
Clustered by month & 0.252 & 2.42 & 9 & 8 & 2 \\
Clustered by firm and month & 0.242 & 2.52 & 9 & 8 & 2 \\
Panel HAC & 0.293 & 2.08 & 9 & 4 & 1 \\
\bottomrule
\end{tabular}
\end{table}

Meanwhile, the LLM proxies yield substantial efficiency gains as control variates. The estimated weight is {$\widehat{\gamma}=0.624$ (95\% CI $[0.549,\,0.700]$)} for the average measure and ranges from {0.532 to 0.647} across the nine single measures, all significant at 1\%. Using the average measure cuts the standard error from {1.090} for $\widehat{\beta}(0)$ to {0.717} for $\widehat{\beta}(\widehat{\gamma})$, a {57\%} variance reduction. Combining all nine measures cuts it further, to {0.677 (a 61\% reduction)}, the smallest among the validation-based estimates. In the row Combined LLM measures, the $\widehat{\gamma}$ columns report the sum of the nine weights, {$\mathbf 1^{\top}\widehat{\boldsymbol\gamma}=0.637$ (95\% CI $[0.561,\,0.712]$)}, which is close to the weight on the average measure. Each of the ten 95\% confidence intervals for $\widehat{\gamma}$ also lies strictly below 1, rejecting $\gamma=1$ and confirming via Proposition~\ref{P3.1} that two-way fixed effects do not eliminate proxy measurement error.

Economically, once AI measurement error is accounted for, the evidence of under--reaction to news among large firms is no longer reliable, which agrees with evidence that news-based return predictability is short--lived \citep{tetlock2008more} and concentrated in smaller stocks \citep{chan2003stock,lopez2026can}. Finally, Appendix~\ref{AP.B3} shows that these conclusions are robust across nested validation designs $B=5,\ldots,10$: the return predictability estimates remain statistically insignificant throughout, while the estimated control-variate weight remains stable and the AI proxy delivers substantial precision gains at every validation size.

\section{Conclusions}\label{Sec7}

We have developed a validation-based approach to estimation and inference in large TWFE panels with AI-generated regressors. Our analysis highlights the distinct roles of validation data and AI proxies. Measuring the true regressor on randomly sampled rectangles identifies the coefficient of interest without restricting the measurement error, while the AI proxy, observed throughout the panel, reduces the variance attributable to validation sampling. We show how to assess this precision gain through inference on the control-variate weight and conduct valid HAC inference under serial and cross-sectional dependence even when the validated share of the panel vanishes. The framework also extends readily to combining multiple AI proxies and sampling validation dates.

Monte Carlo simulations confirm that our estimator exhibits negligible bias, substantially reduces variance relative to validation alone, and achieves confidence interval coverage comparable to that of the infeasible TWFE estimator. Our empirical application to U.S. stock returns further illustrates the distinct roles of validation data and AI proxies. The positive relation between LLM-based news sentiment and next-month returns loses statistical significance after validation. Economically, once AI measurement error is accounted for, the evidence of under--reaction to news among large firms is no longer reliable, in line with market efficiency. Yet incorporating the average LLM measure as a control variate reduces the estimated variance of the sentiment coefficient by {57\%} relative to validation alone, and optimally combining all nine measures increases the reduction to {61\%}. Together, these findings demonstrate that an AI-generated proxy can substantially improve estimation precision even when its direct use as a regressor leads to biased estimates and misleading inference.

{\small

{\footnotesize

\bibliography{Panel.bib}

}

\newpage

\section*{Appendix A}

Appendix~\ref{AP.A1} introduces notation used in the proofs and gives the variance formulas for the control-variate weight. Appendix~\ref{AP.A2} proves the main results, and Appendix~\ref{AP.A3} collects the technical lemmas and their proofs. Throughout, $C$ denotes a generic positive constant whose value may change from line to line.

\renewcommand{\theequation}{A.\arabic{equation}}
\renewcommand{\thesection}{A.\arabic{section}}
\renewcommand{\thefigure}{A.\arabic{figure}}
\renewcommand{\thetable}{A.\arabic{table}}
\renewcommand{\thelemma}{A.\arabic{lemma}}
\renewcommand{\theassumption}{A.\arabic{assumption}}
\renewcommand{\thetheorem}{A.\arabic{theorem}}
\renewcommand{\theproposition}{A.\arabic{proposition}}

\setcounter{equation}{0}
\setcounter{lemma}{0}
\setcounter{section}{0}
\setcounter{table}{0}
\setcounter{figure}{0}
\setcounter{assumption}{0}
\setcounter{proposition}{0}
\counterwithout{equation}{section}
\renewcommand{\theequation}{A.\arabic{equation}}
\renewcommand{\theHsection}{A.\arabic{section}}
\renewcommand{\theHequation}{A.\arabic{equation}}

\section{Notation and variance formulas}\label{AP.A1}

\subsection{Notation}

Write $\mathbf{f}_{tb}:=\mathbf{f}_{tb}(\boldsymbol{\Theta}_0)$ and $\mathbf{h}_{tb}:=\mathbf{h}_{tb}(\boldsymbol{\Theta}_0)$. The rectangle moments in Section~\ref{Sec2.3} are affine in $\boldsymbol{\Theta}$, so
\begin{equation}\label{eqA.1}
	\mathbf{f}_{tb}(\boldsymbol{\Theta})=\mathbf{f}_{tb}-\mathbf{M}_{tb}(\boldsymbol{\Theta}-\boldsymbol{\Theta}_0)
	\quad \text{and} \quad 
	\mathbf{h}_{tb}(\boldsymbol{\Theta})=\mathbf{h}_{tb}-\mathbf{M}_{tb}^{a}(\boldsymbol{\Theta}-\boldsymbol{\Theta}_0),
\end{equation}
where
$$
\mathbf{M}_{tb}:=c_{NT}\begin{pmatrix}(\Delta d_{tb})^2&\Delta d_{tb}\Delta\mathbf{x}_{tb}^{\top}\\\Delta\mathbf{x}_{tb}\Delta d_{tb}&\mathbf{0}\end{pmatrix}
\quad \text{and} \quad 
\mathbf{M}_{tb}^{a}:=c_{NT}\begin{pmatrix}(\Delta a_{tb})^2&\Delta a_{tb}\Delta\mathbf{x}_{tb}^{\top}\\\Delta\mathbf{x}_{tb}\Delta a_{tb}&\mathbf{0}\end{pmatrix}.
$$

Let $\boldsymbol{\chi}_{tb}:=(\mathbf{f}_{tb}^{\top},\mathbf{h}_{tb}^{\top},\mathrm{vec}(\mathbf{M}_{tb})^{\top},\mathrm{vec}(\mathbf{M}_{tb}^{a})^{\top})^{\top}$, in which every entry of $\boldsymbol{\chi}_{tb}$ is a linear combination of products of two entries of $\Delta\mathbf{w}_{tb}$ whose coefficients depend only on $\boldsymbol{\Theta}_0$ and $c_{NT}\leq1/4$, so that
\begin{equation}\label{eqA.2}
	|\boldsymbol{\chi}_{tb}|_2\leq C|\Delta\mathbf{w}_{tb}|_2^2.
\end{equation}

For any $\boldsymbol{\Theta},\mathbf{k}\in\mathbb{R}^r$, define the vectors
$$
\boldsymbol{\ell}_f(\boldsymbol{\Theta},\mathbf{k}):=\begin{pmatrix}\mathbf{k}\\\mathbf{0}\\-(\boldsymbol{\Theta}-\boldsymbol{\Theta}_0)\otimes\mathbf{k}\\\mathbf{0}\end{pmatrix}
\quad \text{and} \quad
\boldsymbol{\ell}_h(\boldsymbol{\Theta},\mathbf{k}):=\begin{pmatrix}\mathbf{0}\\\mathbf{k}\\\mathbf{0}\\-(\boldsymbol{\Theta}-\boldsymbol{\Theta}_0)\otimes\mathbf{k}\end{pmatrix},
$$
partitioned conformably with $\boldsymbol{\chi}_{tb}$. By \eqref{eqA.1},
\begin{equation}\label{eqA.3}
	\mathbf{k}^{\top}\mathbf{f}_{tb}(\boldsymbol{\Theta})=\boldsymbol{\ell}_f(\boldsymbol{\Theta},\mathbf{k})^{\top}\boldsymbol{\chi}_{tb}
	\quad \text{and} \quad
	\mathbf{k}^{\top}\mathbf{h}_{tb}(\boldsymbol{\Theta})=\boldsymbol{\ell}_h(\boldsymbol{\Theta},\mathbf{k})^{\top}\boldsymbol{\chi}_{tb}.
\end{equation}

Finally, let
$$
\widehat{\mathbf{C}}_{\chi}:=\frac{1}{T(B-1)}\sum_{t=1}^T\sum_{b=1}^B(\boldsymbol{\chi}_{tb}-\overline{\boldsymbol{\chi}}_t)(\boldsymbol{\chi}_{tb}-\overline{\boldsymbol{\chi}}_t)^{\top}
\quad \text{and} \quad
\mathbf{C}_{\chi,NT}:=\frac{1}{T}\sum_{t=1}^T\mathrm{Var}^*(\boldsymbol{\chi}_{t1}),
$$
where $\overline{\boldsymbol{\chi}}_t:=B^{-1}\sum_{b=1}^B\boldsymbol{\chi}_{tb}$. The upper-left $2r\times2r$ block of $\mathbf{C}_{\chi,NT}$ is 
$$
\boldsymbol{\Phi}_{NT}:=T^{-1}\sum_{t=1}^T\mathrm{Var}^*(\boldsymbol{\varphi}_{t1}).
$$

\subsection{Variance of the control-variate weight}\label{AP.A1.weight}
To obtain the two terms in \eqref{eq3.6}, define the estimating function (first-order condition) for the control-variate weight at generic arguments $\boldsymbol{\Theta},\mathbf{k}\in\mathbb{R}^r$ and $g\in\mathbb{R}$ as 
$$
\mathcal{M}_{NT}(\boldsymbol{\Theta},\mathbf{k},g):=\frac{1}{T}\sum_{t=1}^T\mathrm{Cov}^*\big(\mathbf{k}^{\top}\mathbf{h}_{t1}(\boldsymbol{\Theta}),\mathbf{k}^{\top}\{\mathbf{f}_{t1}(\boldsymbol{\Theta})-g\mathbf{h}_{t1}(\boldsymbol{\Theta})\}\big)
$$
and its sample analogue 
\begin{eqnarray*}
\widehat{\mathcal{M}}_{NT}(\boldsymbol{\Theta},\mathbf{k},g)&:=&\frac{1}{T(B-1)}\sum_{t=1}^{T}\sum_{b=1}^{B}\mathbf{k}^{\top}\{\mathbf{h}_{tb}(\boldsymbol{\Theta})-\overline{\mathbf{h}}_t(\boldsymbol{\Theta})\}\\
&&\times\mathbf{k}^{\top}\left[\mathbf{f}_{tb}(\boldsymbol{\Theta})-\overline{\mathbf{f}}_t(\boldsymbol{\Theta})-g\{\mathbf{h}_{tb}(\boldsymbol{\Theta})-\overline{\mathbf{h}}_t(\boldsymbol{\Theta})\}\right].
\end{eqnarray*}
By \eqref{eqA.3}, the two functions can be written as
\begin{eqnarray}
\mathcal{M}_{NT}(\boldsymbol{\Theta},\mathbf{k},g)&=&\boldsymbol{\ell}_h(\boldsymbol{\Theta},\mathbf{k})^{\top}\mathbf{C}_{\chi,NT}\{\boldsymbol{\ell}_f(\boldsymbol{\Theta},\mathbf{k})-g\boldsymbol{\ell}_h(\boldsymbol{\Theta},\mathbf{k})\},\nonumber\\
\widehat{\mathcal{M}}_{NT}(\boldsymbol{\Theta},\mathbf{k},g)&=&\boldsymbol{\ell}_h(\boldsymbol{\Theta},\mathbf{k})^{\top}\widehat{\mathbf{C}}_{\chi}\{\boldsymbol{\ell}_f(\boldsymbol{\Theta},\mathbf{k})-g\boldsymbol{\ell}_h(\boldsymbol{\Theta},\mathbf{k})\}.\label{eqA.4}
\end{eqnarray}

By \eqref{eq3.5} and \eqref{eq2.7}, $\mathcal{M}_{NT}(\boldsymbol{\Theta}_0,\mathbf{v}_{NT},\gamma_{NT}^{o})=0$ and $\widehat{\mathcal{M}}_{NT}(\widetilde{\boldsymbol{\Theta}},\widetilde{\mathbf{v}},\widehat{\gamma})=0$. Since the estimating function is affine in $g$ with slope $-\widehat{H}=\partial_g\widehat{\mathcal{M}}_{NT}(\widetilde{\boldsymbol{\Theta}},\widetilde{\mathbf{v}},g)$, we have
$$
\widehat{H}(\widehat{\gamma}-\gamma_{NT}^{o}) = \widehat{\mathcal{M}}_{NT}(\widetilde{\boldsymbol{\Theta}},\widetilde{\mathbf{v}},\gamma_{NT}^{o}).
$$
Taylor's expansion gives
\begin{eqnarray*}
\widehat{H}(\widehat{\gamma}-\gamma_{NT}^{o})&=&\widehat{\mathcal{M}}_{NT}(\boldsymbol{\Theta}_0,\mathbf{v}_{NT},\gamma_{NT}^{o})+\{\nabla_{\boldsymbol{\Theta}}\widehat{\mathcal{M}}_{NT}(\boldsymbol{\Theta}_0,\mathbf{v}_{NT},\gamma_{NT}^{o})\}^{\top} \left(\widetilde{\boldsymbol{\Theta}}-\boldsymbol{\Theta}_0\right)\\
&&+\{\nabla_{\mathbf{k}}\widehat{\mathcal{M}}_{NT}(\boldsymbol{\Theta}_0,\mathbf{v}_{NT},\gamma_{NT}^{o})\}^{\top}\left(\widetilde{\mathbf{v}}-\mathbf{v}_{NT}\right) +R_{NTB},
\end{eqnarray*}
where $R_{NTB}$ is the second-order remainder. Evaluating the gradients at the full-panel arguments gives the coefficient vectors
\begin{eqnarray}
\mathbf{c}_{\Theta,NT}&:=&\mathbf{S}_{NT}^{-1}\nabla_{\boldsymbol{\Theta}}\mathcal{M}_{NT}(\boldsymbol{\Theta}_0,\mathbf{v}_{NT},\gamma_{NT}^{o}),\nonumber\\
\mathbf{c}_{v,NT}&:=&\mathbf{S}_{NT}^{-1}\nabla_{\mathbf{k}}\mathcal{M}_{NT}(\boldsymbol{\Theta}_0,\mathbf{v}_{NT},\gamma_{NT}^{o}).\label{eqA.5}
\end{eqnarray}
The error in $\widetilde{\boldsymbol{\Theta}}$ contains both panel and validation variation, whereas the error in $\widetilde{\mathbf{v}}$ relative to $\mathbf{v}_{NT}$ arises solely from validation sampling. Hence only $\mathbf{c}_{\Theta,NT}$ enters the panel term in \eqref{eq3.6}.

For the validation term, expressing the within-date sample covariance as a $U$-statistic over pairs of draws \citep{hoeffding1948class} gives (see the proof of Lemma \ref{L5}(iv) for the derivation)
$$
\overline{L}_t^{o}:=\frac{2}{B(B-1)}\sum_{1\leq b<c\leq B}L_{t,bc}^{o},
$$
where $L_{t,bc}^{o}:=\tfrac{1}{2}(h_{tb}^{0}-h_{tc}^{0})(k_{tb}^{o}-k_{tc}^{o})+\tfrac{1}{2}(\zeta_{tb}^{o}+\zeta_{tc}^{o})$, $k_{tb}^{o}:=f_{tb}^{0}-\gamma_{NT}^{o}h_{tb}^{0}$ and $\zeta_{tb}^{o}:=\mathbf{c}_{\Theta,NT}^{\top}\mathbf{f}_{tb}-\mathbf{c}_{v,NT}^{\top}\mathbf{M}_{tb}\mathbf{v}_{NT}$. Centering the pair averages gives $W_{NTB}:=\sqrt{B/T}\sum_{t=1}^{T}(\overline{L}_t^{o}-\mathrm{E}^*\overline{L}_t^{o})$. By conditional independence across dates, the conditional variance of $W_{NTB}$ is
\begin{equation}\label{eqA.6}
\tau_{NTB}^2=\frac{B}{T}\sum_{t=1}^T\mathrm{Var}^*(\overline{L}_t^{o}).
\end{equation}
In the above, writing the within-date sample covariance as a $U$-statistic allows us to combine its sampling error with the validation errors in the preliminary estimates and to construct a variance estimator that retains the pairwise contribution.

To compute \eqref{eq3.7}, we estimate the coefficients in \eqref{eqA.5} by
\begin{equation}
\widehat{\mathbf{c}}_\Theta:=\widehat{\mathbf{S}}(0)^{-1}\nabla_{\boldsymbol{\Theta}}\widehat{\mathcal{M}}_{NT}(\widetilde{\boldsymbol{\Theta}},\widetilde{\mathbf{v}},\widehat{\gamma})
\quad \text{and} \quad
\widehat{\mathbf{c}}_v:=\widehat{\mathbf{S}}(0)^{-1}\nabla_{\mathbf{k}}\widehat{\mathcal{M}}_{NT}(\widetilde{\boldsymbol{\Theta}},\widetilde{\mathbf{v}},\widehat{\gamma}).\label{eqA.7}
\end{equation}
Define $\widehat{L}_{t,bc}$ and $\widehat{\overline{L}}_t$ by replacing $(h_{tb}^{0},k_{tb}^{o},\zeta_{tb}^{o})$ in $L_{t,bc}^{o}$ and $\overline{L}_t^{o}$ with $(\widehat{h}_{tb},\widehat{f}_{tb}-\widehat{\gamma}\widehat{h}_{tb},\widehat{\zeta}_{tb})$, where $\widehat{\zeta}_{tb}:=\widehat{\mathbf{c}}_\Theta^{\top}\mathbf{f}_{tb}(\widetilde{\boldsymbol{\Theta}})-\widehat{\mathbf{c}}_v^{\top}\mathbf{M}_{tb}\widetilde{\mathbf{v}}$. Conditional on the full panel, disjoint pairs of $\{L_{t,bc}^{o}\}$ are independent, so their product has conditional expectation $(\mathrm{E}^*L_{t,12}^{o})^2$. Each set of four distinct draws yields three such pairings, giving the variance estimator
\begin{equation}\label{eqA.8}
\widehat{v}_{\gamma,t}:=\widehat{\overline{L}}_t^{\,2}-\frac{8}{B(B-1)(B-2)(B-3)}\sum_{1\leq b<c<d<e\leq B}(\widehat{L}_{t,bc}\widehat{L}_{t,de}+\widehat{L}_{t,bd}\widehat{L}_{t,ce}+\widehat{L}_{t,be}\widehat{L}_{t,cd}).
\end{equation}
Letting $\widehat{\tau}_{NTB}^2:=(B/T)\sum_{t=1}^T\widehat{v}_{\gamma,t}$ as in \eqref{eqA.6} yields the validation component in \eqref{eq3.7}, and the disjoint-pair correction explains the requirement $B\geq4$ in Theorem~\ref{Thm4}(ii).

For Corollary~\ref{C4.1}, the same framework extends directly to a linear combination $\mathbf l^{\top}\widehat{\boldsymbol\gamma}$ along the direction $\mathbf u:=\mathbf H^{-1}\mathbf l$. Specifically, at $(\boldsymbol\Theta,\mathbf k,\boldsymbol\gamma)$, we replace the estimating function above with
$$ \mathcal M_{NT}(\boldsymbol\Theta,\mathbf k,\boldsymbol\gamma):=\frac{1}{T}\sum_{t=1}^T\mathrm{Cov}^*\big(\mathbf k^{\top}\mathbf H_{t1}(\boldsymbol\Theta)\mathbf u,\,\mathbf k^{\top}\{\mathbf f_{t1}(\boldsymbol\Theta)-\mathbf H_{t1}(\boldsymbol\Theta)\boldsymbol\gamma\}\big) $$
and define its sample analogue $\widehat{\mathcal M}_{NT}(\boldsymbol\Theta,\mathbf k,\boldsymbol\gamma)$ by averaging the corresponding within-date sample covariances as in \eqref{eqA.4}. Evaluating the gradients in \eqref{eqA.5} at $(\boldsymbol\Theta_0,\mathbf v_{NT},\boldsymbol\gamma_{NT}^{o})$ with $\mathbf u$ held fixed gives $\mathbf c_{\Theta,NT}$ and $\mathbf c_{v,NT}$, and substituting $\mathbf u^{\top}\mathbf h_{tb}^{0}$ for $h_{tb}^{0}$ and $k_{tb}^{o}:=f_{tb}^{0}-(\mathbf h_{tb}^{0})^{\top}\boldsymbol\gamma_{NT}^{o}$ in the pair kernel $L_{t,bc}^{o}$ yields $\tau_{NTB}^2$ via \eqref{eqA.6}. Their sample counterparts $\widehat{\mathbf c}_\Theta$, $\widehat{\mathbf c}_v$ and $\widehat\tau_{NTB}^2$ are obtained from \eqref{eqA.7}--\eqref{eqA.8} by evaluating the sample quantities at $(\widetilde{\boldsymbol\Theta},\widetilde{\mathbf v},\widehat{\boldsymbol\gamma})$ with the estimated direction $\widehat{\mathbf u}:=\widehat{\mathbf H}^{-1}\mathbf l$ held fixed when taking derivatives.

\section{Proofs of the Main Results}\label{AP.A2}
\begin{proof}[Proof of Lemma \ref{L2.1}]
\item
\noindent (i). Note that the within-transformed variables sum to zero over individuals at each date and over dates for each individual. Their double differences equal those of the original variables. In addition, for any two sequences of column vectors $\mathbf{a}_j$ and $\mathbf{b}_j$, we have
$$ \sum_{1\leq j<k\leq m}(\mathbf{a}_j-\mathbf{a}_k)(\mathbf{b}_j-\mathbf{b}_k)^{\top}=m\sum_{j=1}^m\mathbf{a}_j\mathbf{b}_j^{\top}-\left(\sum_{j=1}^m\mathbf{a}_j\right)\left(\sum_{j=1}^m\mathbf{b}_j\right)^{\top}. $$
Applying this identity first over individuals and then over dates gives
\begin{eqnarray*}
\sum_{1\leq i<j\leq N}\sum_{1\leq s<t\leq T}\Delta\mathbf{v}_{ij,ts}\Delta\mathbf{w}_{ij,ts}^{\top}&=&N\sum_{i=1}^N\sum_{1\leq s<t\leq T}(\widetilde{\mathbf{v}}_{it}-\widetilde{\mathbf{v}}_{is})(\widetilde{\mathbf{w}}_{it}-\widetilde{\mathbf{w}}_{is})^{\top}\\
&=&NT\sum_{i=1}^N\sum_{t=1}^T\widetilde{\mathbf{v}}_{it}\widetilde{\mathbf{w}}_{it}^{\top}.
\end{eqnarray*}

\medskip

\noindent (ii). The draw $(i_{tb},j_{tb},s_{tb})$ is uniformly distributed on $\mathcal{R}_t$, which contains $N(N-1)(T-1)$ ordered triples. By the pairwise identity in part (i),
\begin{eqnarray*}
\mathrm{E}^*\{\Delta\mathbf{v}_{tb}\Delta\mathbf{w}_{tb}^{\top}\}&=&\frac{2}{(N-1)(T-1)}\sum_{s\ne t}\sum_{i=1}^N(\widetilde{\mathbf{v}}_{it}-\widetilde{\mathbf{v}}_{is})(\widetilde{\mathbf{w}}_{it}-\widetilde{\mathbf{w}}_{is})^{\top}\\
&=&\frac{2}{(N-1)(T-1)}\sum_{i=1}^N\left(T\widetilde{\mathbf{v}}_{it}\widetilde{\mathbf{w}}_{it}^{\top}+\sum_{s=1}^{T}\widetilde{\mathbf{v}}_{is}\widetilde{\mathbf{w}}_{is}^{\top}\right).
\end{eqnarray*}
Multiplying by $c_{NT}$ gives the first identity in part (ii). Averaging over $t$ and $b$ and using \eqref{eq2.3} gives the second.
\end{proof}

\medskip

\begin{proof}[Proof of Theorem \ref{Thm1}]
\item
Using the notation of Lemma~\ref{L3}, part (i) of that lemma gives
\begin{eqnarray*}
\frac{\widehat{\boldsymbol{\Theta}}(\gamma)-\boldsymbol{\Theta}_0}{\{(NT)^{-1}+(TB)^{-1}\}^{1/2}}
&=&\sqrt{\lambda_{NB}}\,\widehat{\mathbf{S}}(\gamma)^{-1}\mathbf{Z}_{NT}+\sqrt{1-\lambda_{NB}}\,\widehat{\mathbf{S}}(\gamma)^{-1}\mathbf{V}_{NTB}(\gamma)\\
&\eqqcolon&I_1+I_2.
\end{eqnarray*}
By Lemma~\ref{L3}(iii) and Assumption~\ref{Ass1}(i), $\widehat{\mathbf{S}}(\gamma)^{-1}\to_P\mathbf{S}^{-1}$. The joint limit in Lemma~\ref{L3}(iv) and Slutsky's theorem therefore give
$$ I_1+I_2\to_D\mathcal{N}\big(\mathbf{0},\mathbf{S}^{-1}\{\lambda\boldsymbol{\Omega}+(1-\lambda)\boldsymbol{\Psi}(\gamma)\}\mathbf{S}^{-1}\big). $$
\end{proof}

\medskip

\begin{proof}[Proof of Proposition \ref{P3.1}]
\item
By $\boldsymbol{\Sigma}_{\gamma}=\mathbf{S}^{-1}\{\lambda\boldsymbol{\Omega}+(1-\lambda)\boldsymbol{\Psi}(\gamma)\}\mathbf{S}^{-1}$ and \eqref{eq3.1}, we have
$$
\mathbf{e}_1^{\top}\boldsymbol{\Sigma}_{\gamma}\mathbf{e}_1=\mathbf{v}^{\top}\{\lambda\boldsymbol{\Omega}+(1-\lambda)\boldsymbol{\Psi}(\gamma)\}\mathbf{v}=\lambda\mathbf{v}^{\top}\boldsymbol{\Omega}\mathbf{v}+(1-\lambda)(\sigma_{ff}-2\gamma\sigma_{fh}+\gamma^2\sigma_{hh}).
$$
Hence, the claims follow from 
$$
\sigma_{ff}-2\gamma\sigma_{fh}+\gamma^2\sigma_{hh}=\sigma_{ff}-\sigma_{fh}^2/\sigma_{hh}+\sigma_{hh}(\gamma-\gamma_*)^2.
$$
\end{proof}

\medskip

\begin{proof}[Proof of Theorem \ref{Thm2}]
\item
\noindent (i). For $j=f,h$, write $\widetilde{\boldsymbol{\ell}}_j:=\boldsymbol{\ell}_j(\widetilde{\boldsymbol{\Theta}},\widetilde{\mathbf{v}})$ and $\boldsymbol{\ell}_{j,NT}:=\boldsymbol{\ell}_j(\boldsymbol{\Theta}_0,\mathbf{v}_{NT})$. By \eqref{eqA.3}, we have
$$
\widehat{\gamma} = \frac{\widetilde{\boldsymbol{\ell}}_h^{\top}\widehat{\mathbf{C}}_{\chi}\widetilde{\boldsymbol{\ell}}_f}{\widetilde{\boldsymbol{\ell}}_h^{\top}\widehat{\mathbf{C}}_{\chi}\widetilde{\boldsymbol{\ell}}_h}.
$$

By Theorem \ref{Thm1}, we have $\widetilde{\boldsymbol{\Theta}}-\boldsymbol{\Theta}_0=O_P\left(\{(NT)^{-1}+(TB)^{-1}\}^{1/2}\right)$, and by Lemma \ref{L3}(iii) and Assumption \ref{Ass1}(i),
\begin{equation}\label{eqA.9}
\widetilde{\mathbf{v}}-\mathbf{v}_{NT}=-\widehat{\mathbf{S}}(0)^{-1}\{\widehat{\mathbf{S}}(0)-\mathbf{S}_{NT}\}\mathbf{v}_{NT}=O_P((TB)^{-1/2})
\end{equation}
and $\mathbf{v}_{NT}\to_P\mathbf{v}$. Therefore, we have $\widetilde{\boldsymbol{\ell}}_j-\boldsymbol{\ell}_{j,NT}=o_P(1)$ and $\boldsymbol{\ell}_{j,NT}=O_P(1)$. In addition, by Lemma \ref{L2}(iii), we have
$$
\widetilde{\boldsymbol{\ell}}_h^{\top}\widehat{\mathbf{C}}_{\chi}\widetilde{\boldsymbol{\ell}}_j=\boldsymbol{\ell}_{h,NT}^{\top}\mathbf{C}_{\chi,NT}\boldsymbol{\ell}_{j,NT}+o_P(1).
$$

By Assumption \ref{Ass1}(iii) and $\mathbf{v}_{NT}\to_P\mathbf{v}$, $\widehat{\gamma}\to_P\sigma_{fh}/\sigma_{hh}=\gamma_*$.

\medskip

\noindent (ii). Put $\mathbf{A}_{NTB}:=(TB)^{-1}\sum_{t=1}^{T}\sum_{b=1}^{B}\{\mathbf{h}_{tb}(\boldsymbol{\Theta}_0)-\mathrm{E}^*\mathbf{h}_{tb}(\boldsymbol{\Theta}_0)\}$. Lemma~\ref{L3}(i)--(iii) and the affine dependence on $\gamma$ imply $\mathbf{A}_{NTB} = O_P((TB)^{-1/2})$ and
$$
\widehat{\mathbf{S}}(\widehat{\gamma})-\widehat{\mathbf{S}}(\gamma_*) = (\widehat{\gamma}-\gamma_*)O_P((TB)^{-1/2})=o_P((TB)^{-1/2}).
$$
Then, by Lemma~\ref{L3}(i),
\begin{eqnarray*}
\widehat{\boldsymbol{\Theta}}-\widehat{\boldsymbol{\Theta}}(\gamma_*)&=&-\widehat{\mathbf{S}}(\widehat{\gamma})^{-1}(\widehat{\gamma}-\gamma_*)\mathbf{A}_{NTB} +\{\widehat{\mathbf{S}}(\widehat{\gamma})^{-1}-\widehat{\mathbf{S}}(\gamma_*)^{-1}\}\widehat{\mathbf{S}}(\gamma_*)\{\widehat{\boldsymbol{\Theta}}(\gamma_*)-\boldsymbol{\Theta}_0\}\\
&=&o_P((TB)^{-1/2})+o_P(\{(NT)^{-1}+(TB)^{-1}\}^{1/2})\\
&=&o_P(\{(NT)^{-1}+(TB)^{-1}\}^{1/2}),
\end{eqnarray*}
which completes the proof.
\end{proof}

\medskip

\begin{proof}[Proof of Theorem \ref{Thm3}]
\item
By \eqref{eq2.6}, \eqref{eq3.2} and \eqref{eq3.3},
$$
\frac{1}{T}\sum_{t=1}^T\widehat{\mathbf{g}}_t=\sqrt{N}\{\widehat{\mathbf{q}}(\widehat{\gamma})-\widehat{\mathbf{S}}(\widehat{\gamma})\widehat{\boldsymbol{\Theta}}\}=\mathbf{0}.
$$
Hence the kernel sum in \eqref{eq3.4} equals the centered sum $Q_T(\widehat{\mathbf{g}},\widehat{\mathbf{g}})$ defined before Lemma \ref{L4}. By \eqref{eq3.3}, $\widehat{\mathbf{g}}_t=\mathbf{s}_t+\mathbf{d}_t+2\widehat{\boldsymbol{\varepsilon}}_t-\overline{\widehat{\boldsymbol{\varepsilon}}}$, where $\mathbf{d}_t:=\mathbf{s}_t(\widehat{\boldsymbol{\Theta}})-\mathbf{s}_t$ and $\widehat{\boldsymbol{\varepsilon}}_t:=\boldsymbol{\varepsilon}_t(\widehat{\boldsymbol{\Theta}},\widehat{\gamma})$. Since $Q_T$ removes the time average, we have
\begin{eqnarray}
\widehat{\mathbf{W}}-\overline{\widehat{\mathbf{V}}}&=&Q_T(\mathbf{s}+\mathbf{d},\mathbf{s}+\mathbf{d})+2\{Q_T(\mathbf{s}+\mathbf{d},\widehat{\boldsymbol{\varepsilon}})+Q_T(\mathbf{s}+\mathbf{d},\widehat{\boldsymbol{\varepsilon}})^{\top}\}\nonumber\\
&&+4\left\{Q_T(\widehat{\boldsymbol{\varepsilon}},\widehat{\boldsymbol{\varepsilon}})-\frac{1}{T}\sum_{t=1}^T\omega_t\widehat{\mathbf{V}}_t\right\}\nonumber\\
&&=: I_1+I_2+I_3. \label{eqA.10}
\end{eqnarray}
By the definition of $\widehat{\mathbf{W}}_+$ in Section \ref{Sec3.2}, it suffices to show that
\begin{equation}\label{eqA.11}
\lambda_{NB}\{\widehat{\mathbf{W}}-\overline{\widehat{\mathbf{V}}}\}\to_P\lambda\boldsymbol{\Omega},\qquad \lambda_{NB}\overline{\widehat{\mathbf{V}}}\to_P(1-\lambda)\boldsymbol{\Psi}(\gamma_*).
\end{equation}

Consider $I_1$. By Theorem \ref{Thm2}(ii) and $(NT\lambda_{NB})^{-1}=(NT)^{-1}+(TB)^{-1}$, we have $\widehat{\boldsymbol{\Theta}}-\boldsymbol{\Theta}_0=O_P((NT\lambda_{NB})^{-1/2})$. Since $\mathbf{d}_t=-N^{-1/2}\sum_{i=1}^N\widetilde{\mathbf{z}}_{it}\widetilde{\mathbf{z}}_{it}^{\top}(\widehat{\boldsymbol{\Theta}}-\boldsymbol{\Theta}_0)$, by using Cauchy--Schwarz inequality and Assumption \ref{Ass2}(iii), we have
\begin{equation}\label{eqA.12}
\frac{1}{T}\sum_{t=1}^T|\mathbf{d}_t|_2^2\leq N|\widehat{\boldsymbol{\Theta}}-\boldsymbol{\Theta}_0|_2^2\frac{1}{NT}\sum_{i=1}^N\sum_{t=1}^T|\widetilde{\mathbf{z}}_{it}|_2^4=O_P\left(\frac{1}{T\lambda_{NB}}\right).
\end{equation}
Hence, by Lemma \ref{L4}(i) and Assumption \ref{Ass2}(i)--(ii),
$$ \lambda_{NB}|I_1-Q_T(\mathbf{s},\mathbf{s})|_F\leq\lambda_{NB}\{2|Q_T(\mathbf{s},\mathbf{d})|_F+|Q_T(\mathbf{d},\mathbf{d})|_F\}=O_P\left(\frac{\ell\sqrt{\lambda_{NB}}}{\sqrt{T}}+\frac{\ell}{T}\right)=o_P(1). $$
By Assumption \ref{Ass1}(i), $\overline{\mathbf{s}}=T^{-1/2}\mathbf{Z}_{NT}=O_P(T^{-1/2})$. Since $\max_t\sum_{s=1}^T|K((t-s)/\ell)|=O(\ell)$ by Assumption \ref{Ass2}(i), expanding the centered product gives
\begin{eqnarray*}
&&\left|Q_T(\mathbf{s},\mathbf{s})-\frac{1}{T}\sum_{t=1}^T\sum_{s=1}^TK\left(\frac{t-s}{\ell}\right)\mathbf{s}_t\mathbf{s}_s^{\top}\right|_F\\
&\leq&O(\ell)|\overline{\mathbf{s}}|_2\left(\frac{2}{T}\sum_{t=1}^T|\mathbf{s}_t|_2+|\overline{\mathbf{s}}|_2\right)=O_P(\ell/\sqrt{T})=o_P(1).
\end{eqnarray*}
Thus $\lambda_{NB}I_1\to_P\lambda\boldsymbol{\Omega}$ by Assumption \ref{Ass2}(ii).

For $I_2$, take $\boldsymbol{\zeta}_{tb}=\boldsymbol{\zeta}_{tb}'=\boldsymbol{\chi}_{tb}$ in Lemma \ref{L4}, so that $\boldsymbol{\eta}_t=\sqrt{N}(\overline{\boldsymbol{\chi}}_t-\mathrm{E}^*\boldsymbol{\chi}_{t1})$ and $\widehat{\mathbf{C}}_t$ is $N/B$ times the within-date sample covariance of $\boldsymbol{\chi}_{tb}$. Let the $j$th row of $\widehat{\mathbf{L}}$ be $\{\boldsymbol{\ell}_f(\widehat{\boldsymbol{\Theta}},\mathbf{e}_j)-\widehat{\gamma}\boldsymbol{\ell}_h(\widehat{\boldsymbol{\Theta}},\mathbf{e}_j)\}^{\top}$, where $\mathbf{e}_j$ is the $j$th coordinate vector in $\mathbb{R}^r$. By \eqref{eqA.3}, the definitions in Section \ref{Sec3.2} and Theorem \ref{Thm2}(i)--(ii),
\begin{equation}\label{eqA.13}
\widehat{\boldsymbol{\varepsilon}}_t=\widehat{\mathbf{L}}\boldsymbol{\eta}_t,\qquad \widehat{\mathbf{V}}_t=\widehat{\mathbf{L}}\widehat{\mathbf{C}}_t\widehat{\mathbf{L}}^{\top}\quad \text{and} \quad \widehat{\mathbf{L}}\to_P\mathbf{L}_0:=(\mathbf{I}_r,-\gamma_*\mathbf{I}_r,\mathbf{0},\mathbf{0}).
\end{equation}
Write $Q_T(\mathbf{s}+\mathbf{d},\widehat{\boldsymbol{\varepsilon}})=\{Q_T(\mathbf{s},\boldsymbol{\eta})+Q_T(\mathbf{d},\boldsymbol{\eta})\}\widehat{\mathbf{L}}^{\top}$. By Lemma \ref{L4}(iii) for the first term and Lemma \ref{L4}(i)--(ii) and \eqref{eqA.12} for the second, we have
\begin{eqnarray*}
\lambda_{NB}|Q_T(\mathbf{s},\boldsymbol{\eta})|_F&=&O_P\left(\frac{\ell}{\sqrt{T}}\lambda_{NB}\sqrt{\frac{N}{B}}\right)=o_P(1),\\
\lambda_{NB}|Q_T(\mathbf{d},\boldsymbol{\eta})|_F&=&O_P\left(\frac{\ell}{\sqrt{T}}\sqrt{\lambda_{NB}\frac{N}{B}}\right)=o_P(1),
\end{eqnarray*}
where $\lambda_{NB}N/B=1-\lambda_{NB}$ and $\ell^2/T\to0$. Hence $\lambda_{NB}I_2=o_P(1)$.

For $I_3$, \eqref{eqA.13} and Lemma \ref{L4}(ii) give
$$ \lambda_{NB}|I_3|_F\leq4\lambda_{NB}|\widehat{\mathbf{L}}|_2^2\left|Q_T(\boldsymbol{\eta},\boldsymbol{\eta})-\frac{1}{T}\sum_{t=1}^T\omega_t\widehat{\mathbf{C}}_t\right|_F=O_P\left((1-\lambda_{NB})\sqrt{\frac{\ell}{T}}\right)=o_P(1). $$
Combining $I_1$, $I_2$ and $I_3$ gives the first limit in \eqref{eqA.11}. For the second, note that the upper-left $2r\times2r$ block of $\mathbf{C}_{\chi,NT}$ is $\boldsymbol{\Phi}_{NT}$. By \eqref{eqA.13}, Lemma \ref{L2}(iii), Assumption \ref{Ass1}(iii) and \eqref{eq3.1},
\begin{eqnarray*}
\lambda_{NB}\overline{\widehat{\mathbf{V}}}&=&(1-\lambda_{NB})\widehat{\mathbf{L}}\widehat{\mathbf{C}}_{\chi}\widehat{\mathbf{L}}^{\top}\\
&=&(1-\lambda_{NB})\mathbf{L}_0\mathbf{C}_{\chi,NT}\mathbf{L}_0^{\top}+o_P(1)\to_P(1-\lambda)\boldsymbol{\Psi}(\gamma_*).
\end{eqnarray*}
Here the first equality uses $T^{-1}\sum_{t=1}^T\widehat{\mathbf{C}}_t=(N/B)\widehat{\mathbf{C}}_{\chi}$.

Since $\lambda\boldsymbol{\Omega}$ is positive semidefinite and $\Pi_+$ is continuous and positively homogeneous, \eqref{eqA.11} gives
$$ \lambda_{NB}\widehat{\mathbf{W}}_{+}=\Pi_+\left(\lambda_{NB}\{\widehat{\mathbf{W}}-\overline{\widehat{\mathbf{V}}}\}\right)+\lambda_{NB}\overline{\widehat{\mathbf{V}}}\to_P\lambda\boldsymbol{\Omega}+(1-\lambda)\boldsymbol{\Psi}(\gamma_*), $$
which completes the proof.
\end{proof}

\medskip

\begin{proof}[Proof of Theorem \ref{Thm4}]
\item
\noindent (i). By using Lemma \ref{L5}(iv), we have
\begin{eqnarray*}
\frac{\widehat{H}(\widehat{\gamma}-\gamma_{NT}^{o})}{\{(NT)^{-1}+(TB)^{-1}\}^{1/2}}&=&\sqrt{\lambda_{NB}}\,\mathbf{c}_{\Theta,NT}^{\top}\mathbf{Z}_{NT}+\sqrt{1-\lambda_{NB}}\,W_{NTB}\\
&&+\frac{R_{NTB}}{\{(NT)^{-1}+(TB)^{-1}\}^{1/2}}\\
&=:& I_1+I_2+I_3.
\end{eqnarray*}
For $I_1$ and $I_2$, by using Lemma \ref{L6}(i), Assumption \ref{Ass3}(ii) and $\lambda_{NB}\to\lambda$, we have
$$
I_1+I_2\to_D\mathcal{N}\big(0,\lambda\mathbf{c}_\Theta^{\top}\boldsymbol{\Omega}\mathbf{c}_\Theta+(1-\lambda)\tau_0^2\big).
$$
For $I_3$, by the proof of Lemma \ref{L5}(iv), we have
$$ I_3=\frac{O_P((NT)^{-1}+(TB)^{-1})}{\{(NT)^{-1}+(TB)^{-1}\}^{1/2}}=O_P(\{(NT)^{-1}+(TB)^{-1}\}^{1/2})=o_P(1).
$$

Since $\widehat{H}\to_P\sigma_{hh}>0$ by Lemma \ref{L5}(v), Slutsky's theorem gives
\begin{equation}\label{eqA.14}
\frac{\widehat{\gamma}-\gamma_{NT}^{o}}{\{(NT)^{-1}+(TB)^{-1}\}^{1/2}}\to_D\mathcal{N}(0,\sigma_\gamma^2).
\end{equation}

\medskip

\noindent (ii). By \eqref{eq3.7}, we have
$$ \widehat{H}^2\widehat{\sigma}_\gamma^2=\widehat{\mathbf{c}}_{\Theta}^{\top}(\lambda_{NB}\widehat{\boldsymbol{\Omega}}_{\mathrm{pan}})\widehat{\mathbf{c}}_{\Theta}+(1-\lambda_{NB})\widehat{\tau}_{NTB}^2 =: J_1+J_2. $$

Consider $J_1$. By the proof of Theorem \ref{Thm3}, we have $\lambda_{NB}\widehat{\boldsymbol{\Omega}}_{\mathrm{pan}}\to_P\lambda\boldsymbol{\Omega}$. By Lemma \ref{L6}(ii) and Assumption~\ref{Ass3}(ii), $\widehat{\mathbf{c}}_{\Theta}=\mathbf{c}_{\Theta,NT}+o_P(1)\to_P\mathbf{c}_\Theta$. It follows that
$$ J_1\to_P\lambda\mathbf{c}_\Theta^{\top}\boldsymbol{\Omega}\mathbf{c}_\Theta. $$

For $J_2$, by the definition of $\widehat{\tau}_{NTB}^2$ in Appendix~\ref{AP.A1.weight}, Lemma~\ref{L6}(ii) and Assumption~\ref{Ass3}(ii), we have
$$ J_2=(1-\lambda_{NB})\widehat{\tau}_{NTB}^2=(1-\lambda_{NB})\{\tau_{NTB}^2+o_P(1)\}\to_P(1-\lambda)\tau_0^2. $$

Combining these limits with $\widehat{H}\to_P\sigma_{hh}>0$ from Lemma~\ref{L5}(v), we have
$$ \widehat{\sigma}_\gamma^2=\frac{J_1+J_2}{\widehat{H}^2}\to_P\frac{\lambda\mathbf{c}_\Theta^{\top}\boldsymbol{\Omega}\mathbf{c}_\Theta+(1-\lambda)\tau_0^2}{\sigma_{hh}^2}=\sigma_\gamma^2. $$
This completes the proof.
\end{proof}

\medskip

\begin{proof}[Proof of Proposition \ref{P4.1}]
\item
\noindent (i). Let $s_{NTB}:=\{(NT)^{-1}+(TB)^{-1}\}^{1/2}$. By Lemma~\ref{L2.1}(ii) and the definition of $\mathbf{U}_{NTB}$ in Lemma~\ref{L7}, we have
$$
s_{NTB}^{-1}\widehat{\mathbf{S}}(\boldsymbol{\gamma})\{\widehat{\boldsymbol{\Theta}}(\boldsymbol{\gamma})-\boldsymbol{\Theta}_0\}=\sqrt{\lambda_{NB}}\,\mathbf{Z}_{NT}+\sqrt{1-\lambda_{NB}}\,\mathbf{A}_{\boldsymbol{\gamma}}\mathbf{U}_{NTB}.
$$
By Lemma~\ref{L7}(ii), Assumption~\ref{Ass1}(i) and Slutsky's theorem, the right-hand side converges in distribution to $\mathcal{N}(\mathbf{0},\lambda\boldsymbol{\Omega}+(1-\lambda)\boldsymbol{\Psi}(\boldsymbol{\gamma}))$ and $\widehat{\mathbf{S}}(\boldsymbol{\gamma})\to_P\mathbf{S}\succ0$, yielding the fixed-weight limit. Since $\mathbf{H}\succ0$ and $\mathbf{H}\boldsymbol{\gamma}_*=\mathbf{c}$, completing the square gives
$$
\mathbf{v}^{\top}\boldsymbol{\Psi}(\boldsymbol{\gamma})\mathbf{v} =\sigma_{ff}-\mathbf{c}^{\top}\mathbf{H}^{-1}\mathbf{c}+(\boldsymbol{\gamma}-\boldsymbol{\gamma}_*)^{\top}\mathbf{H}(\boldsymbol{\gamma}-\boldsymbol{\gamma}_*),
$$
which uniquely minimizes $\mathbf{v}^{\top}\boldsymbol{\Psi}(\boldsymbol{\gamma})\mathbf{v}$ at $\boldsymbol{\gamma}_*$ and yields the stated variance identity.

\medskip

\noindent (ii). By Lemma~\ref{L7}(i) and $\mathbf{H}\succ0$, $\widehat{\mathbf{H}}$ is invertible with probability tending to one, so $\widehat{\boldsymbol{\gamma}}=\widehat{\mathbf{H}}^{-1}\widehat{\mathbf{c}}\to_P\boldsymbol{\gamma}_*$. Since the score identity in part (i) is affine in $\boldsymbol{\gamma}$, evaluating it at $\widehat{\boldsymbol{\gamma}}$ adds $\sqrt{1-\lambda_{NB}}\,(\mathbf{A}_{\widehat{\boldsymbol{\gamma}}}-\mathbf{A}_{\boldsymbol{\gamma}_*})\mathbf{U}_{NTB}=o_P(1)$ because $\mathbf{U}_{NTB}=O_P(1)$ by Lemma~\ref{L7}(ii). The same lemma gives $\widehat{\mathbf{S}}(\widehat{\boldsymbol{\gamma}})\to_P\mathbf{S}$, establishing part (ii).

\medskip

\noindent (iii). With the enlarged $\boldsymbol{\chi}_{tb}$ from the proof of Lemma~\ref{L7}(i), \eqref{eqA.1} gives $\mathbf{f}_{tb}(\widehat{\boldsymbol{\Theta}})-\mathbf{H}_{tb}(\widehat{\boldsymbol{\Theta}})\widehat{\boldsymbol{\gamma}}=\widehat{\mathbf{L}}\boldsymbol{\chi}_{tb}$, where $\widehat{\mathbf{L}}\to_P\mathbf{L}_0:=(\mathbf{A}_{\boldsymbol{\gamma}_*},\mathbf{0})$ by part (ii). Applying Lemma~\ref{L2.1}(ii) to each proxy verifies \eqref{eq3.3}, so the decomposition \eqref{eqA.10} holds. Since $|\boldsymbol{\chi}_{tb}|_2\leq C|\Delta\mathbf{w}_{tb}|_2^2$ and $\widehat{\boldsymbol{\Theta}}-\boldsymbol{\Theta}_0=O_P((NT\lambda_{NB})^{-1/2})$, the proof of Theorem~\ref{Thm3} applies verbatim to yield $\lambda_{NB}(\widehat{\mathbf{W}}-\overline{\widehat{\mathbf{V}}})\to_P\lambda\boldsymbol{\Omega}$ and $\lambda_{NB}\overline{\widehat{\mathbf{V}}}=(1-\lambda_{NB})\widehat{\mathbf{L}}\widehat{\mathbf{C}}_{\chi}\widehat{\mathbf{L}}^{\top}\to_P(1-\lambda)\boldsymbol{\Psi}(\boldsymbol{\gamma}_*)$. We then complete the proof.
\end{proof}

\medskip

\begin{proof}[Proof of Corollary \ref{C4.1}]
\item
By Assumption~\ref{Ass1}(i) and (iii), $\mathbf{v}_{NT}\to_P\mathbf{v}$, and Lemma~\ref{L7}(i), we have $\mathbf{H}_{NT}\to_P\mathbf{H}\succ0$, $\widehat{\mathbf{H}}\to_P\mathbf{H}$, and $\boldsymbol{\gamma}_{NT}^{o}\to_P\boldsymbol{\gamma}_*$. Hence both $\mathbf{H}_{NT}$ and $\widehat{\mathbf{H}}$ are invertible with probability tending to one, and $\mathcal{M}_{NT}(\boldsymbol{\Theta}_0,\mathbf{v}_{NT},\boldsymbol{\gamma}_{NT}^{o})=\widehat{\mathcal{M}}_{NT}(\widetilde{\boldsymbol{\Theta}},\widetilde{\mathbf{v}},\widehat{\boldsymbol{\gamma}})=0$.

With the enlarged vector $\boldsymbol{\chi}_{tb}$ from the proof of Lemma~\ref{L7}(i), the projected rectangle moments in $\mathcal{M}_{NT}$ and $\widehat{\mathcal{M}}_{NT}$ remain fixed-dimensional polynomial linear combinations of $\boldsymbol{\chi}_{tb}$. Under Assumption~\ref{Ass3}(i), Lemma~\ref{L2}(iii)--(iv) yields the uniform gradient and Hessian bounds of Lemma~\ref{L5}(i)--(ii), and hence $\mathbf{c}_{v,NT}=O_P(1)$. Expanding $\widehat{\mathcal{M}}_{NT}(\widetilde{\boldsymbol{\Theta}},\widetilde{\mathbf{v}},\boldsymbol{\gamma}_{NT}^{o})=\mathbf{u}^{\top}\widehat{\mathbf{H}}(\widehat{\boldsymbol{\gamma}}-\boldsymbol{\gamma}_{NT}^{o})$ around $(\boldsymbol{\Theta}_0,\mathbf{v}_{NT})$ exactly as in Lemma~\ref{L5}(iv) gives
$$ \mathbf{u}^{\top}\widehat{\mathbf{H}}(\widehat{\boldsymbol{\gamma}}-\boldsymbol{\gamma}_{NT}^{o})=\frac{\mathbf{c}_{\Theta,NT}^{\top}\mathbf{Z}_{NT}}{\sqrt{NT}}+\frac{W_{NTB}}{\sqrt{TB}}+O_P(s_{NTB}^2), $$
where $s_{NTB}:=\{(NT)^{-1}+(TB)^{-1}\}^{1/2}$ and $W_{NTB}:=\sqrt{B/T}\sum_{t=1}^T(\overline{L}_t^{o}-\mathrm{E}^*\overline{L}_t^{o})$. Verifying the conditional Lyapunov condition via Lemma~\ref{L1}, Lemma~\ref{L2}(i) and Assumption~\ref{Ass3}(i) and arguing as in Lemma~\ref{L6}(i) gives $s_{NTB}^{-1}\mathbf{u}^{\top}\widehat{\mathbf{H}}(\widehat{\boldsymbol{\gamma}}-\boldsymbol{\gamma}_{NT}^{o})\to_D\mathcal{N}\big(0,\lambda\mathbf{c}_\Theta^{\top}\boldsymbol{\Omega}\mathbf{c}_\Theta+(1-\lambda)\tau_0^2\big)$.

Applying the same expansion with each coordinate vector $\mathbf{e}_k\in\mathbb{R}^M$ in place of $\mathbf{u}$ shows $\widehat{\mathbf{H}}(\widehat{\boldsymbol{\gamma}}-\boldsymbol{\gamma}_{NT}^{o})=O_P(s_{NTB})$. Since $\widehat{\mathbf{u}}:=\widehat{\mathbf{H}}^{-1}\mathbf{l}\to_P\mathbf{u}$ and $\mathbf{l}^{\top}=\widehat{\mathbf{u}}^{\top}\widehat{\mathbf{H}}$ on the event that $\widehat{\mathbf{H}}$ is invertible,
$$ s_{NTB}^{-1}|(\mathbf{l}^{\top}-\mathbf{u}^{\top}\widehat{\mathbf{H}})(\widehat{\boldsymbol{\gamma}}-\boldsymbol{\gamma}_{NT}^{o})|\leq|\widehat{\mathbf{u}}-\mathbf{u}|_2\,s_{NTB}^{-1}|\widehat{\mathbf{H}}(\widehat{\boldsymbol{\gamma}}-\boldsymbol{\gamma}_{NT}^{o})|_2=o_P(1), $$
which yields the limiting distribution of $s_{NTB}^{-1}\mathbf{l}^{\top}(\widehat{\boldsymbol{\gamma}}-\boldsymbol{\gamma}_{NT}^{o})$.

For variance consistency, the uniform gradient bounds and consistency of $(\widetilde{\boldsymbol{\Theta}},\widetilde{\mathbf{v}},\widehat{\boldsymbol{\gamma}},\widehat{\mathbf{u}})$ imply
$$ \epsilon_{NTB}:=|\widetilde{\boldsymbol{\Theta}}-\boldsymbol{\Theta}_0|_2+|\widetilde{\mathbf{v}}-\mathbf{v}_{NT}|_2+|\widehat{\boldsymbol{\gamma}}-\boldsymbol{\gamma}_{NT}^{o}|_2+|\widehat{\mathbf{u}}-\mathbf{u}|_2+|\widehat{\mathbf{c}}_\Theta-\mathbf{c}_{\Theta,NT}|_2+|\widehat{\mathbf{c}}_v-\mathbf{c}_{v,NT}|_2=o_P(1). $$
Applying the $J_1+J_2$ decomposition and the disjoint-pair bound \eqref{eqA.21} from the proof of Lemma~\ref{L6}(ii) gives $\widehat{\tau}_{NTB}^2-\tau_{NTB}^2=o_P(1)$. Combining this with $\lambda_{NB}\widehat{\boldsymbol{\Omega}}_{\mathrm{pan}}\to_P\lambda\boldsymbol{\Omega}$ from the proof of Proposition~\ref{P4.1}(iii) and Assumption~\ref{Ass3}(ii) completes the proof.
\end{proof}

\medskip

\begin{proof}[Proof of Proposition \ref{P4.2}]
\item
By Lemma~\ref{L2.1}(ii) and Lemma~\ref{L8}(i),
$$ \sqrt{NT\lambda_{NT}^\pi}\,\widehat{\mathbf{S}}^\pi(\gamma)\{\widehat{\boldsymbol{\Theta}}^\pi(\gamma)-\boldsymbol{\Theta}_0\}=\sqrt{\lambda_{NT}^\pi}\,\mathbf{Z}_{NT}+\sqrt{\frac{\lambda_{NT}^\pi}{T}}\sum_{t=1}^T\boldsymbol{\varepsilon}_t^\pi=:I_1+I_2, $$
with $\boldsymbol{\varepsilon}_t^\pi$ evaluated at $(\boldsymbol{\Theta}_0,\gamma)$. By Assumption~\ref{Ass1}(i), $I_1\to_D\mathcal{N}(\mathbf{0},\lambda_\pi\boldsymbol{\Omega})$ and $I_1$ is $\mathcal{F}_{NT}$-measurable. By Lemma~\ref{L8}(ii), $\phi_{NT}^\pi(\mathbf{u}):=\mathrm{E}^*e^{\mathrm{i}\mathbf{u}^{\top}I_2}\to_P\phi^\pi(\mathbf{u}):=e^{-\mathbf{u}^{\top}\boldsymbol{\Psi}_\pi(\gamma)\mathbf{u}/2}$ for every $\mathbf{u}\in\mathbb{R}^r$. Dominated convergence gives $\mathrm{E}|\phi_{NT}^\pi(\mathbf{u})-\phi^\pi(\mathbf{u})|\to0$, so
$$ \mathrm{E} e^{\mathrm{i}\mathbf{u}^{\top}(I_1+I_2)}=\phi^\pi(\mathbf{u})\mathrm{E} e^{\mathrm{i}\mathbf{u}^{\top}I_1}+o(1)\to\exp\big\{-\tfrac{1}{2}\mathbf{u}^{\top}(\lambda_\pi\boldsymbol{\Omega}+\boldsymbol{\Psi}_\pi(\gamma))\mathbf{u}\big\}. $$
Since $\widehat{\mathbf{S}}^\pi(\gamma)\to_P\mathbf{S}$ by Lemma~\ref{L8}(i) and Assumption~\ref{Ass1}(i), Lévy's continuity theorem and Slutsky's theorem yield the first claim.

For the second claim, the estimating equation implies $T^{-1}\sum_{t=1}^T\widehat{\mathbf{g}}_t^\pi=\mathbf{0}$, so the kernel sum in \eqref{eq3.4} equals $Q_T(\widehat{\mathbf{g}}^\pi,\widehat{\mathbf{g}}^\pi)$. Since $\widehat{\boldsymbol{\Theta}}^\pi(\gamma)-\boldsymbol{\Theta}_0=O_P((NT\lambda_{NT}^\pi)^{-1/2})$, Lemma~\ref{L8}(iii) gives $\lambda_{NT}^\pi(\widehat{\mathbf{W}}^\pi-\overline{\widehat{\mathbf{V}}^\pi})\to_P\lambda_\pi\boldsymbol{\Omega}$ and $\lambda_{NT}^\pi\overline{\widehat{\mathbf{V}}^\pi}\to_P\boldsymbol{\Psi}_\pi(\gamma)$, where $\overline{\widehat{\mathbf{V}}^\pi}:=T^{-1}\sum_{t=1}^T\widehat{\mathbf{V}}_t^\pi$. Continuity and positive homogeneity of $\Pi_+$ complete the proof.
\end{proof}

\section{Preliminary Lemmas}\label{AP.A3}

\begin{lemma}\label{L1}
Under the validation design in Section~\ref{Sec2.2}, for any $q\geq1$,
$$
T^{-1}\sum_{t=1}^T\mathrm{E}^*|\Delta\mathbf{w}_{t1}|_2^q\leq 4^q(NT)^{-1}\sum_{i=1}^N\sum_{t=1}^T|\widetilde{\mathbf{w}}_{it}|_2^q.
$$
\end{lemma}

\medskip

\begin{proof}[Proof of Lemma \ref{L1}]
\item
Since $\Delta\mathbf{w}_{ij,ts}=\widetilde{\mathbf{w}}_{it}-\widetilde{\mathbf{w}}_{is}-\widetilde{\mathbf{w}}_{jt}+\widetilde{\mathbf{w}}_{js}$, we have 
$$
|\Delta\mathbf{w}_{ij,ts}|_2^{q}\leq4^{q-1}(|\widetilde{\mathbf{w}}_{it}|_2^{q}+|\widetilde{\mathbf{w}}_{is}|_2^{q}+|\widetilde{\mathbf{w}}_{jt}|_2^{q}+|\widetilde{\mathbf{w}}_{js}|_2^{q}).
$$
By the preceding inequality, the uniform distribution of $R_{t1}$ on $\mathcal{R}_t$, and symmetry in $i$ and $j$, we have
\begin{eqnarray*}
	\frac{1}{T}\sum_{t=1}^T\mathrm{E}^*|\Delta\mathbf{w}_{t1}|_2^q
	&\leq& \frac{2\cdot4^{q-1}}{TN(N-1)(T-1)}\sum_{t=1}^T\sum_{(i,j,s)\in\mathcal{R}_t}\left(|\widetilde{\mathbf{w}}_{it}|_2^q+|\widetilde{\mathbf{w}}_{is}|_2^q\right)\\
	&=& \frac{2\cdot4^{q-1}}{TN(T-1)}\sum_{i=1}^N\left\{(T-1)\sum_{t=1}^T|\widetilde{\mathbf{w}}_{it}|_2^q+\sum_{s=1}^T|\widetilde{\mathbf{w}}_{is}|_2^q\sum_{t\ne s}1\right\}\\
	&=& \frac{4^q}{NT}\sum_{i=1}^N\sum_{t=1}^T|\widetilde{\mathbf{w}}_{it}|_2^q,
\end{eqnarray*}
where the first equality follows by summing over $j\ne i$ and reversing the order of summation over $t$ and $s$ in the second term.
\end{proof}

\medskip

Conditional on $\mathcal{F}_{NT}$, the draws $\{R_{tb}\}$ are independent and $R_{t1},\ldots,R_{tB}$ are uniformly distributed on $\mathcal{R}_t$. Let $g_t$ be an $\mathcal{F}_{NT}$-measurable symmetric function on $\mathcal{R}_t\times\mathcal{R}_t$ with values in a Euclidean space, and let $U_t:=\frac{2}{B(B-1)}\sum_{1\leq b<c\leq B}g_t(R_{tb},R_{tc})$.

\medskip

\begin{lemma}\label{L2}
Under the validation design in Section~\ref{Sec2.2} and Assumption~\ref{Ass1}(ii), the following results hold.
\begin{itemize}
\item [(i)] for every $q\geq2$, $\mathrm{E}^*|U_t-\mathrm{E}^*U_t|_2^{q}\leq C_qB^{-q/2}\mathrm{E}^*|g_t(R_{t1},R_{t2})|_2^{q}$;

\item [(ii)] The sample averages satisfy
\begin{eqnarray*}
\frac{1}{TB}\sum_{t=1}^T\sum_{b=1}^B(\boldsymbol{\chi}_{tb}-\mathrm{E}^*\boldsymbol{\chi}_{tb})&=&O_P((TB)^{-1/2}),\\
\frac{1}{TB}\sum_{t=1}^T\sum_{b=1}^B|\Delta\mathbf{w}_{tb}|_2^4&=&O_P(1).
\end{eqnarray*}

\item [(iii)] $\widehat{\mathbf{C}}_{\chi}-\mathbf{C}_{\chi,NT}\to_P\mathbf{0}$ and $\mathbf{C}_{\chi,NT}=O_P(1)$;

\item [(iv)] if $(NT)^{-1}\sum_{i=1}^N\sum_{t=1}^T|\widetilde{\mathbf{w}}_{it}|_2^{8}=O_P(1)$, then $\widehat{\mathbf{C}}_{\chi}-\mathbf{C}_{\chi,NT}=O_P((TB)^{-1/2})$.
\end{itemize}
\end{lemma}

\medskip

\begin{proof}[Proof of Lemma \ref{L2}]
\item
\noindent (i). Let $m:=\lfloor B/2\rfloor$ and, for a permutation $\varsigma$ of $\{1,\ldots,B\}$, define 
$$
U_t^{\varsigma}:=m^{-1}\sum_{k=1}^mg_t(R_{t\varsigma(2k-1)}, R_{t\varsigma(2k)}),
$$
which is an average of $m$ terms that are independent and identically distributed conditional on $\mathcal{F}_{NT}$. Since $U_t$ is the average of $U_t^{\varsigma}$ over all permutations \citep[Section 5]{hoeffding1963probability}, Jensen's and Rosenthal's inequalities give
$$ \mathrm{E}^*|U_t-\mathrm{E}^*U_t|_2^{q}\leq\mathrm{E}^*|U_t^{\varsigma}-\mathrm{E}^*U_t^{\varsigma}|_2^{q}\leq C_qm^{-q/2}\mathrm{E}^*|g_t(R_{t1},R_{t2})|_2^{q}, $$
and $m\geq B/3$.

\medskip

\noindent (ii). By conditional independence, \eqref{eqA.2}, Lemma \ref{L1} and Assumption \ref{Ass1}(ii), we have
\begin{eqnarray*}
&&\mathrm{E}^*\left|\frac{1}{TB}\sum_{t=1}^T\sum_{b=1}^B(\boldsymbol{\chi}_{tb}-\mathrm{E}^*\boldsymbol{\chi}_{tb})\right|_2^2\leq\frac{1}{TB}\cdot\frac{1}{T}\sum_{t=1}^T\mathrm{E}^*|\boldsymbol{\chi}_{t1}|_2^2\\
&\leq&\frac{C}{TB}\cdot\frac{1}{T}\sum_{t=1}^T\mathrm{E}^*|\Delta\mathbf{w}_{t1}|_2^4=O_P((TB)^{-1}),
\end{eqnarray*}
and $\mathrm{E}^*\{(TB)^{-1}\sum_{t=1}^T\sum_{b=1}^B|\Delta\mathbf{w}_{tb}|_2^4\}=T^{-1}\sum_{t=1}^T\mathrm{E}^*|\Delta\mathbf{w}_{t1}|_2^4=O_P(1)$.

\medskip

\noindent (iii). Let $\mathbf{X}_t:=(B-1)^{-1}\sum_{b=1}^B(\boldsymbol{\chi}_{tb}-\overline{\boldsymbol{\chi}}_t)(\boldsymbol{\chi}_{tb}-\overline{\boldsymbol{\chi}}_t)^{\top}$, so that $\widehat{\mathbf{C}}_{\chi}=T^{-1}\sum_{t=1}^T\mathbf{X}_t$. Then
\begin{equation}\label{eqA.15}
\mathbf{X}_t=\frac{2}{B(B-1)}\sum_{1\leq b<c\leq B}\frac{1}{2}(\boldsymbol{\chi}_{tb}-\boldsymbol{\chi}_{tc})(\boldsymbol{\chi}_{tb}-\boldsymbol{\chi}_{tc})^{\top},\qquad \mathrm{E}^*\mathbf{X}_t=\mathrm{Var}^*(\boldsymbol{\chi}_{t1}),
\end{equation}
and the $\mathbf{X}_t$ are independent across $t$ conditional on $\mathcal{F}_{NT}$. Let $q:=1+\delta/2$, where $\delta\leq2$ without loss of generality. By Minkowski's inequality and \eqref{eqA.2}, $\mathrm{E}^*|\mathbf{X}_t|_F^{q}\leq C\mathrm{E}^*|\boldsymbol{\chi}_{t1}|_2^{2q}\leq C\mathrm{E}^*|\Delta\mathbf{w}_{t1}|_2^{4+2\delta}$. The inequality of \cite{vonbahr1965inequalities}, applied to each entry, Lemma \ref{L1} and Assumption \ref{Ass1}(ii) then give
$$ \mathrm{E}^*|\widehat{\mathbf{C}}_{\chi}-\mathbf{C}_{\chi,NT}|_F^{q}\leq\frac{C}{T^{q}}\sum_{t=1}^T\mathrm{E}^*|\mathbf{X}_t-\mathrm{E}^*\mathbf{X}_t|_F^{q}\leq\frac{C}{T^{q-1}}\cdot\frac{1}{T}\sum_{t=1}^T\mathrm{E}^*|\Delta\mathbf{w}_{t1}|_2^{4+2\delta}=O_P(T^{-\delta/2}). $$
Moreover, $|\mathbf{C}_{\chi,NT}|_F\leq T^{-1}\sum_{t=1}^T\mathrm{E}^*|\boldsymbol{\chi}_{t1}|_2^2=O_P(1)$.

\medskip

\noindent (iv). By \eqref{eqA.15}, Lemma \ref{L2}(i) with $q=2$ and \eqref{eqA.2},
$$ \mathrm{E}^*|\mathbf{X}_t-\mathrm{E}^*\mathbf{X}_t|_F^2\leq\frac{C}{B}\mathrm{E}^*|\boldsymbol{\chi}_{t1}|_2^4\leq\frac{C}{B}\mathrm{E}^*|\Delta\mathbf{w}_{t1}|_2^{8}, $$
so that
$$
\mathrm{E}^*|\widehat{\mathbf{C}}_{\chi}-\mathbf{C}_{\chi,NT}|_F^2=\frac{1}{T^2}\sum_{t=1}^T\mathrm{E}^*|\mathbf{X}_t-\mathrm{E}^*\mathbf{X}_t|_F^2\leq\frac{C}{TB}\cdot\frac{1}{T}\sum_{t=1}^T\mathrm{E}^*|\Delta\mathbf{w}_{t1}|_2^{8}=O_P((TB)^{-1}).
$$
\end{proof}

\medskip

\begin{lemma}\label{L3}
For a fixed $\gamma\in\mathbb{R}$, let $\boldsymbol{\eta}_{tb}(\gamma):=\mathbf{f}_{tb}-\gamma\mathbf{h}_{tb}$, $\boldsymbol{\xi}_{tb}(\gamma):=\boldsymbol{\eta}_{tb}(\gamma)-\mathrm{E}^*\boldsymbol{\eta}_{tb}(\gamma)$ and $\mathbf{V}_{NTB}(\gamma):=(TB)^{-1/2}\sum_{t=1}^T\sum_{b=1}^B\boldsymbol{\xi}_{tb}(\gamma)$. Under the validation design in Section~\ref{Sec2.2} and Assumption~\ref{Ass1}, the following results hold.
\begin{itemize}
\item [(i)] $\widehat{\mathbf{q}}(\gamma)-\widehat{\mathbf{S}}(\gamma)\boldsymbol{\Theta}_0=(NT)^{-1}\sum_{i=1}^N\sum_{t=1}^T\widetilde{\mathbf{z}}_{it}\widetilde{u}_{it}+(TB)^{-1}\sum_{t=1}^T\sum_{b=1}^B\boldsymbol{\xi}_{tb}(\gamma)$.

\item [(ii)] Let $\mathbf{A}_\gamma:=(\mathbf{I}_r,-\gamma\mathbf{I}_r)$. Then
$$ \mathrm{Var}^*\{\mathbf{V}_{NTB}(\gamma)\}=\mathbf{D}_{NT}(\gamma):=\mathbf{A}_\gamma\boldsymbol{\Phi}_{NT}\mathbf{A}_\gamma^{\top}\to_P\boldsymbol{\Psi}(\gamma). $$

\item [(iii)] $\widehat{\mathbf{S}}(\gamma)-\mathbf{S}_{NT}=\frac{1}{TB}\sum_{t=1}^{T}\sum_{b=1}^{B}\{\mathbf{J}_{tb}(\gamma)-\mathrm{E}^*\mathbf{J}_{tb}(\gamma)\}=O_P((TB)^{-1/2})$ and
$$
\frac{1}{T}\sum_{t=1}^{T} \mathrm{E}^*\{|\boldsymbol{\xi}_{t1}(\gamma)|_2^{2+\delta}+|\mathbf{J}_{t1}(\gamma)|_F^2\}=O_P(1),
$$
where $\mathbf{J}_{tb}(\gamma):=\mathbf{M}_{tb}-\gamma\mathbf{M}_{tb}^{a}$.

\item [(iv)] For every $\mathbf{u}_2\in\mathbb{R}^r$,
\begin{equation}\label{eqA.16}
\mathrm{E}^*e^{\mathrm{i}\mathbf{u}_2^{\top}\mathbf{V}_{NTB}(\gamma)}\to_P e^{-\mathbf{u}_2^{\top}\boldsymbol{\Psi}(\gamma)\mathbf{u}_2/2}
\end{equation}
and
$$
\begin{pmatrix}\mathbf{Z}_{NT}\\\mathbf{V}_{NTB}(\gamma)\end{pmatrix}\to_D\mathcal{N}\left(\mathbf{0},\begin{pmatrix}\boldsymbol{\Omega}&\mathbf{0}\\\mathbf{0}&\boldsymbol{\Psi}(\gamma)\end{pmatrix}\right).
$$
\end{itemize}
\end{lemma}

\medskip

\begin{proof}[Proof of Lemma \ref{L3}]
\item
\noindent (i). Write $\widehat{\mathbf{U}}(\gamma):=\widehat{\mathbf{q}}(\gamma)-\widehat{\mathbf{S}}(\gamma)\boldsymbol{\Theta}_0$. By \eqref{eq3.2}, the full-panel component is $\mathcal{F}_{NT}$-measurable, so
$$ \widehat{\mathbf{U}}(\gamma)-\mathrm{E}^*\widehat{\mathbf{U}}(\gamma)=\frac{1}{TB}\sum_{t=1}^T\sum_{b=1}^B\boldsymbol{\xi}_{tb}(\gamma). $$
By Lemma~\ref{L2.1}(ii), $\mathrm{E}^*\widehat{m}_{\mathrm{val}}(\mathbf{v},\mathbf{w})=m_{NT}(\mathbf{v},\mathbf{w})$, so each correction in braces in \eqref{eq2.4} has conditional mean zero. Consequently, $\mathrm{E}^*\widehat{\mathbf{q}}(\gamma)=\mathbf{q}_{NT}$ and $\mathrm{E}^*\widehat{\mathbf{S}}(\gamma)=\mathbf{S}_{NT}$, which yield
$$
\mathrm{E}^*\widehat{\mathbf{U}}(\gamma)=\mathbf{q}_{NT}-\mathbf{S}_{NT}\boldsymbol{\Theta}_0
=\frac{1}{NT}\sum_{i=1}^{N}\sum_{t=1}^{T}\widetilde{\mathbf{z}}_{it}(\widetilde{y}_{it}-\widetilde{\mathbf{z}}_{it}^{\top}\boldsymbol{\Theta}_0)
=\frac{1}{NT}\sum_{i=1}^{N}\sum_{t=1}^{T}\widetilde{\mathbf{z}}_{it}\widetilde{u}_{it}.
$$
The last equality uses the within-transformed model $\widetilde{y}_{it}=\widetilde{\mathbf{z}}_{it}^{\top}\boldsymbol{\Theta}_0+\widetilde{u}_{it}$.

\medskip

\noindent (ii). Since $\boldsymbol{\eta}_{tb}(\gamma)=\mathbf{A}_\gamma\boldsymbol{\varphi}_{tb}$, conditional independence of the validation draws gives
$$ \mathrm{Var}^*\{\mathbf{V}_{NTB}(\gamma)\}=\mathbf{A}_\gamma\left\{\frac{1}{T}\sum_{t=1}^T\mathrm{Var}^*(\boldsymbol{\varphi}_{t1})\right\}\mathbf{A}_\gamma^{\top}=\mathbf{A}_\gamma\boldsymbol{\Phi}_{NT}\mathbf{A}_\gamma^{\top}\to_P\boldsymbol{\Psi}(\gamma), $$
where the limit follows from Assumption~\ref{Ass1}(iii) and \eqref{eq3.1}.

\medskip

\noindent (iii). By using equations \eqref{eq2.4}--\eqref{eq2.5} and Lemma~\ref{L2.1}(ii), we have
$$
\widehat{\mathbf{S}}(\gamma)-\mathbf{S}_{NT}=\frac{1}{TB}\sum_{t=1}^{T}\sum_{b=1}^{B}\{\mathbf{J}_{tb}(\gamma)-\mathrm{E}^*\mathbf{J}_{tb}(\gamma)\}.
$$

By \eqref{eqA.2} and the definitions of $\boldsymbol{\eta}_{tb}(\gamma)$ and $\mathbf{J}_{tb}(\gamma)$, we have $|\boldsymbol{\eta}_{tb}(\gamma)|_2+|\mathbf{J}_{tb}(\gamma)|_F\leq C|\Delta\mathbf{w}_{tb}|_2^2$. Conditional Jensen's inequality, Lemma~\ref{L1} and Assumption~\ref{Ass1}(ii) therefore give
$$
\frac{1}{T}\sum_{t=1}^{T} \mathrm{E}^*\{|\boldsymbol{\xi}_{t1}(\gamma)|_2^{2+\delta}+|\mathbf{J}_{t1}(\gamma)|_F^2\}=O_P(1).
$$

By conditional independence,
$$ \mathrm{E}^*|\widehat{\mathbf{S}}(\gamma)-\mathbf{S}_{NT}|_F^2\leq\frac{1}{TB}\left\{\frac{1}{T}\sum_{t=1}^T\mathrm{E}^*|\mathbf{J}_{t1}(\gamma)|_F^2\right\}=O_P((TB)^{-1}). $$
The rate follows from conditional Chebyshev's inequality.

\medskip

\noindent (iv). Fix $\mathbf{u}_2\in\mathbb{R}^r$ and put $X_{tb}=(TB)^{-1/2}\mathbf{u}_2^{\top}\boldsymbol{\xi}_{tb}(\gamma)$. Conditional on the full panel, these variables are independent with mean zero. By parts (ii) and (iii),
$$
\sum_{t=1}^{T}\sum_{b=1}^{B}\mathrm{E}^*X_{tb}^2=\mathbf{u}_2^{\top}\mathbf{D}_{NT}(\gamma)\mathbf{u}_2\to_P\mathbf{u}_2^{\top}\boldsymbol{\Psi}(\gamma)\mathbf{u}_2
$$
and
$$
\sum_{t=1}^{T}\sum_{b=1}^{B}\mathrm{E}^*|X_{tb}|^{2+\delta}\leq\frac{|\mathbf{u}_2|_2^{2+\delta}}{(TB)^{\delta/2}}\frac{1}{T}\sum_{t=1}^{T} \mathrm{E}^*|\boldsymbol{\xi}_{t1}(\gamma)|_2^{2+\delta}=o_P(1).
$$
Without loss of generality, take $0<\delta\leq1$, then
$$
\mathrm{E}^*e^{\mathrm{i}X_{tb}}=1-\tfrac{1}{2} \mathrm{E}^*X_{tb}^2+\mathcal{E}_{tb},\qquad |\mathcal{E}_{tb}|\leq C \mathrm{E}^*|X_{tb}|^{2+\delta}.
$$
The preceding bounds imply $\max_{\substack{1\leq t\leq T\\1\leq b\leq B}}\mathrm{E}^*X_{tb}^2=o_P(1)$ and $\sum_{t=1}^{T}\sum_{b=1}^{B}(\mathrm{E}^*X_{tb}^2)^2=o_P(1)$. Therefore,
$$
\mathrm{E}^*e^{\mathrm{i}\mathbf{u}_2^{\top}\mathbf{V}_{NTB}(\gamma)}=\prod_{t=1}^{T}\prod_{b=1}^{B}\mathrm{E}^*e^{\mathrm{i}X_{tb}}=\exp\{-\tfrac{1}{2}\mathbf{u}_2^{\top}\mathbf{D}_{NT}(\gamma)\mathbf{u}_2+o_P(1)\},
$$
which proves \eqref{eqA.16}.

Set $\phi_{NT}(\mathbf{u}_2)=\mathrm{E}^*e^{\mathrm{i}\mathbf{u}_2^{\top}\mathbf{V}_{NTB}(\gamma)}$ and $\phi(\mathbf{u}_2)=e^{-\mathbf{u}_2^{\top}\boldsymbol{\Psi}(\gamma)\mathbf{u}_2/2}$. Since both are bounded, \eqref{eqA.16} implies $E|\phi_{NT}(\mathbf{u}_2)-\phi(\mathbf{u}_2)|\to0$. The vector $\mathbf{Z}_{NT}$ is $\mathcal{F}_{NT}$-measurable, so for every $\mathbf{u}_1\in\mathbb{R}^r$,
\begin{eqnarray*}
E e^{\mathrm{i}\mathbf{u}_1^{\top}\mathbf{Z}_{NT}+\mathrm{i}\mathbf{u}_2^{\top}\mathbf{V}_{NTB}(\gamma)}&=&E\{e^{\mathrm{i}\mathbf{u}_1^{\top}\mathbf{Z}_{NT}}\phi_{NT}(\mathbf{u}_2)\} = \phi(\mathbf{u}_2)E e^{\mathrm{i}\mathbf{u}_1^{\top}\mathbf{Z}_{NT}}+o(1)
\nonumber\\
&\longrightarrow&\exp\{-\mathbf{u}_1^{\top}\boldsymbol{\Omega}\mathbf{u}_1/2-\mathbf{u}_2^{\top}\boldsymbol{\Psi}(\gamma)\mathbf{u}_2/2\}.
\nonumber
\end{eqnarray*}
The continuity theorem gives the joint limit.
\end{proof}

\medskip

Let $Q_T(\mathbf{p},\mathbf{p}'):=\frac{1}{T}\sum_{t=1}^T\sum_{s=1}^TK\left(\frac{t-s}{\ell}\right)(\mathbf{p}_t-\overline{\mathbf{p}})(\mathbf{p}_s'-\overline{\mathbf{p}}')^{\top}$ and $c_{ts}:=K_{ts}-\overline{K}_t-\overline{K}_s+\overline{K}$, where $K_{ts}:=K((t-s)/\ell)$, $\overline{K}_t:=T^{-1}\sum_{s=1}^TK_{ts}$ and $\overline{K}:=T^{-1}\sum_{t=1}^T\overline{K}_t$, so that $Q_T(\mathbf{p},\mathbf{p}')=T^{-1}\sum_{t=1}^T\sum_{s=1}^Tc_{ts}\mathbf{p}_t\mathbf{p}_s'^{\top}$ and $\omega_t=c_{tt}$. Assumption~\ref{Ass2}(i) gives $\max_t\sum_{s=1}^T|K_{ts}|=O(\ell)$. Hence $\max_t|\omega_t-1|\leq3\max_t|\overline{K}_t|=O(\ell/T)$.

Let $\boldsymbol{\zeta}_{tb}:=\mathbf{L}\,\boldsymbol{\chi}_{tb}$ and $\boldsymbol{\zeta}_{tb}':=\mathbf{L}'\,\boldsymbol{\chi}_{tb}$ for nonrandom matrices $\mathbf{L}$ and $\mathbf{L}'$, and let $\boldsymbol{\eta}_t:=\frac{\sqrt{N}}{B}\sum_{b=1}^B(\boldsymbol{\zeta}_{tb}-\mathrm{E}^*\boldsymbol{\zeta}_{tb})$, $\boldsymbol{\eta}_t':=\frac{\sqrt{N}}{B}\sum_{b=1}^B(\boldsymbol{\zeta}_{tb}'-\mathrm{E}^*\boldsymbol{\zeta}_{tb}')$ and $\widehat{\mathbf{C}}_t:=\frac{N}{B(B-1)}\sum_{b=1}^B(\boldsymbol{\zeta}_{tb}-\overline{\boldsymbol{\zeta}}_t)(\boldsymbol{\zeta}_{tb}'-\overline{\boldsymbol{\zeta}}_t')^{\top}$,
where $\overline{\boldsymbol{\zeta}}_t$ and $\overline{\boldsymbol{\zeta}}_t'$ are the averages over $b$. 

\medskip

\begin{lemma}\label{L4}
Let Assumption \ref{Ass2}(i) hold.
\begin{itemize}
\item [(i)] For all $T$ and $\ell\geq1$, $\max_{t,s}|c_{ts}|\leq C$, $\max_t\sum_{s=1}^T|c_{ts}|\leq C\ell$, $\max_t|\omega_t-1|\leq C\ell/T$, and
$$ |Q_T(\mathbf{p},\mathbf{p}')|_F\leq C\ell\left(\frac{1}{T}\sum_{t=1}^T|\mathbf{p}_t|_2^2\right)^{1/2}\left(\frac{1}{T}\sum_{t=1}^T|\mathbf{p}_t'|_2^2\right)^{1/2}. $$

\item [(ii)] Suppose $(NT)^{-1}\sum_{i=1}^N\sum_{t=1}^T|\widetilde{\mathbf{w}}_{it}|_2^{8}=O_P(1)$. Then, we have $\frac{1}{T}\sum_{t=1}^T|\boldsymbol{\eta}_t|_2^2=O_P\left(\frac{N}{B}\right)$, $\mathrm{E}^*\widehat{\mathbf{C}}_t=(N/B)\mathrm{Cov}^*(\boldsymbol{\zeta}_{t1},\boldsymbol{\zeta}_{t1}')$,  $\frac{1}{T}\sum_{t=1}^T(\widehat{\mathbf{C}}_t-\mathrm{E}^*\widehat{\mathbf{C}}_t)=O_P\left(\frac{1}{\sqrt{T}}\frac{N}{B}\right)$,
$$
Q_T(\boldsymbol{\eta},\boldsymbol{\eta}')-\frac{1}{T}\sum_{t=1}^T\omega_t\widehat{\mathbf{C}}_t=O_P\left(\sqrt{\frac{\ell}{T}}\,\frac{N}{B}\right)
\quad \text{and} \quad
Q_T(\boldsymbol{\eta},\boldsymbol{\eta}')=O_P\left(\frac{N}{B}\right).
$$

\item [(iii)] Under the conditions of part (ii), if $\mathbf{p}_1,\ldots,\mathbf{p}_T$ are $\mathcal{F}_{NT}$-measurable random vectors satisfying $T^{-1}\sum_{t=1}^T|\mathbf{p}_t|_2^4=O_P(1)$, then $Q_T(\mathbf{p},\boldsymbol{\eta})=O_P(\ell\, T^{-1/2}(N/B)^{1/2})$.
\end{itemize}
\end{lemma}

\medskip

\begin{proof}[Proof of Lemma \ref{L4}]
\item
\noindent (i). Let $C_K:=\sup_{\ell\geq1}\ell^{-1}\sum_{j=-\infty}^{\infty}|K(j/\ell)|$. Then $\sum_{s=1}^T|K_{ts}|\leq C_K\ell$, $|\overline{K}_t|\leq C_K\ell/T$ and $|\overline{K}|\leq C_K\ell/T$. These inequalities, $|K_{ts}|\leq1$ and $K_{tt}=1$ give the first three bounds. By the Cauchy--Schwarz inequality,
\begin{eqnarray*}
|Q_T(\mathbf{p},\mathbf{p}')|_F
&\leq&\frac{1}{T}\left(\sum_{t=1}^T\sum_{s=1}^T|c_{ts}|\times|\mathbf{p}_t|_2^2\right)^{1/2}\left(\sum_{t=1}^T\sum_{s=1}^T|c_{ts}|\times|\mathbf{p}_s'|_2^2\right)^{1/2}\\
&\leq&C\ell\left(\frac{1}{T}\sum_{t=1}^T|\mathbf{p}_t|_2^2\right)^{1/2}\left(\frac{1}{T}\sum_{t=1}^T|\mathbf{p}_t'|_2^2\right)^{1/2}.
\end{eqnarray*}

\medskip

\noindent (ii). Conditional on $\mathcal{F}_{NT}$, the pairs $(\boldsymbol{\eta}_t,\boldsymbol{\eta}_t')$ are independent across $t$ with mean zero, and $\boldsymbol{\eta}_t$ is $\sqrt{N}/B$ times a sum of $B$ independent and identically distributed centered vectors. Hence, by conditional Rosenthal's inequality and \eqref{eqA.2}, we have
\begin{equation}\label{eqA.17}
\mathrm{E}^*|\boldsymbol{\eta}_t|_2^2\leq\frac{N}{B}\mathrm{E}^*|\boldsymbol{\zeta}_{t1}|_2^2,\qquad
\mathrm{E}^*|\boldsymbol{\eta}_t|_2^4\leq C\frac{N^2}{B^2}\mathrm{E}^*|\boldsymbol{\zeta}_{t1}|_2^4\leq C\frac{N^2}{B^2}\mathrm{E}^*|\Delta\mathbf{w}_{t1}|_2^{8},
\end{equation}
and the same bounds hold for $\boldsymbol{\eta}_t'$. By \eqref{eqA.17}, Lemma~\ref{L1} with $q=4$ and the moment condition in part (ii), $T^{-1}\sum_{t=1}^T\mathrm{E}^*|\boldsymbol{\eta}_t|_2^2=O_P(N/B)$. Conditional Markov's inequality gives $T^{-1}\sum_{t=1}^T|\boldsymbol{\eta}_t|_2^2=O_P(N/B)$.

Next, since $\mathrm{E}^*\widehat{\mathbf{C}}_t=(N/B)\mathrm{Cov}^*(\boldsymbol{\zeta}_{t1},\boldsymbol{\zeta}_{t1}')=\mathrm{E}^*\boldsymbol{\eta}_t\boldsymbol{\eta}_t'^{\top}$, by the Cauchy--Schwarz inequality,
$$
|\widehat{\mathbf{C}}_t|_F\leq\frac{2N}{B}\left(\frac{1}{B}\sum_{b=1}^B|\boldsymbol{\zeta}_{tb}|_2^2\right)^{1/2}\left(\frac{1}{B}\sum_{b=1}^B|\boldsymbol{\zeta}_{tb}'|_2^2\right)^{1/2}
\quad\text{and}\quad
\mathrm{E}^*|\widehat{\mathbf{C}}_t|_F^2\leq C\frac{N^2}{B^2}\mathrm{E}^*|\Delta\mathbf{w}_{t1}|_2^{8}.
$$
Since the $\widehat{\mathbf{C}}_t$ are conditionally independent across $t$,
$$
\mathrm{E}^*\left|\frac{1}{T}\sum_{t=1}^T(\widehat{\mathbf{C}}_t-\mathrm{E}^*\widehat{\mathbf{C}}_t)\right|_F^2\leq\frac{1}{T^2}\sum_{t=1}^T\mathrm{E}^*|\widehat{\mathbf{C}}_t|_F^2=O_P\left(\frac{1}{T}\frac{N^2}{B^2}\right).
$$
Let $\mathbf{D}_t:=\boldsymbol{\eta}_t\boldsymbol{\eta}_t'^{\top}-\widehat{\mathbf{C}}_t$. Since $\mathrm{E}^*\widehat{\mathbf{C}}_t=\mathrm{E}^*(\boldsymbol{\eta}_t\boldsymbol{\eta}_t'^{\top})$, we have $\mathrm{E}^*\mathbf{D}_t=\mathbf{0}$. For $t\ne s$, conditional independence of the validation draws across dates gives
$$ \mathrm{E}^*\operatorname{tr}(\mathbf{D}_t^{\top}\mathbf{D}_s)=\operatorname{tr}\{(\mathrm{E}^*\mathbf{D}_t)^{\top}(\mathrm{E}^*\mathbf{D}_s)\}=0. $$
In addition, we have $|\mathbf{D}_t|_F^2
\leq 2|\boldsymbol{\eta}_t|_2^2|\boldsymbol{\eta}_t'|_2^2+2|\widehat{\mathbf{C}}_t|_F^2
\leq |\boldsymbol{\eta}_t|_2^4+|\boldsymbol{\eta}_t'|_2^4+2|\widehat{\mathbf{C}}_t|_F^2$. By using $\max_t|\omega_t|\leq C$, we obtain
\begin{eqnarray}
&&\mathrm{E}^*\left|\frac{1}{T}\sum_{t=1}^T\omega_t\mathbf{D}_t\right|_F^2
= \frac{1}{T^2}\sum_{t=1}^T\omega_t^2\mathrm{E}^*|\mathbf{D}_t|_F^2 \leq  \frac{C}{T^2}\sum_{t=1}^T\left\{\mathrm{E}^*|\boldsymbol{\eta}_t|_2^4+\mathrm{E}^*|\boldsymbol{\eta}_t'|_2^4+\mathrm{E}^*|\widehat{\mathbf{C}}_t|_F^2\right\} \nonumber\\
&\leq& \frac{C}{T}\frac{N^2}{B^2}\left(\frac{1}{T}\sum_{t=1}^T\mathrm{E}^*|\Delta\mathbf{w}_{t1}|_2^8\right) = O_P\left(\frac{1}{T}\frac{N^2}{B^2}\right). \label{eqA.18}
\end{eqnarray}

The second inequality follows from \eqref{eqA.17} and the preceding bound for $\mathrm{E}^*|\widehat{\mathbf{C}}_t|_F^2$. The last equality follows from Lemma~\ref{L1} with $q=8$ and the moment condition in part (ii).

For the terms with $t\neq s$, $\mathrm{E}^*\mathrm{tr}(\boldsymbol{\eta}_t\boldsymbol{\eta}_s'^{\top}\boldsymbol{\eta}_{s'}'\boldsymbol{\eta}_{t'}^{\top})=0$ unless $(t',s')=(t,s)$ or $(t',s')=(s,t)$. By using Cauchy--Schwarz inequality, part (i) and \eqref{eqA.17}, we have
\begin{eqnarray}
&&\mathrm{E}^*\left|\frac{1}{T}\sum_{t\neq s}c_{ts}\boldsymbol{\eta}_t\boldsymbol{\eta}_s'^{\top}\right|_F^2\leq\frac{2}{T^2}\sum_{t=1}^T\sum_{s=1}^Tc_{ts}^2(\mathrm{E}^*|\boldsymbol{\eta}_t|_2^2+\mathrm{E}^*|\boldsymbol{\eta}_t'|_2^2)(\mathrm{E}^*|\boldsymbol{\eta}_s|_2^2+\mathrm{E}^*|\boldsymbol{\eta}_s'|_2^2)\nonumber\\
&\leq&\frac{C}{T^2}\sum_{t=1}^T(\mathrm{E}^*|\boldsymbol{\eta}_t|_2^2+\mathrm{E}^*|\boldsymbol{\eta}_t'|_2^2)^2\sum_{s=1}^T|c_{ts}|=O_P\left(\frac{\ell}{T}\frac{N^2}{B^2}\right).\label{eqA.19}
\end{eqnarray}
Since
$$ Q_T(\boldsymbol{\eta},\boldsymbol{\eta}')=\frac{1}{T}\sum_{t=1}^T\omega_t\boldsymbol{\eta}_t\boldsymbol{\eta}_t'^{\top}+\frac{1}{T}\sum_{t\neq s}c_{ts}\boldsymbol{\eta}_t\boldsymbol{\eta}_s'^{\top}, $$
\eqref{eqA.18} and \eqref{eqA.19} give the fourth claim. The last claim follows from \eqref{eqA.19}, $\max_t|\omega_t|\leq C$, the Cauchy--Schwarz inequality and the first claim.

\medskip

\noindent (iii). Write $Q_T(\mathbf{p},\boldsymbol{\eta})=T^{-1}\sum_{s=1}^T(\sum_{t=1}^Tc_{ts}\mathbf{p}_t)\boldsymbol{\eta}_s^{\top}$. By H\"older's inequality and part (i),
$$
\left|\sum_{t=1}^Tc_{ts}\mathbf{p}_t\right|_2^4\leq\left(\sum_{t=1}^T|c_{ts}|\right)^3\sum_{t=1}^T|c_{ts}||\mathbf{p}_t|_2^4,
$$
ans thus $T^{-1}\sum_{s=1}^T\left|\sum_{t=1}^Tc_{ts}\mathbf{p}_t\right|_2^4\leq C\ell^4T^{-1}\sum_{t=1}^T|\mathbf{p}_t|_2^4$. By the Cauchy--Schwarz inequality and \eqref{eqA.17}, we have
\begin{eqnarray*}
&&\mathrm{E}^*|Q_T(\mathbf{p},\boldsymbol{\eta})|_F^2=\frac{1}{T^2}\sum_{s=1}^T| \sum_{t=1}^Tc_{ts}\mathbf{p}_t|_2^2\mathrm{E}^*|\boldsymbol{\eta}_s|_2^2\\
&\leq&\frac{1}{T}\left(\frac{1}{T}\sum_{s=1}^T| \sum_{t=1}^Tc_{ts}\mathbf{p}_t|_2^4\right)^{1/2}\left(\frac{1}{T}\sum_{s=1}^T(\mathrm{E}^*|\boldsymbol{\eta}_s|_2^2)^2\right)^{1/2}=O_P\left(\frac{\ell^2}{T}\frac{N}{B}\right).
\end{eqnarray*}
\end{proof}

\medskip

\begin{lemma}\label{L5}
Let Assumptions~\ref{Ass1} and \ref{Ass2}(iii) hold. Write $\boldsymbol{\xi}=(\boldsymbol{\Theta}^{\top},\mathbf{k}^{\top},g)^{\top}$ and let $\mathcal{K}\subset\mathbb{R}^{2r+1}$ be compact. For parts (iii)--(v), suppose further that $\sigma_{hh}>0$. Then
\begin{itemize}
\item [(i)] $\sup_{\boldsymbol{\xi}\in\mathcal{K}}|\nabla_{\boldsymbol{\xi}}(\widehat{\mathcal{M}}_{NT}-\mathcal{M}_{NT})(\boldsymbol{\xi})|_2=O_P((TB)^{-1/2})$;

\item [(ii)] $\sup_{\boldsymbol{\xi}\in\mathcal{K}}\{|\nabla_{\boldsymbol{\xi}}\mathcal{M}_{NT}(\boldsymbol{\xi})|_2+|\nabla_{\boldsymbol{\xi}}^2\widehat{\mathcal{M}}_{NT}(\boldsymbol{\xi})|_2\}=O_P(1)$;

\item [(iii)] $\mathbf{c}_{v,NT}=O_P(1)$.
\item [(iv)]
\begin{equation}\label{eqA.20}
\widehat{H}(\widehat{\gamma}-\gamma_{NT}^{o})=\frac{\mathbf{c}_{\Theta,NT}^{\top}\mathbf{Z}_{NT}}{\sqrt{NT}}+\frac{1}{T}\sum_{t=1}^T(\overline{L}_t^{o}-\mathrm{E}^*\overline{L}_t^{o})+O_P((NT)^{-1}+(TB)^{-1});
\end{equation}

\item [(v)] $\widehat{H}-H_{NT}=O_P(\{(NT)^{-1}+(TB)^{-1}\}^{1/2})$ and $\widehat{H}\to_P\sigma_{hh}$.
\end{itemize}
\end{lemma}

\medskip

\begin{proof}[Proof of Lemma \ref{L5}]

\item
\noindent (i)--(ii). By \eqref{eqA.4}, the first two derivatives are polynomials in $\boldsymbol{\xi}$ with coefficients linear in the entries of its covariance matrix. Hence, by Lemma~\ref{L2}(iii)--(iv) and Assumption~\ref{Ass2}(iii),
$$
\sup_{\mathcal{K}}|\nabla(\widehat{\mathcal{M}}_{NT}-\mathcal{M}_{NT})|_2
\leq C|\widehat{\mathbf{C}}_{\chi}-\mathbf{C}_{\chi,NT}|_F=O_P((TB)^{-1/2})
$$
and
$$
\sup_{\mathcal{K}}\{|\nabla\mathcal{M}_{NT}|_2+|\nabla^2\widehat{\mathcal{M}}_{NT}|_2\}
\leq C(|\mathbf{C}_{\chi,NT}|_F+|\widehat{\mathbf{C}}_{\chi}|_F)=O_P(1).
$$

\medskip

\noindent (iii). Let $\boldsymbol{\xi}_0:=(\boldsymbol{\Theta}_0^{\top},\mathbf{v}_{NT}^{\top},\gamma_{NT}^{o})^{\top}$. By Assumption~\ref{Ass1}(i) and (iii), \eqref{eq3.5} and $\sigma_{hh}>0$, $\mathbf{v}_{NT}\to_P\mathbf{v}$ and $\gamma_{NT}^{o}\to_P\gamma_*$. Hence, $\boldsymbol{\xi}_0=O_P(1)$. In addition, by part (ii),
$$ |\mathbf{c}_{v,NT}|_2\leq|\mathbf{S}_{NT}^{-1}|_2\,|\nabla_{\mathbf{k}}\mathcal{M}_{NT}(\boldsymbol{\xi}_0)|_2=O_P(1). $$

\medskip

\noindent (iv). Since $\widehat{\mathcal{M}}_{NT}(\widetilde{\boldsymbol{\Theta}},\widetilde{\mathbf{v}},\widehat{\gamma})=0$, Taylor's expansion gives
\begin{eqnarray*}
&&\widehat{H}(\widehat{\gamma}-\gamma_{NT}^{o})= \widehat{\mathcal{M}}_{NT}(\widetilde{\boldsymbol{\Theta}},\widetilde{\mathbf{v}},\gamma_{NT}^{o}) = \widehat{\mathcal{M}}_{NT}(\boldsymbol{\xi}_0)+\{\nabla_{\boldsymbol{\Theta}}\widehat{\mathcal{M}}_{NT}(\boldsymbol{\xi}_0)\}^{\top} \left(\widetilde{\boldsymbol{\Theta}}-\boldsymbol{\Theta}_0\right)
\nonumber\\
&&+\{\nabla_{\mathbf{k}}\widehat{\mathcal{M}}_{NT}(\boldsymbol{\xi}_0)\}^{\top}\left(\widetilde{\mathbf{v}}-\mathbf{v}_{NT}\right) +R_{NTB} =:  I_1+I_2+I_3+I_4,
\nonumber
\end{eqnarray*}
where $R_{NTB}$ is the second-order remainder.

Consider $I_1$. Since $\mathcal{M}_{NT}(\boldsymbol{\xi}_0)=0$ and $\mathrm{E}^*(\widehat{\mathcal{M}}_{NT}(\boldsymbol{\xi}_0))=\mathcal{M}_{NT}(\boldsymbol{\xi}_0)=0$, writing the sample covariance as an average over pairs gives
\begin{eqnarray*}
I_1&=&\frac{1}{TB(B-1)}\sum_{t=1}^{T}\sum_{b<c}(h_{tb}^{0}-h_{tc}^{0})(k_{tb}^{o}-k_{tc}^{o})\\
&=&\frac{1}{T}\sum_{t=1}^T(\overline{L}_t^{o}-\mathrm{E}^*\overline{L}_t^{o})-\frac{1}{TB}\sum_{t=1}^T\sum_{b=1}^B(\zeta_{tb}^{o}-\mathrm{E}^*\zeta_{tb}^{o}).
\end{eqnarray*}

For $I_2$, by using lemma \ref{L3}(i)--(iii) and Assumption \ref{Ass1}(i), we have $|\widehat{\mathbf{S}}(0)^{-1}-\mathbf{S}_{NT}^{-1}|_2=O_P((TB)^{-1/2})$ and
\begin{eqnarray*}
\widetilde{\boldsymbol{\Theta}}-\boldsymbol{\Theta}_0&=&\widehat{\mathbf{S}}(0)^{-1}\left\{\frac{\mathbf{Z}_{NT}}{\sqrt{NT}}+\frac{1}{TB}\sum_{t=1}^T\sum_{b=1}^B(\mathbf{f}_{tb}-\mathrm{E}^*\mathbf{f}_{tb})\right\}\\
&=&O_P(\{(NT)^{-1}+(TB)^{-1}\}^{1/2}).
\end{eqnarray*}
By parts (i)--(ii) and the definition of $\mathbf{c}_{\Theta,NT}$, replacing the sample gradient and inverse matrix by their full-panel counterparts gives
$$
I_2=\frac{\mathbf{c}_{\Theta,NT}^{\top}\mathbf{Z}_{NT}}{\sqrt{NT}}+\frac{1}{TB}\sum_{t=1}^T\sum_{b=1}^B\mathbf{c}_{\Theta,NT}^{\top}(\mathbf{f}_{tb}-\mathrm{E}^*\mathbf{f}_{tb})+O_P((NT)^{-1}+(TB)^{-1}).
$$

For $I_3$, by using \eqref{eqA.9} and $\mathbf{J}_{tb}(0)=\mathbf{M}_{tb}$ in Lemma~\ref{L3}(iii), we have
$$
\widetilde{\mathbf{v}}-\mathbf{v}_{NT}=-\widehat{\mathbf{S}}(0)^{-1}\frac{1}{TB}\sum_{t=1}^T\sum_{b=1}^B(\mathbf{M}_{tb}-\mathrm{E}^*\mathbf{M}_{tb})\mathbf{v}_{NT}=O_P((TB)^{-1/2}).
$$
As for $I_2$, parts (i)--(ii) and the definition of $\mathbf{c}_{v,NT}$ give
$$ I_3=-\frac{1}{TB}\sum_{t=1}^T\sum_{b=1}^B\mathbf{c}_{v,NT}^{\top}(\mathbf{M}_{tb}-\mathrm{E}^*\mathbf{M}_{tb})\mathbf{v}_{NT}+O_P((TB)^{-1}). $$

For $I_4$, the segment joining $\boldsymbol{\xi}_0$ and $(\widetilde{\boldsymbol{\Theta}}^{\top},\widetilde{\mathbf{v}}^{\top},\gamma_{NT}^{o})^{\top}$ is bounded in probability, and thus
$$
|I_4|\leq O_P(1)(|\widetilde{\boldsymbol{\Theta}}-\boldsymbol{\Theta}_0|_2^2+|\widetilde{\mathbf{v}}-\mathbf{v}_{NT}|_2^2)=O_P((NT)^{-1}+(TB)^{-1}).
$$
Combining the four terms and using the definition of $\zeta_{tb}^{o}$ gives \eqref{eqA.20}.

\medskip

\noindent (v). Since $H_{NT}=-\partial_g\mathcal{M}_{NT}(\boldsymbol{\xi}_0)$, parts (i)--(ii) and the mean value theorem give
\begin{eqnarray*}
|\widehat{H}-H_{NT}|&\leq&|\partial_g(\widehat{\mathcal{M}}_{NT}-\mathcal{M}_{NT})(\boldsymbol{\xi}_0)|+O_P(1)(|\widetilde{\boldsymbol{\Theta}}-\boldsymbol{\Theta}_0|_2+|\widetilde{\mathbf{v}}-\mathbf{v}_{NT}|_2)\\
&=&O_P(\{(NT)^{-1}+(TB)^{-1}\}^{1/2}).
\end{eqnarray*}
By \eqref{eq3.5} and Assumption~\ref{Ass1}(i) and (iii), $H_{NT}\to_P\sigma_{hh}$. Thus $\widehat{H}\to_P\sigma_{hh}$, which completes the proof.
\end{proof}

\medskip

\begin{lemma}\label{L6}
Let Assumptions \ref{Ass1} and \ref{Ass3} hold and suppose that $\sigma_{hh}>0$.
\begin{itemize}
\item [(i)] $\mathrm{Var}^*(W_{NTB})=\tau_{NTB}^{2}$, $\mathrm{E}^*e^{\mathrm{i}aW_{NTB}}\to_P e^{-a^{2}\tau_0^{2}/2}$ for any $a\in\mathbb{R}$, and
$$
\begin{pmatrix}\mathbf{Z}_{NT}\\W_{NTB}\end{pmatrix} \to_D \mathcal{N}\left(\mathbf{0},\begin{pmatrix}\boldsymbol{\Omega}&\mathbf{0}\\\mathbf{0}&\tau_0^{2}\end{pmatrix}\right).
$$

\item [(ii)] If $\lambda_{NB}\to\lambda\in[0,1]$ and $B\geq4$, then $\widehat{\mathbf{c}}_{\Theta}-\mathbf{c}_{\Theta,NT}=o_P(1)$, $\widehat{\mathbf{c}}_{v}-\mathbf{c}_{v,NT}=o_P(1)$ and
$$
\frac{B}{T}\sum_{t=1}^{T}\widehat{v}_{\gamma,t}-\tau_{NTB}^2=o_P(1).
$$
\end{itemize}
\end{lemma}

\medskip

\begin{proof}[Proof of Lemma \ref{L6}]
\item
\noindent (i). Expanding the pair kernel $L_{t,bc}^{o}$ gives
\begin{eqnarray*}
W_{NTB}&=&\sqrt{\frac{B}{T}}\frac{2}{B(B-1)}\sum_{t=1}^T\sum_{b<c}(L_{t,bc}^{o}-\mathrm{E}^*L_{t,bc}^{o})\\
&=&\frac{1}{\sqrt{TB}(B-1)}\sum_{t=1}^T\left\{\sum_{b<c}(\psi_{tb}^{o}+\psi_{tc}^{o})-\sum_{b\ne c}(h_{tb}^{0}-\mathrm{E}^*h_{tb}^{0})(k_{tc}^{o}-\mathrm{E}^*k_{tc}^{o})\right\}\\
&=&\frac{1}{\sqrt{TB}}\sum_{t=1}^T\sum_{b=1}^B\psi_{tb}^{o} -\frac{1}{\sqrt{TB}(B-1)}\sum_{t=1}^T\sum_{b\ne c}(h_{tb}^{0}-\mathrm{E}^*h_{tb}^{0})(k_{tc}^{o}-\mathrm{E}^*k_{tc}^{o})\\
&=:& I_1+I_2,
\end{eqnarray*}
where $\psi_{tb}^{o}:=(h_{tb}^{0}-\mathrm{E}^*h_{tb}^{0})(k_{tb}^{o}-\mathrm{E}^*k_{tb}^{o})-\mathrm{Cov}^*(h_{t1}^{0},k_{t1}^{o})+\zeta_{tb}^{o}-\mathrm{E}^*\zeta_{tb}^{o}$.

For $I_1$, conditional independence and $\mathrm{E}^*\psi_{tb}^{o}=0$ give
$$
\mathrm{Var}^*(I_1)=\frac{1}{T}\sum_{t=1}^T\mathrm{E}^*[(\psi_{t1}^{o})^2].
$$
For $I_2$, by the conditional independence of distinct draws, we have
\begin{eqnarray*}
\mathrm{Var}^*(I_2)&=&\frac{1}{TB(B-1)^2}\sum_{t=1}^T\mathrm{E}^*\left[\left\{\sum_{b\ne c}(h_{tb}^{0}-\mathrm{E}^*h_{tb}^{0})(k_{tc}^{o}-\mathrm{E}^*k_{tc}^{o})\right\}^{2}\right]\\
&=&\frac{B(B-1)}{TB(B-1)^2}\sum_{t=1}^T\Bigl\{\mathrm{E}^*[(h_{t1}^{0}-\mathrm{E}^*h_{t1}^{0})^2]\,\mathrm{E}^*[(k_{t1}^{o}-\mathrm{E}^*k_{t1}^{o})^2]\\
&&\hspace{37mm}{}+\bigl[\mathrm{E}^*\{(h_{t1}^{0}-\mathrm{E}^*h_{t1}^{0})(k_{t1}^{o}-\mathrm{E}^*k_{t1}^{o})\}\bigr]^2\Bigr\}\\
&=&\frac{1}{T(B-1)}\sum_{t=1}^T\left\{\mathrm{Var}^*(h_{t1}^{0})\mathrm{Var}^*(k_{t1}^{o})+[\mathrm{Cov}^*(h_{t1}^{0},k_{t1}^{o})]^2\right\}.
\end{eqnarray*}
By \eqref{eqA.6}, conditional independence across dates and $\mathrm{Cov}^*(I_1,I_2)=0$, we have $\tau_{NTB}^2=\mathrm{Var}^*(W_{NTB})=\mathrm{Var}^*(I_1)+\mathrm{Var}^*(I_2)$.

Take $0<\delta\leq1$ in Assumption~\ref{Ass3}(i). By \eqref{eq3.5}, Lemma~\ref{L5}(iii) and Assumption~\ref{Ass3}(ii), the coefficients in $L_{t,12}^{o}$ are $\mathcal{F}_{NT}$-measurable and $O_P(1)$. By \eqref{eqA.2}, Lemma~\ref{L1} and Assumption~\ref{Ass3}(i),
$$ \frac{1}{T}\sum_{t=1}^T\mathrm{E}^*|L_{t,12}^{o}|^{2+\delta}\leq O_P(1)\left(1+\frac{1}{T}\sum_{t=1}^T\mathrm{E}^*|\Delta\mathbf{w}_{t1}|_2^{8+4\delta}\right)=O_P(1). $$
The sum of the conditional variances of the date contributions to $W_{NTB}$ equals $\tau_{NTB}^2\to_P\tau_0^2$ by \eqref{eqA.6} and Assumption~\ref{Ass3}(ii). By Lemma~\ref{L2}(i) and the above moment bound,
$$
\left(\frac{B}{T}\right)^{1+\delta/2}\sum_{t=1}^T\mathrm{E}^*|\overline{L}_t^{o}-\mathrm{E}^*\overline{L}_t^{o}|^{2+\delta}
\leq\frac{C}{T^{\delta/2}}\frac{1}{T}\sum_{t=1}^T\mathrm{E}^*|L_{t,12}^{o}|^{2+\delta}=O_P(T^{-\delta/2})=o_P(1).
$$
The characteristic-function argument in the proof of Lemma~\ref{L3}(iv) gives $\mathrm{E}^*e^{\mathrm{i}aW_{NTB}}\to_P e^{-a^2\tau_0^2/2}$ for each $a\in\mathbb{R}$. Since $\mathbf{Z}_{NT}$ is $\mathcal{F}_{NT}$-measurable and characteristic functions are bounded, Assumption~\ref{Ass1}(i) gives
$$ \mathrm{E} e^{\mathrm{i}\mathbf{u}^{\top}\mathbf{Z}_{NT}+\mathrm{i}aW_{NTB}}=e^{-a^2\tau_0^2/2}\mathrm{E} e^{\mathrm{i}\mathbf{u}^{\top}\mathbf{Z}_{NT}}+o(1)\to e^{-(\mathbf{u}^{\top}\boldsymbol{\Omega}\mathbf{u}+a^2\tau_0^2)/2}, $$
for each $\mathbf{u}\in\mathbb{R}^r$ and $a\in\mathbb{R}$. This proves the joint limit.

\medskip

\noindent (ii). Let $\widehat{\boldsymbol{\xi}}:=(\widetilde{\boldsymbol{\Theta}}^{\top},\widetilde{\mathbf{v}}^{\top},\widehat{\gamma})^{\top}$ and let $\boldsymbol{\xi}_0$ be as in the proof of Lemma~\ref{L5}(iii). By Theorem~\ref{Thm2}(i), \eqref{eq3.5} and \eqref{eqA.9}, we have $\widehat{\boldsymbol{\xi}}-\boldsymbol{\xi}_0=o_P(1)$. In addition, by using Lemma \ref{L5}(i)(ii) and the mean value theorem,
$$
\big|\nabla\widehat{\mathcal{M}}_{NT}(\widehat{\boldsymbol{\xi}})-\nabla\mathcal{M}_{NT}(\boldsymbol{\xi}_0)\big|_2\leq O_P(1)|\widehat{\boldsymbol{\xi}}-\boldsymbol{\xi}_0|_2+O_P((TB)^{-1/2})=o_P(1).
$$
Since $\widehat{\mathbf{S}}(0)^{-1}-\mathbf{S}_{NT}^{-1}=O_P((TB)^{-1/2})$ by Lemma~\ref{L3}(iii), we then have
$$
\epsilon_{NTB}:=|\widehat{\boldsymbol{\xi}}-\boldsymbol{\xi}_0|_2+|\widehat{\mathbf{c}}_\Theta-\mathbf{c}_{\Theta,NT}|_2+|\widehat{\mathbf{c}}_v-\mathbf{c}_{v,NT}|_2=o_P(1).
$$

For the last assertion, let $\widehat{v}_t^{o}$ denote \eqref{eqA.8} evaluated at the kernels $L_{t,bc}^{o}$. Products of kernels based on disjoint pairs have conditional expectation $(\mathrm{E}^*L_{t,12}^{o})^2$. Hence $\mathrm{E}^*\widehat{v}_t^{o}=\mathrm{Var}^*(\overline{L}_t^{o})$ and, by part (i),
$$
\frac{B}{T}\sum_{t=1}^T\widehat{v}_{\gamma,t}-\tau_{NTB}^2=\frac{B}{T}\sum_{t=1}^T(\widehat{v}_t^{o}-\mathrm{E}^*\widehat{v}_t^{o})+\frac{B}{T}\sum_{t=1}^T(\widehat{v}_{\gamma,t}-\widehat{v}_t^{o}) =: J_1+J_2.
$$

Consider $J_1$. Its normalization requires a moment bound on $B\widehat{v}_t^{o}$ uniformly over $B$. We use the cancellation between the two averages in \eqref{eqA.8} in a form that also applies to $J_2$. For arrays $x=(x_\pi)$ and $y=(y_\pi)$ indexed by unordered pairs of draws, let $\bar{x}$ and $\overline{x^2}$ denote the averages of $x_\pi$ and $x_\pi^2$, respectively. Let $\overline{xy}_{\cap}$ and $\overline{xy}_{\varnothing}$ denote the averages of $x_\pi y_{\pi'}$ over ordered pairs $(\pi,\pi')$ with $\pi\cap\pi'\ne\varnothing$ and $\pi\cap\pi'=\varnothing$, respectively. For each $\pi$, $2(B-1)-1$ of the $B(B-1)/2$ choices of $\pi'$ intersect $\pi$. Therefore,
$$
\bar{x}\bar{y}=\frac{2(2B-3)}{B(B-1)}\overline{xy}_{\cap}+\frac{(B-2)(B-3)}{B(B-1)}\overline{xy}_{\varnothing}.
$$
The Cauchy--Schwarz inequality gives $\max\{|\overline{xy}_{\cap}|,|\overline{xy}_{\varnothing}|\}\leq(\overline{x^2}\,\overline{y^2})^{1/2}$. Hence, we have
\begin{eqnarray}
	V_B(x,y)&:=&\bar{x}\bar{y}-\overline{xy}_{\varnothing}=\frac{2(2B-3)}{B(B-1)}(\overline{xy}_{\cap}-\overline{xy}_{\varnothing}),\nonumber\\
	B|V_B(x,y)|&\leq&\frac{4(2B-3)}{B-1}(\overline{x^2}\,\overline{y^2})^{1/2}\leq8(\overline{x^2}\,\overline{y^2})^{1/2}.\label{eqA.21}
\end{eqnarray}
With $\widehat{L}_t=(\widehat{L}_{t,bc})_{b<c}$ and $L_t^{o}=(L_{t,bc}^{o})_{b<c}$, \eqref{eqA.8} gives $\widehat{v}_{\gamma,t}=V_B(\widehat{L}_t,\widehat{L}_t)$ and $\widehat{v}_t^{o}=V_B(L_t^{o},L_t^{o})$.

By \eqref{eqA.21}, Jensen's inequality and the kernel moment bound in part (i),
$$ \frac{1}{T}\sum_{t=1}^T\mathrm{E}^*|B\widehat{v}_t^{o}|^{1+\delta/2}\leq\frac{8^{1+\delta/2}}{T}\sum_{t=1}^T\mathrm{E}^*|L_{t,12}^{o}|^{2+\delta}=O_P(1). $$
Since the $\widehat{v}_t^{o}$ are conditionally independent across dates, the inequality of \cite{vonbahr1965inequalities} gives
$$ \mathrm{E}^*|J_1|^{1+\delta/2}\leq C T^{-(1+\delta/2)}\sum_{t=1}^T\mathrm{E}^*|B\widehat{v}_t^{o}|^{1+\delta/2}=O_P(T^{-\delta/2}). $$
Thus $J_1=o_P(1)$ by conditional Markov's inequality.

Consider $J_2$. By \eqref{eqA.1}--\eqref{eqA.3}, the pair kernel is a polynomial in the arguments entering $\epsilon_{NTB}$ with coefficients bounded by $C(1+|\Delta\mathbf{w}_{tb}|_2^4+|\Delta\mathbf{w}_{tc}|_2^4)$. These arguments are $O_P(1)$, so the mean value theorem gives, uniformly in $t,b,c$,
$$
|\widehat{L}_{t,bc}-L_{t,bc}^{o}|\leq O_P(1)\epsilon_{NTB}(1+|\Delta\mathbf{w}_{tb}|_2^4+|\Delta\mathbf{w}_{tc}|_2^4)
$$
and
$$
|\widehat{L}_{t,bc}+L_{t,bc}^{o}|\leq O_P(1)(1+|\Delta\mathbf{w}_{tb}|_2^4+|\Delta\mathbf{w}_{tc}|_2^4).
$$
By symmetry and bilinearity, $\widehat{v}_{\gamma,t}-\widehat{v}_t^{o}=V_B(\widehat{L}_t-L_t^{o},\widehat{L}_t+L_t^{o})$. By \eqref{eqA.21}, the two bounds above and the fact that each draw belongs to $B-1$ pairs,
\begin{eqnarray*}
|J_2|&\leq&O_P(1)\epsilon_{NTB}\frac{2}{TB(B-1)}\sum_{t=1}^T\sum_{b<c}(1+|\Delta\mathbf{w}_{tb}|_2^4+|\Delta\mathbf{w}_{tc}|_2^4)^2\\
&\leq&O_P(1)\epsilon_{NTB}\left(1+\frac{1}{TB}\sum_{t=1}^T\sum_{b=1}^B|\Delta\mathbf{w}_{tb}|_2^8\right)=o_P(1),
\end{eqnarray*}
where the second inequality uses the Cauchy--Schwarz inequality and the last equality follows from Lemma~\ref{L1}, Assumption~\ref{Ass3}(i) and conditional Markov's inequality. Combining the bounds for $J_1$ and $J_2$ proves part (ii).
\end{proof}

\medskip

\begin{lemma}\label{L7}
Under the definitions and Assumption~\ref{Ass1} in Section~\ref{Sec4.1}, let
$$
\mathbf{U}_{NTB}:=(TB)^{-1/2}\sum_{t=1}^T\sum_{b=1}^B(\boldsymbol{\varphi}_{tb}-\mathrm{E}^*\boldsymbol{\varphi}_{tb}).
$$
\begin{itemize}
\item [(i)] $\widehat{\mathbf{H}}\to_P\mathbf{H}$ and $\widehat{\mathbf{c}}\to_P\mathbf{c}$;

\item [(ii)] $(\mathbf{Z}_{NT}^{\top},\mathbf{U}_{NTB}^{\top})^{\top}\to_D\mathcal{N}(\mathbf{0},\mathrm{diag}(\boldsymbol{\Omega},\boldsymbol{\Phi}))$, and $\widehat{\mathbf{S}}(\boldsymbol{\gamma})-\mathbf{S}_{NT}=O_P((TB)^{-1/2})$ for any $\boldsymbol{\gamma}=O_P(1)$.
\end{itemize}
\end{lemma}

\medskip

\begin{proof}[Proof of Lemma \ref{L7}]
\item
\noindent (i). Define $\boldsymbol{\chi}_{tb}:=(\boldsymbol{\varphi}_{tb}^{\top},\mathrm{vec}(\mathbf{M}_{tb})^{\top},\mathrm{vec}(\mathbf{M}_{tb}^{a_1})^{\top},\ldots,\mathrm{vec}(\mathbf{M}_{tb}^{a_M})^{\top})^{\top}$, where $\mathbf{M}_{tb}^{a_k}$ is $\mathbf{M}_{tb}^{a}$ evaluated at $a_{kit}$. Since $M$ is fixed and $|\boldsymbol{\chi}_{tb}|_2\leq C|\Delta\mathbf{w}_{tb}|_2^2$, by using Lemma~\ref{L2}(ii)--(iii), we have $(TB)^{-1}\sum_{t=1}^T\sum_{b=1}^B(\boldsymbol{\chi}_{tb}-\mathrm{E}^*\boldsymbol{\chi}_{tb})=O_P((TB)^{-1/2})$, $\widehat{\mathbf{C}}_{\chi}-\mathbf{C}_{\chi,NT}=o_P(1)$ and $\mathbf{C}_{\chi,NT}=O_P(1)$.

By \eqref{eqA.1} and \eqref{eqA.3}, $(\widehat{f}_{tb},\widehat{\mathbf{h}}_{tb}^{\top})^{\top}=\widehat{\mathbf{D}}\boldsymbol{\chi}_{tb}$, where $\widehat{\mathbf{D}}\to_P\mathbf{D}:=(\mathbf{I}_{M+1}\otimes\mathbf{v}^{\top},\mathbf{0})$ by Lemma~\ref{L3}(i)--(iii) at zero weight, Assumption~\ref{Ass1}(i) and \eqref{eqA.9}. Consequently, $\widehat{\mathbf{D}}\widehat{\mathbf{C}}_{\chi}\widehat{\mathbf{D}}^{\top}=\mathbf{D}\mathbf{C}_{\chi,NT}\mathbf{D}^{\top}+o_P(1)$, whose off-diagonal and lower-right blocks give $\widehat{\mathbf{c}}\to_P\mathbf{c}$ and $\widehat{\mathbf{H}}\to_P\mathbf{H}$ by Assumption~\ref{Ass1}(iii).

\medskip

\noindent (ii). onditional on $\mathcal{F}_{NT}$, the summands of $\mathbf{U}_{NTB}$ are independent with mean zero, and $\mathrm{Var}^*(\mathbf{U}_{NTB})=T^{-1}\sum_{t=1}^T\mathrm{Var}^*(\boldsymbol{\varphi}_{t1})\to_P\boldsymbol{\Phi}$. For any $\mathbf{u}\in\mathbb{R}^{(M+1)r}$, Lemma~\ref{L1}, $|\boldsymbol{\chi}_{tb}|_2\leq C|\Delta\mathbf{w}_{tb}|_2^2$ and Assumption~\ref{Ass1}(ii) verify the Lyapunov condition $(TB)^{-(1+\delta/2)}\sum_{t=1}^T\sum_{b=1}^B\mathrm{E}^*|\mathbf{u}^{\top}(\boldsymbol{\varphi}_{tb}-\mathrm{E}^*\boldsymbol{\varphi}_{tb})|^{2+\delta}=o_P(1)$. The characteristic-function argument in Lemma~\ref{L3}(iv) then yields the joint Gaussian limit. Finally, by Lemma~\ref{L2.1}(ii),
$$ \widehat{\mathbf{S}}(\boldsymbol{\gamma})-\mathbf{S}_{NT}=\frac{1}{TB}\sum_{t=1}^T\sum_{b=1}^B(\mathbf{M}_{tb}-\mathrm{E}^*\mathbf{M}_{tb})-\sum_{k=1}^M\gamma_k\frac{1}{TB}\sum_{t=1}^T\sum_{b=1}^B(\mathbf{M}_{tb}^{a_k}-\mathrm{E}^*\mathbf{M}_{tb}^{a_k})=O_P((TB)^{-1/2}) $$
by part (i) and $\boldsymbol{\gamma}=O_P(1)$.
\end{proof}

\medskip

\begin{lemma}\label{L8}
Under the validation design in Section~\ref{Sec4.2}, the following results hold:
\begin{itemize}
\item [(i)] For fixed $(\boldsymbol{\Theta},\gamma)$, $\mathrm{E}^*\boldsymbol{\varepsilon}_t^\pi=\mathbf{0}$ and $\mathrm{E}^*(\boldsymbol{\varepsilon}_t^\pi\boldsymbol{\varepsilon}_t^{\pi\top})=\mathrm{E}^*\widehat{\mathbf{V}}_t^\pi=\mathbf{V}_t^\pi$. Under Assumption~\ref{Ass1}\textup{(ii)}, $\widehat{\mathbf{S}}^\pi(\gamma)-\mathbf{S}_{NT}=O_P(T^{-1/2})$.

\item [(ii)] Under \eqref{eq4.2}, for every $\mathbf{u}\in\mathbb{R}^r$,
$$ \mathrm{E}^*\exp\left(\mathrm{i}\sqrt{\frac{\lambda_{NT}^\pi}{T}}\sum_{t=1}^T\mathbf{u}^{\top}\boldsymbol{\varepsilon}_t^\pi\right)\to_P\exp\left\{-\frac{1}{2}\mathbf{u}^{\top}\boldsymbol{\Psi}_\pi(\gamma)\mathbf{u}\right\}. $$

\item [(iii)] Under the conditions of Proposition~\ref{P4.2}, let $\boldsymbol{\Theta}'=\boldsymbol{\Theta}_0+O_P((NT\lambda_{NT}^\pi)^{-1/2})$. Evaluating $\mathbf{g}_t^\pi$ and $\widehat{\mathbf{V}}_t^\pi$ at $(\boldsymbol{\Theta}',\gamma)$, we have
$$ \lambda_{NT}^\pi\left\{Q_T(\mathbf{g}^\pi,\mathbf{g}^\pi)-\frac{4}{T}\sum_{t=1}^T\omega_t\widehat{\mathbf{V}}_t^\pi\right\}\to_P\lambda_\pi\boldsymbol{\Omega} \quad \text{and} \quad \frac{\lambda_{NT}^\pi}{T}\sum_{t=1}^T\widehat{\mathbf{V}}_t^\pi\to_P\boldsymbol{\Psi}_\pi(\gamma). $$
\end{itemize}
\end{lemma}

\medskip

\begin{proof}[Proof of Lemma \ref{L8}]
\item
\noindent (i). Write $\boldsymbol{\varepsilon}_t^\pi=(I_t/\pi)(\overline{\mathbf{r}}_t-\mathrm{E}^*\mathbf{r}_{t1})+(I_t/\pi-1)\mathrm{E}^*\mathbf{r}_{t1}$. Since $I_t$ is independent of the potential draws and $\mathrm{E}^*(I_t/\pi)=1$, the two terms are conditionally mean-zero and orthogonal, with conditional covariances $(\pi B)^{-1}\mathrm{Var}^*(\mathbf{r}_{t1})$ and $\{(1-\pi)/\pi\}(\mathrm{E}^*\mathbf{r}_{t1})(\mathrm{E}^*\mathbf{r}_{t1})^{\top}$, respectively, giving $\mathrm{E}^*(\boldsymbol{\varepsilon}_t^\pi\boldsymbol{\varepsilon}_t^{\pi\top})=\mathbf{V}_t^\pi$. Likewise, using $\mathrm{E}^*\widehat{\mathbf{V}}_t=B^{-1}\mathrm{Var}^*(\mathbf{r}_{t1})$ and $\mathrm{E}^*(\overline{\mathbf{r}}_t\overline{\mathbf{r}}_t^{\top})=B^{-1}\mathrm{Var}^*(\mathbf{r}_{t1})+(\mathrm{E}^*\mathbf{r}_{t1})(\mathrm{E}^*\mathbf{r}_{t1})^{\top}$ in \eqref{eq4.1} gives $\mathrm{E}^*\widehat{\mathbf{V}}_t^\pi=\mathbf{V}_t^\pi$.

For $\widehat{\mathbf{S}}^\pi(\gamma)$, let $\overline{\mathbf{J}}_t(\gamma):=B^{-1}\sum_{b=1}^B\mathbf{J}_{tb}(\gamma)$ with $\mathbf{J}_{tb}(\gamma)$ from Lemma~\ref{L3}(iii). By Lemma~\ref{L2.1}(ii), $\widehat{\mathbf{S}}^\pi(\gamma)-\mathbf{S}_{NT}=T^{-1}\sum_{t=1}^T\{(I_t/\pi)\overline{\mathbf{J}}_t(\gamma)-\mathrm{E}^*\mathbf{J}_{t1}(\gamma)\}$. Conditional independence across $t$, Jensen's inequality, \eqref{eqA.2}, Lemma~\ref{L1}, fixed $\pi>0$ and Assumption~\ref{Ass1}(ii) yield
$$ \mathrm{E}^*|\widehat{\mathbf{S}}^\pi(\gamma)-\mathbf{S}_{NT}|_F^2\leq\frac{1}{\pi T^2}\sum_{t=1}^T\mathrm{E}^*|\mathbf{J}_{t1}(\gamma)|_F^2=O_P(T^{-1}), $$
so $\widehat{\mathbf{S}}^\pi(\gamma)-\mathbf{S}_{NT}=O_P(T^{-1/2})$.

\medskip

\noindent (ii). Write $\rho:=\lambda_{NT}^\pi$, $\mathbf{e}_t:=\sqrt{\rho}\,\boldsymbol{\varepsilon}_t^\pi$ and $\mathbf{U}_t:=\rho\widehat{\mathbf{V}}_t^\pi$ at $(\boldsymbol{\Theta}_0,\gamma)$. For fixed $\mathbf{u}\in\mathbb{R}^r$, let $X_t:=T^{-1/2}\mathbf{u}^{\top}\mathbf{e}_t$. By part (i) and \eqref{eq4.2}, $\sum_{t=1}^T\mathrm{E}^*X_t^2\to_P\mathbf{u}^{\top}\boldsymbol{\Psi}_\pi(\gamma)\mathbf{u}$ and $\sum_{t=1}^T\mathrm{E}^*X_t^4=O_P(T^{-1})$, whence $\sum_{t=1}^T\mathrm{E}^*|X_t|^3=O_P(T^{-1/2})$ by the Cauchy--Schwarz inequality. Expanding $\prod_{t=1}^T\mathrm{E}^*e^{\mathrm{i}X_t}$ as in Lemma~\ref{L3}(iv) proves part (ii).

\medskip

\noindent (iii). At $(\boldsymbol{\Theta}_0,\gamma)$, $\mathbf{g}_t^\pi(\boldsymbol{\Theta}_0,\gamma)=\mathbf{s}_t+2\boldsymbol{\varepsilon}_t^\pi-\overline{\boldsymbol{\varepsilon}}^\pi$, so
\begin{eqnarray*}
\rho\left\{Q_T(\mathbf{g}^\pi,\mathbf{g}^\pi)-\frac{4}{T}\sum_{t=1}^T\omega_t\widehat{\mathbf{V}}_t^\pi\right\}
&=&\rho Q_T(\mathbf{s},\mathbf{s})+2\sqrt{\rho}\{Q_T(\mathbf{s},\mathbf{e})+Q_T(\mathbf{s},\mathbf{e})^{\top}\}\\
&&+4\left\{Q_T(\mathbf{e},\mathbf{e})-\frac{1}{T}\sum_{t=1}^T\omega_t\mathbf{U}_t\right\}=:J_1+J_2+J_3.
\end{eqnarray*}
As in Theorem~\ref{Thm3}, $J_1\to_P\lambda_\pi\boldsymbol{\Omega}$ by Assumption~\ref{Ass2}(i)--(ii). Under \eqref{eq4.2}, the arguments of Lemma~\ref{L4}(ii)--(iii) applied to the conditionally independent sequence $\{(\mathbf{e}_t,\mathbf{U}_t)\}_{t=1}^T$ (using $\mathrm{E}^*(\mathbf{e}_t\mathbf{e}_t^{\top})=\mathrm{E}^*\mathbf{U}_t$) give $\mathrm{E}^*|Q_T(\mathbf{s},\mathbf{e})|_F^2=O_P(\ell^2/T)$, $\mathrm{E}^*|J_3|_F^2=O_P(\ell/T)$ and $\mathrm{E}^*|T^{-1}\sum_{t=1}^T(\mathbf{U}_t-\mathrm{E}^*\mathbf{U}_t)|_F^2=O_P(T^{-1})$. Since $\rho\leq1$ and $\ell^2/T\to0$, we obtain $J_2=o_P(1)$, $J_3=o_P(1)$ and $T^{-1}\sum_{t=1}^T\mathbf{U}_t\to_P\boldsymbol{\Psi}_\pi(\gamma)$.

To replace $\boldsymbol{\Theta}_0$ with $\boldsymbol{\Theta}'$, set $\mathbf{h}:=\boldsymbol{\Theta}'-\boldsymbol{\Theta}_0$, $\dot{\mathbf{b}}_t:=\partial\mathbf{b}_t(\boldsymbol{\Theta},\gamma)/\partial\boldsymbol{\Theta}^{\top}$ and $\dot{\mathbf{r}}_{tb}:=\partial\mathbf{r}_{tb}(\boldsymbol{\Theta},\gamma)/\partial\boldsymbol{\Theta}^{\top}$ (which do not depend on $\boldsymbol{\Theta}$ by \eqref{eq3.2} and \eqref{eqA.1}), and define $H_t:=|\dot{\mathbf{b}}_t|_F^2+I_t(\pi^2B)^{-1}\sum_{b=1}^B|\dot{\mathbf{r}}_{tb}|_F^2$. By Lemma~\ref{L1}, fixed $\pi>0$ and Assumption~\ref{Ass2}(iii), $T^{-1}\sum_{t=1}^T\mathrm{E}^*H_t=O_P(N)$, so $T^{-1}\sum_{t=1}^TH_t=O_P(N)$. Jensen's inequality gives $|(I_t/\pi)\dot{\overline{\mathbf{r}}}_t|_F^2\leq H_t$, whence
$$ \frac{1}{T}\sum_{t=1}^T|\mathbf{g}_t^\pi(\boldsymbol{\Theta}',\gamma)-\mathbf{g}_t^\pi(\boldsymbol{\Theta}_0,\gamma)|_2^2\leq C|\mathbf{h}|_2^2\frac{1}{T}\sum_{t=1}^TH_t=O_P\left(\frac{1}{T\rho}\right). $$
Since $(\rho/T)\sum_{t=1}^T|\mathbf{g}_t^\pi(\boldsymbol{\Theta}_0,\gamma)|_2^2=O_P(1)$, Lemma~\ref{L4}(i) implies that replacing $\boldsymbol{\Theta}_0$ with $\boldsymbol{\Theta}'$ changes $\rho Q_T(\mathbf{g}^\pi,\mathbf{g}^\pi)$ by $O_P(\ell/\sqrt{T}+\ell/T)=o_P(1)$.

For $\widehat{\mathbf{V}}_t^\pi$ in \eqref{eq4.1}, write $\widehat{\mathbf{V}}_t^\pi(\boldsymbol{\Theta}_0,\gamma)=\sum_{b=0}^B\mathbf{a}_{tb}\mathbf{a}_{tb}^{\top}$ and $\widehat{\mathbf{V}}_t^\pi(\boldsymbol{\Theta}',\gamma)=\sum_{b=0}^B(\mathbf{a}_{tb}+\mathbf{d}_{tb})(\mathbf{a}_{tb}+\mathbf{d}_{tb})^{\top}$, where $\mathbf{a}_{t0}:=\sqrt{I_t(1-\pi)}/\pi\,\overline{\mathbf{r}}_t$, $\mathbf{d}_{t0}:=\sqrt{I_t(1-\pi)}/\pi\,\dot{\overline{\mathbf{r}}}_t\mathbf{h}$, and for $b=1,\ldots,B$,
$$ \mathbf{a}_{tb}:=\sqrt{\frac{I_t}{\pi B(B-1)}}(\mathbf{r}_{tb}-\overline{\mathbf{r}}_t), \qquad \mathbf{d}_{tb}:=\sqrt{\frac{I_t}{\pi B(B-1)}}(\dot{\mathbf{r}}_{tb}-\dot{\overline{\mathbf{r}}}_t)\mathbf{h}. $$
Then $\sum_{b=0}^B|\mathbf{a}_{tb}|_2^2=\rho^{-1}\mathrm{tr}(\mathbf{U}_t)$ and $\sum_{b=0}^B|\mathbf{d}_{tb}|_2^2\leq2|\mathbf{h}|_2^2H_t$. Expanding the outer products and applying the Cauchy--Schwarz inequality over $b$ and $t$ gives
$$ \frac{\rho}{T}\sum_{t=1}^T|\widehat{\mathbf{V}}_t^\pi(\boldsymbol{\Theta}',\gamma)-\widehat{\mathbf{V}}_t^\pi(\boldsymbol{\Theta}_0,\gamma)|_F\leq C|\mathbf{h}|_2\left\{\frac{1}{T}\sum_{t=1}^T\mathrm{tr}(\mathbf{U}_t)\,\frac{\rho}{T}\sum_{t=1}^TH_t\right\}^{1/2}+C|\mathbf{h}|_2^2\frac{\rho}{T}\sum_{t=1}^TH_t=O_P(T^{-1/2}). $$
Since $\max_t|\omega_t|\leq C$, both limits at $(\boldsymbol{\Theta}',\gamma)$ follow.
\end{proof}

\section*{Appendix B}
Appendix~\ref{AP.B1} reports the prompt templates and the settings of the LLM labeling, Appendix~\ref{AP.B3} details the results of alternative validation designs, and Appendix~\ref{AP.B4} reports simulations of the two extensions in Section~\ref{Sec4}.

\renewcommand{\thesection}{B.\arabic{section}}
\renewcommand{\thetable}{B.\arabic{table}}
\renewcommand{\thefigure}{B.\arabic{figure}}
\renewcommand{\theequation}{B.\arabic{equation}}
\renewcommand{\theHsection}{B.\arabic{section}}
\renewcommand{\theHequation}{B.\arabic{equation}}
\renewcommand{\theHtable}{B.\arabic{table}}
\renewcommand{\theHfigure}{B.\arabic{figure}}
\setcounter{section}{0}
\setcounter{table}{0}
\setcounter{figure}{0}
\setcounter{equation}{0}

\section{LLM prompt templates and API settings}\label{AP.B1}

The three prompt templates are those of \citet[Appendix B.1]{duan2026inference}. In each template, [firm name], [ticker] and [headline] are replaced by the CRSP issuer name, the ticker and the text of the headline.

\begin{quote}
\textbf{Baseline prompt.} \textit{Here is a news headline about [firm name] ([ticker]): [headline]\\
Is this headline positive, negative, or neutral about the company?\\
Return a JSON object with exactly one field, label. The value of label must be exactly one of: positive, negative, or neutral.}

\smallskip
\textbf{Fill-in prompt.} \textit{Here is a news headline about [firm name] ([ticker]): [headline]\\
Is this headline positive, negative, or neutral about the company?\\
Write your answer as: \underline{\hspace{2em}} (fill in with one of positive/negative/neutral)}

\smallskip
\textbf{Professional-investor prompt.} \textit{Suppose you are a professional investor evaluating the implications of firm-specific news. Here is a news headline about [firm name] ([ticker]): [headline]\\
Is this headline positive, negative, or neutral about the company?\\
Return a JSON object with exactly one field, label. The value of label must be exactly one of: positive, negative, or neutral.}
\end{quote}

For the baseline and professional-investor prompts, the response is constrained by a strict JSON schema to a single field taking one of the three values; the fill-in answer is free text, from which the label is parsed. Each request is a single user message, sent through the OpenAI Batch API in November 2026 with the default temperature. Table~\ref{TabB.models} lists the three models, all of which are run without reasoning. Because these models are called by names without a dated version, the underlying model behind each name can change over time; we therefore store every label, and all results use the stored labels.

\begin{table}[!htbp]
\centering
\caption{LLMs used for the sentiment labels}\label{TabB.models}
\footnotesize
\begin{tabular}{lll}
\toprule
Model & Version sent to the API & Reasoning effort \\
\midrule
GPT-6 Luna & \texttt{gpt-6-luna} (no dated version) & none \\
GPT-6 Sol & \texttt{gpt-6-sol} (no dated version) & none \\
GPT-6.1 Terra & \texttt{gpt-6.1-terra} (no dated version) & none \\
\bottomrule
\end{tabular}
\end{table}

\section{Results of alternative validation designs} \label{AP.B3}
Table~\ref{Tab5.3} reports the estimates using the average LLM measure for the nested designs $B=5,\ldots,10$, with the main design, $B=5$, in bold. The standard error of $\widehat{\beta}(\widehat{\gamma})$ falls from {0.717 with five rectangles per month to 0.535 with ten, and that of $\widehat{\beta}(0)$ from 1.090 to 0.806}. At every $B=5,\ldots,10$, the LLM measure delivers a substantially smaller standard error than validation alone, and with five rectangles per month $\widehat{\beta}(\widehat{\gamma})$ is more precise than $\widehat{\beta}(0)$ with ten {(0.717 against 0.806)}, at a little more than half the labelling cost (8,513 against 15,011 headlines). Across all designs $B=5,\ldots,10$, the estimates remain statistically insignificant at the 10\% level, with variations across $B$ within the size of the standard errors as each design adds 100 randomly drawn rectangles to the previous one. The estimated control-variate weight is stable across designs, ranging between {0.615 and 0.650}.

\begin{table}[!htbp]
\centering
\caption{Validation designs: sample size and estimates by the number of rectangles per month}\label{Tab5.3}
\footnotesize
\setlength{\tabcolsep}{4pt}
\begin{tabular}{cccccc}
\toprule
 & \multicolumn{2}{c}{Validation sample} & \multicolumn{3}{c}{Return predictability} \\
\cmidrule(lr){2-3}\cmidrule(lr){4-6}
$B$ & Stock--months & Headlines & $\widehat{\beta}(\widehat{\gamma})$ (SE) & $\widehat{\beta}(0)$ (SE) & $\widehat{\gamma}$ (SE) \\
\midrule
\bf5 &\bf1,744 & \bf8,513 & $\bf0.040$ \bf(0.717) & $\bf-1.311$ \bf(1.090) & \bf0.624 \bf(0.038) \\
6 & 2,048 & 10,009 & $-0.126$ (0.699) & $-1.229$ (1.156) & 0.650 (0.037) \\
7 & 2,312 & 11,293 & $-0.229$ (0.830) & $-0.493$ (1.024) & 0.615 (0.049) \\
8 & 2,571 & 12,554 & $-0.127$ (0.672) & $-0.454$ (0.934) & 0.617 (0.045) \\
9 & 2,829 & 13,802 & $-0.018$ (0.584) & $0.031$ (0.881) & 0.638 (0.044) \\
10 & 3,077 & 15,011 & $0.515$ (0.535) & $0.648$ (0.806) & 0.631 (0.040) \\
\bottomrule
\end{tabular}
\end{table}

\section{Additional Simulation Results}\label{AP.B4}

We study the two extensions in Section~\ref{Sec4} using the design of Section~\ref{Sec5.1} with $\rho=\delta=0.2$, $N=T\in\{50,100,200\}$, $B\in\{5,10\}$ and $\kappa\in\{0.25,0.5\}$. Each design uses 4,000 replications.

\subsection{Combining multiple AI proxies}
We generate three proxies
$$ a_{kit}=d_{it}+b_k(d_{it})+\kappa(0.6\,u_{it}+0.4\,\eta_{kit}),\qquad k=1,2,3, $$
where $b_1(d)=0.5$, $b_2(d)=d$ and $b_3(d)=\tanh(d)$. We set $\eta_{1it}=\eta_{it}$ in \eqref{eq:sim-proxy} and generate $\eta_{2it}$ and $\eta_{3it}$ as independent copies, independent of the regressors and $u_{it}$.

Table~\ref{TabB.multi.rmse.low} compares the combined estimator of Section~\ref{Sec4.1} with two benchmarks. Single is the infeasible single-proxy estimator with the lowest RMSE for $\beta_0$ in each design. Average uses the equally weighted mean of the three proxies as a single control variate. The RMSE of Combined is close to that of Single and 38--65\% lower than that of Average. Coverage for Combined ranges from 90.4\% to 97.5\% and differs from that of Single by at most 0.6 percentage points. For the 95\% intervals based on Corollary~\ref{C4.1}, coverage ranges from 93.1\% to 96.1\% for the realized--panel optimal weights $\gamma_{NT,k}^{o}$ and from 93.9\% to 95.5\% for their pairwise differences.

\begin{table}[!htbp]
\centering
\caption{Estimation of $\beta_0$ with three AI proxies}\label{TabB.multi.rmse.low}
\footnotesize
\setlength{\tabcolsep}{3.3pt}
\renewcommand{\arraystretch}{1.13}
\begin{tabular*}{\linewidth}{@{\extracolsep{\fill}}ccr rrr rrr rrr@{}}
\toprule
\multicolumn{3}{c}{Design} & \multicolumn{3}{c}{Combined} & \multicolumn{3}{c}{Single} & \multicolumn{3}{c}{Average} \\
\cmidrule(lr){1-3}\cmidrule(lr){4-6}\cmidrule(lr){7-9}\cmidrule(lr){10-12}
$\kappa$ & $N=T$ & $B$ & Bias & RMSE & CP & Bias & RMSE & CP & Bias & RMSE & CP \\
\midrule
0.25 & 50 & 5 & 0.33 & 4.60 & 93.0 & 0.29 & 4.60 & 93.4 & 1.01 & 10.35 & 95.4 \\
 &  & 10 & 0.21 & 4.07 & 90.4 & 0.20 & 4.08 & 90.5 & 0.56 & 7.48 & 96.1 \\
\addlinespace[2pt]
 & 100 & 5 & 0.21 & 2.60 & 95.4 & 0.18 & 2.62 & 95.4 & 0.56 & 6.63 & 96.4 \\
 &  & 10 & 0.12 & 2.18 & 93.4 & 0.11 & 2.20 & 93.6 & 0.26 & 4.78 & 96.6 \\
\addlinespace[2pt]
 & 200 & 5 & 0.09 & 1.62 & 96.1 & 0.08 & 1.64 & 96.4 & 0.32 & 4.57 & 96.8 \\
 &  & 10 & 0.05 & 1.28 & 95.3 & 0.04 & 1.29 & 95.6 & 0.20 & 3.27 & 96.6 \\
\midrule
0.5 & 50 & 5 & 0.66 & 6.36 & 95.8 & 0.65 & 6.33 & 96.4 & 1.56 & 11.48 & 96.1 \\
 &  & 10 & 0.41 & 5.05 & 94.6 & 0.41 & 5.08 & 94.7 & 0.87 & 8.15 & 96.5 \\
\addlinespace[2pt]
 & 100 & 5 & 0.42 & 3.91 & 97.0 & 0.39 & 3.92 & 97.2 & 0.84 & 7.35 & 96.7 \\
 &  & 10 & 0.22 & 2.98 & 96.5 & 0.21 & 3.01 & 96.6 & 0.40 & 5.24 & 96.9 \\
\addlinespace[2pt]
 & 200 & 5 & 0.21 & 2.59 & 97.5 & 0.19 & 2.61 & 97.6 & 0.47 & 5.04 & 96.7 \\
 &  & 10 & 0.12 & 1.89 & 97.2 & 0.11 & 1.91 & 97.2 & 0.28 & 3.57 & 97.0 \\
\bottomrule
\end{tabular*}
\par\smallskip
\begin{minipage}{\linewidth}\footnotesize
Note: Bias and RMSE are multiplied by 100. CP denotes coverage (\%) of the nominal 95\% confidence interval.
\end{minipage}
\end{table}

\subsection{Sampling validation dates}

We use the proxy in \eqref{eq:sim-proxy} and select date $t$ if $U_t\leq\pi$, where $U_t\overset{\mathrm{iid}}{\sim}\mathrm{Uniform}(0,1)$ independently of the panel and the rectangle draws. Using the same $U_t$ for $\pi\in\{0.25,0.5,1\}$ yields nested samples. At each selected date, we use the first $B$ of the ten rectangles drawn as in Section~\ref{Sec5.1}.

Table~\ref{TabB.dates.rmse.low} compares the validation-only estimator $\widehat\beta^\pi(0)$ with $\widehat\beta^\pi(1)$, which fixes the proxy weight at one. Both use the adjusted HAC estimator in Section~\ref{Sec4.2}. When $\pi<1$, coverage for $\widehat\beta^\pi(1)$ ranges from 92.5\% to 97.4\%. The validation-only estimator is unstable when few dates are sampled, particularly at $T=50$ and $\pi=0.25$. Holding $\pi TB$ fixed, doubling $\pi$ and halving $B$ reduces the RMSE of $\widehat\beta^\pi(1)$ by 18--27\% across all 12 comparisons. As shown in \eqref{eq4.1}, this reallocation reduces the variance due to date selection while leaving the rectangle sampling component unchanged.

\begin{table}[!htbp]
\centering
\caption{Estimation of $\beta_0$ with randomly sampled validation dates}\label{TabB.dates.rmse.low}
\footnotesize
\setlength{\tabcolsep}{2.3pt}
\renewcommand{\arraystretch}{1}
\begin{tabular*}{\linewidth}{@{\extracolsep{\fill}}ccrr rrr rrr rrr@{}}
\toprule
\multicolumn{4}{c}{Design} & \multicolumn{3}{c}{$\widehat\beta^\pi(0)$} & \multicolumn{3}{c}{$\widehat\beta^\pi(1)$, $\kappa=0.25$} & \multicolumn{3}{c}{$\widehat\beta^\pi(1)$, $\kappa=0.5$} \\
\cmidrule(lr){1-4}\cmidrule(lr){5-7}\cmidrule(lr){8-10}\cmidrule(lr){11-13}
$N=T$ & $\pi$ & $B$ & $\pi B$ & Bias & RMSE & CP & Bias & RMSE & CP & Bias & RMSE & CP \\
\midrule
50 & 0.25 & 5 & 1.25 & 36.00 & 684.72 & 97.5 & 0.60 & 8.95 & 92.5 & 1.84 & 14.50 & 93.1 \\
\addlinespace[2pt]
 & 0.25 & 10 & 2.50 & 21.26 & 367.44 & 96.4 & 0.41 & 7.98 & 93.8 & 0.90 & 12.10 & 93.1 \\
 & 0.5 & 5 & 2.50 & 7.58 & 292.03 & 98.4 & 0.33 & 6.25 & 94.7 & 0.99 & 9.40 & 96.2 \\
\addlinespace[2pt]
 & 0.5 & 10 & 5.00 & 6.68 & 25.49 & 98.1 & 0.23 & 5.57 & 94.7 & 0.56 & 7.86 & 95.9 \\
 & 1 & 5 & 5.00 & 4.13 & 17.93 & 98.7 & 0.22 & 4.58 & 93.4 & 0.63 & 6.26 & 96.6 \\
\addlinespace[2pt]
 & 1 & 10 & 10.00 & 2.38 & 11.94 & 98.3 & 0.16 & 4.07 & 90.6 & 0.39 & 5.05 & 95.0 \\
\midrule
100 & 0.25 & 5 & 1.25 & 14.85 & 57.83 & 97.8 & 0.28 & 5.84 & 94.9 & 0.91 & 9.36 & 95.2 \\
\addlinespace[2pt]
 & 0.25 & 10 & 2.50 & 7.87 & 29.51 & 97.7 & 0.12 & 5.15 & 95.4 & 0.31 & 7.85 & 95.4 \\
 & 0.5 & 5 & 2.50 & 5.37 & 21.20 & 98.3 & 0.20 & 3.98 & 96.5 & 0.55 & 6.20 & 97.0 \\
\addlinespace[2pt]
 & 0.5 & 10 & 5.00 & 3.04 & 15.47 & 98.1 & 0.11 & 3.51 & 96.1 & 0.24 & 5.16 & 96.6 \\
 & 1 & 5 & 5.00 & 2.04 & 11.60 & 98.4 & 0.14 & 2.61 & 95.6 & 0.37 & 3.89 & 97.3 \\
\addlinespace[2pt]
 & 1 & 10 & 10.00 & 1.00 & 8.05 & 98.3 & 0.09 & 2.20 & 93.8 & 0.20 & 2.99 & 96.7 \\
\midrule
200 & 0.25 & 5 & 1.25 & 5.25 & 22.04 & 97.6 & 0.18 & 3.99 & 96.5 & 0.53 & 6.38 & 96.5 \\
\addlinespace[2pt]
 & 0.25 & 10 & 2.50 & 2.83 & 16.41 & 97.4 & 0.10 & 3.47 & 96.4 & 0.24 & 5.32 & 96.4 \\
 & 0.5 & 5 & 2.50 & 2.40 & 13.08 & 98.2 & 0.08 & 2.67 & 97.2 & 0.27 & 4.26 & 97.2 \\
\addlinespace[2pt]
 & 0.5 & 10 & 5.00 & 1.33 & 9.76 & 98.0 & 0.03 & 2.25 & 96.9 & 0.11 & 3.45 & 97.4 \\
 & 1 & 5 & 5.00 & 0.96 & 7.60 & 98.4 & 0.06 & 1.64 & 96.5 & 0.18 & 2.60 & 97.6 \\
\addlinespace[2pt]
 & 1 & 10 & 10.00 & 0.47 & 5.27 & 98.2 & 0.03 & 1.29 & 95.8 & 0.10 & 1.91 & 97.2 \\
\bottomrule
\end{tabular*}
\par\smallskip
\begin{minipage}{\linewidth}\footnotesize
Note: Bias and RMSE are multiplied by 100. CP denotes coverage (\%) of the nominal 95\% confidence interval. For each $T$, rows with the same $\pi B$ have the same expected number of validated rectangles.
\end{minipage}
\end{table}

}

\end{document}